\pdfoutput=1
\documentclass[11pt,a4paper]{article}

\providecommand\abrvariant{A}

\usepackage{abr-preprint}

\begin{document}

\abrsetup{Hinrichs et al.}{Across-Brain Rhythms}{Across-Brain Rhythms}{Nicol\'{a}s Hinrichs, Merle Fairhurst, Benjamin Rieger, Konrad Lehmann, Dimitris Bolis, Agust\'{\i}n Ib\'{a}\~{n}ez, Leonhard Schilbach}{hyperscanning; inter-brain synchrony; inter-brain coupling; interpersonal physiological synchrony; neural oscillations; graph Ricci curvature; second-person neuroscience}

\abrtitle{Across-Brain Rhythms}

\abrauthors{Nicol\'{a}s~Hinrichs\abrmark{a,*}, Merle~Fairhurst\abrmark{b}, Benjamin~Rieger\abrmark{b}, Konrad~Lehmann\abrmark{c}, Dimitris~Bolis\abrmark{d}, Agust\'{\i}n~Ib\'{a}\~{n}ez\abrmark{e,f,g,h,i}, Leonhard~Schilbach\abrmark{j,k}}

\begin{abraffiliations}
\abraffil{a}{Neural Data Science and Statistical Computing Group, Max Planck Institute for Human Cognitive and Brain Sciences, Stephanstra\ss{}e~1a, 04103~Leipzig, Germany}
\abraffil{b}{Chair of Social Affective Touch, Centre for Tactile Internet with Human-in-the-Loop (CeTI), Technische Universit\"{a}t Dresden, 01062~Dresden, Germany}
\abraffil{c}{Clinical Psychology and Behavioral Neuroscience, Faculty of Psychology, TUD Dresden University of Technology, 01062~Dresden, Germany}
\abraffil{d}{Laboratory for Autism and Neurodevelopmental Disorders, Center for Neuroscience and Cognitive Systems, Istituto Italiano di Tecnologia, Corso Bettini~31, 38068~Rovereto (TN), Italy}
\abraffil{e}{Latin American Brain Health Institute (BrainLat), Universidad Adolfo Ib\'{a}\~{n}ez, Diagonal Las Torres~2640, Pe\~{n}alol\'{e}n, 7941169~Santiago, Chile}
\abraffil{f}{Global Brain Health Institute, Trinity College Dublin, Room~0.60, Lloyd~Building, Dublin~2, D02~X9W9, Ireland}
\abraffil{g}{Department of Biophysics, School of Medicine, Istanbul Medipol University, Kavac\i{}k Mah. Ekinciler Cad.~No:19, 34810~Beykoz, Istanbul, T\"{u}rkiye}
\abraffil{h}{Barcelona\ensuremath{\upbeta}eta Brain Research Center (BBRC), Pasqual Maragall Foundation, Wellington~30, 08005~Barcelona, Spain}
\abraffil{i}{Cognitive Neuroscience Center (CNC), Universidad de San Andr\'{e}s, Vito Dumas~284, B1644BID~Victoria, Buenos~Aires, Argentina}
\abraffil{j}{Department of General Psychiatry~2, LVR-Klinikum D\"{u}sseldorf / Kliniken der Heinrich-Heine-Universit\"{a}t, Bergische Landstra\ss{}e~2, 40629~D\"{u}sseldorf, Germany}
\abraffil{k}{Department of Psychiatry and Psychotherapy, University~Hospital, Ludwig-Maximilians-Universit\"{a}t, Nu\ss{}baumstra\ss{}e~7, 80336~Munich, Germany}
\end{abraffiliations}

\abrcontact{* Corresponding author: Nicol\'{a}s Hinrichs, Max Planck Institute for Human Cognitive and Brain Sciences, Stephanstra\ss{}e~1a, 04103~Leipzig, Germany. E-mail: \href{mailto:hinrichsn@cbs.mpg.de}{hinrichsn@cbs.mpg.de}}

\abrcontact{ORCID: Nicol\'{a}s~Hinrichs \href{https://orcid.org/0000-0003-4969-9644}{0000-0003-4969-9644}; Merle~Fairhurst \href{https://orcid.org/0000-0001-6540-5891}{0000-0001-6540-5891}; Benjamin~Rieger \href{https://orcid.org/0009-0001-2900-7332}{0009-0001-2900-7332}; Konrad~Lehmann \href{https://orcid.org/0000-0002-9375-2222}{0000-0002-9375-2222}; Dimitris~Bolis \href{https://orcid.org/0000-0001-9656-8685}{0000-0001-9656-8685}; Agust\'{\i}n~Ib\'{a}\~{n}ez \href{https://orcid.org/0000-0001-6758-5101}{0000-0001-6758-5101}; Leonhard~Schilbach \href{https://orcid.org/0000-0001-5547-8309}{0000-0001-5547-8309}}

\abrtitlerule

\begin{abrabstract}{Abstract}
Neural oscillations are usually studied within single brains, yet human behaviour unfolds between them. Hyperscanning shows that partners converge and diverge in language, movement, physiology and neural activity, but its inter-brain synchrony is measured in 27 ways across 215 studies and can arise from shared input or similar behaviour alone. A single synchrony value says little about where partners are coupled or how. We argue that partners can converge at one level, neural, autonomic, behavioural or relational, while they diverge at another; studies of mother-child, leader-follower and mixed autistic and non-autistic dyads suggest that levels come apart, and the configuration across levels may distinguish forms of interaction. We propose operationalising this arrangement as the time-varying geometry of inter-brain and -body coupling networks, using discrete Ricci curvature to distinguish redundant coupling within dense clusters from bridge-like links; it must be tested against network measures and surrogates. We give four criteria for when inter-brain coupling counts as rhythmic, from a periodic component in each partner to coupling above pairs who never interacted. No neural band in published studies has yet passed all four between partners, and most remain untested. A bibliometric map of 2,199 papers shows that the two fields rarely cite each other. We close with clinical predictions for autism and schizophrenia and a double dissociation between behavioural variant frontotemporal dementia and Parkinson\textquotesingle{}s disease.

\abrkeywords{\textbf{Keywords:} hyperscanning; inter-brain synchrony; inter-brain coupling; interpersonal physiological synchrony; neural oscillations; graph Ricci curvature; second-person neuroscience}
\end{abrabstract}

\abrsec{1. Introduction}

Rhythmic cognition is usually studied within individual brains, but real-world cognition unfolds through coordinated temporal patterns across brains, bodies and environments. Research on single brains has shown how oscillatory neural activity and frequency-specific synchronisation shape perception, attention and memory (Singer, 1993; Buzs\'{a}ki \& Draguhn, 2004; Wang, 2010; Fries, 2015). Yet the brain is embedded in a world \textquotedbl{}full of periodic events\textquotedbl{}, and rhythmic cognition, that is, the temporal organisation of perception (K\"{o}sem et al., 2018; Obleser \& Kayser, 2019), action (Harding et al., 2019) and interaction (Marriott Haresign et al., 2022) by endogenous neural oscillations coupled to exogenous rhythms, extends beyond the individual towards its environment and other people (Engel et al., 2013; Ib\'{a}\~{n}ez, 2022; Ib\'{a}\~{n}ez et al., 2026). Studying oscillations in isolated brains is therefore limited. Humans rarely act alone: we converse, make music, cooperate on tasks and coordinate movements together. These behaviours unfold across multiple bodies and multiple brains. This view is consistent with second-person neuroscience, which treats social cognition as reciprocal engagement (Schilbach et al., 2013; Redcay \& Schilbach, 2019; Bolis et al., 2023; Schilbach \& Redcay, 2025). It also agrees with enactive accounts of participatory sense-making, in which social interaction can partly constitute social cognition (De Jaegher \& Di Paolo, 2007; De Jaegher et al., 2010). On this view, rhythmic cognition is also relational: neural, bodily and interpersonal temporal patterns shape one another.

We start from the premise that rhythmic cognition is constitutively situated: neural oscillations are always embedded in bodily, environmental and social dynamics, and the temporal structure of any single brain reflects its ongoing coupling with the world and with other agents (Ib\'{a}\~{n}ez, 2022; Ib\'{a}\~{n}ez et al., 2026). We often experience the world with and through others, and brain rhythms are always in part responses to an environment that typically includes other agents (De Jaegher \& Di Paolo, 2007; Schilbach et al., 2013; Bolis \& Schilbach, 2020; Veissi\`{e}re et al., 2020). The social environment that entrains a brain is partly constituted by the actions, expectations and temporal styles of the interacting agents themselves. Hyperscanning has made this relational level empirically tractable by recording two or more interacting people at once with electroencephalography (EEG), functional near-infrared spectroscopy (f\abrfN NIRS), magnetoencephalography (MEG) or functional magnetic resonance imaging (fMRI) (Montague et al., 2002; Dumas et al., 2010; Czeszumski et al., 2020). What it measures is inter-brain coupling, any statistical dependence between the brain signals of interacting partners (Hasson et al., 2012; Kingsbury \& Hong, 2020). Box~1 defines it and the few other terms we use.

\begin{abrbox}{Box 1. Terms used in this article}
\begin{itemize}
\item \textbf{Level.} One kind of signal in an interaction: neural, autonomic, behavioural or relational (the sequence of phases in a conversation or relationship, such as greeting, negotiation and repair).
\item \textbf{Shared temporal structure.} Any reliable timing relation between partners\textquotesingle{} signals at one level: in phase, anti-phase, lagged or complementary.
\item \textbf{Coupling.} Any statistical dependency between two signals, directional or otherwise, such as partners\textquotesingle{} heart rates rising and falling together; sequential when one predicts the other\textquotesingle{}s later values (Wass et al., 2020).
\item \textbf{Synchrony.} Phase locking between self-sustained oscillators through their mutual interaction (Hamilton et al., 2026), as when two people walking side by side fall into step. Inter-brain synchrony (IBS) is used only for studies that report it, naming the measure; for behavioural and autonomic measures that do not test phase locking, synchrony keeps the original authors\textquotesingle{} term and means coupling.
\item \textbf{Convergence and divergence.} Coupling and synchrony describe where partners stand at a level; convergence and divergence say which way partners move over time, much like the sign of a first derivative. Convergence: coupling or similarity between partners increases; other authors call this alignment. Divergence: partners increase their differences, in four forms: they (i) couple less, (ii) become less similar in what they do or represent (friends in conversation; Section~3.1), (iii) take asymmetric roles while staying coupled (leader and follower in joint tapping), or (iv) take complementary roles, as when one speaks while the other listens. Convergence may occur at one level or at several, and partners can converge at one level while they diverge at another (Section~3.2).
\item \textbf{Attunement.} In second-person neuroscience, which studies social cognition during real-time interaction (Schilbach et al., 2013), the multi-scale process by which partners adjust their expectations and actions to each other, coordinating behaviour, neural activity and physiology across perception, action, affect and sense-making (Bolis et al., 2023). Misattunement arises when partners\textquotesingle{} expectations or interaction styles do not match at one or more of these scales.
\item \textbf{Coupling architecture.} How coupling is arranged across a network: in communities, groups of sites more strongly linked to each other than to the rest, and in bridges, the few links between communities; it can differ at equal mean coupling (Box~3).
\item \textbf{Rhythm and rhythmic coupling.} A rhythm is a periodic component of one signal (C1-C2, Box~2); coupling between partners is rhythmic if it passes C1-C4. Envelope and intrinsic timescale are defined in Box~2; plain \textquotedbl{}timescale\textquotedbl{} means a duration.
\end{itemize}
\end{abrbox}

Across controlled and naturalistic paradigms, such coupling, often termed inter-brain synchrony (IBS), has been linked to joint attention, turn-taking, cooperation, communication, social learning and emotional sharing (Dumas et al., 2012; Wass et al., 2020; Dumas \& Fairhurst, 2021; Kelsen et al., 2022; Balconi et al., 2023). Yet the interpretation of IBS remains nontrivial. The construct has no agreed definition (Holroyd, 2022), covers phenomena with different origins (Novembre et al., 2026) and is measured in 27 ways across 215 studies (Hakim et al., 2023). Inter-brain coupling depends on task structure, measurement modality, relationship context and analysis choices (Mayo \& Gordon, 2020; De Felice et al., 2025; Gordon \& Bartsch, 2026; Merritt \& Bolis, 2026); behavioural similarity alone can generate IBS (Hamilton \& Konvalinka, 2026). A single synchrony value therefore cannot say at which level partners are coupled (Box~1), how that coupling is arranged, or whether it is rhythmic. Successful coordination may depend on the flexible regulation of attunement and misattunement over time, for which maximal synchrony is neither necessary nor sufficient (Bolis et al., 2017, 2026; Dumas \& Fairhurst, 2021). Misattunement can then be a productive phase of interaction, when it opens space for exploration, repair and transformation (Bolis et al., 2026; Merritt \& Bolis, 2026).

The two literatures have grown up largely apart. A bibliometric analysis of 2,199 papers indexed by OpenAlex from 2010 to 2025 (Fig.~1; Supplementary Appendix~A.1) quantifies the relationship between them (an earlier scientometric review mapped hyperscanning alone; Carollo \& Esposito, 2024). Both fields grew steadily (Fig.~1a), yet citation flow between them is sparse in both directions: a paper cites an eligible paper from the other field at about a tenth of the rate, or less, at which it cites one from its own field (Fig.~1b), although some institutions contribute to both (Supplementary Fig.~S1). The two fields hold largely separate vocabularies: social terms appear almost only in hyperscanning abstracts (Fig.~1c), whose authors name the coupling itself in at least 18 ways, eight of them outside our search terms (Fig.~1d), so the same conceptual territory is described in separate languages. Tests that would show coupling to be rhythmic (Box~2), such as aperiodic correction, surrogate pairs or lagged coherence, are each named in fewer than 2\% of abstracts in either field. These conclusions hold under a stricter query without the two most generic search terms, which raises the share of hyperscanning papers that study coupling across brains to 93\%, although hyperscanning papers, more numerous than rhythmic-cognition papers in 2010 and from 2023 under the main query, then outnumber them in no year (Supplementary Appendix~A.1). A multi-scale, second-person neuroscience can close this gap by placing single-brain oscillatory mechanism within the relational context that hyperscanning measures, and by treating the temporal dynamics of brains, bodies, dyads, groups and cultures as mutually constraining levels of one interaction (Vygotsky, 1978; De Jaegher \& Di Paolo, 2007; Bolis \& Schilbach, 2020; Dumas \& Fairhurst, 2021; Bolis et al., 2023).

\begin{figure}[tbp]
\centering
\includegraphics[width=\linewidth]{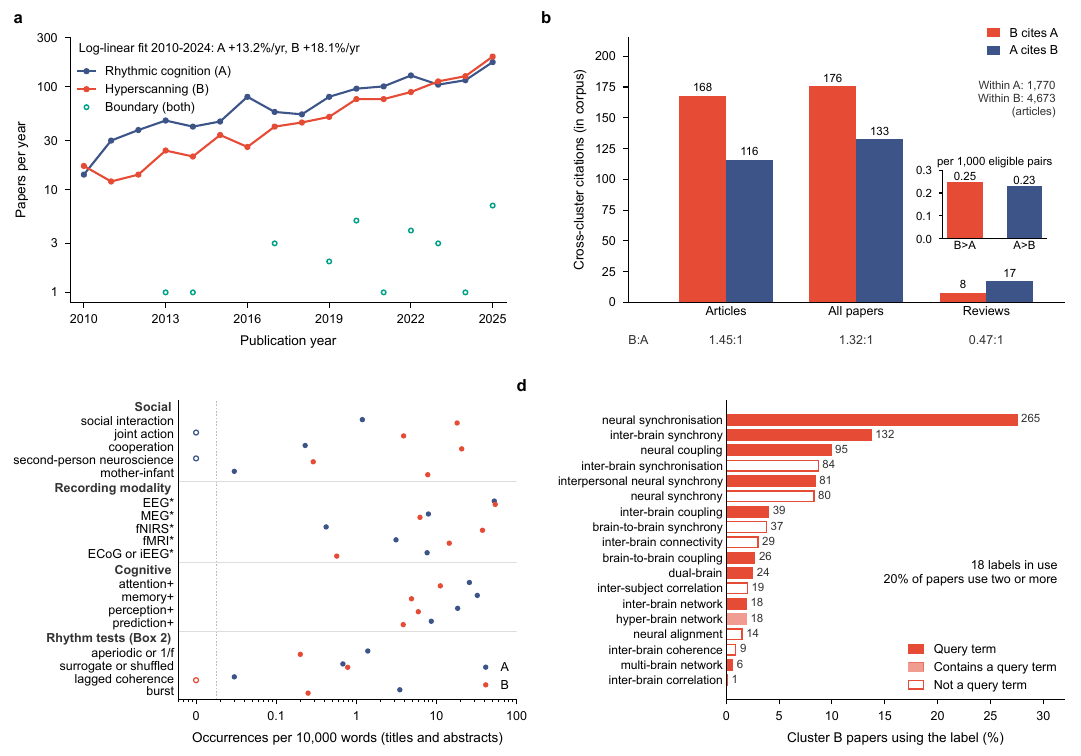}
\caption*{\textbf{Fig.~1. Rhythmic-cognition and hyperscanning research grow in parallel, rarely cite each other and name inter-brain coupling in many ways.} Bibliometric map of 2,199 OpenAlex papers, 2010\nobreakdash-2025: 1,208 rhythmic cognition (Cluster A), 963 hyperscanning (Cluster B) and 28 boundary papers meeting both inclusion rules (Supplementary Appendix~A.1). \textbf{a}, Papers per year (log scale). \textbf{b}, Citations between clusters, with the B:A ratio below each pair; inset, citations per 1,000 eligible pairs. \textbf{c}, Term use per 10,000 words of titles and abstracts; open circles, left of the dotted break, mark zero. EEG, electroencephalography; MEG, magnetoencephalography; f\abrfN NIRS, functional near-infrared spectroscopy; fMRI, functional magnetic resonance imaging; ECoG, electrocorticography; iEEG, intracranial EEG. *, Cluster B papers must name one of these modalities; +, Cluster A papers entering through a broad term must name one of these terms. \textbf{d}, Coupling labels in Cluster B papers: filled, query term; pale, contains a query term; open, outside the query.}
\end{figure}

A brief conversational exchange illustrates the point. One speaker asks \textquotedbl{}Are you coming?\textquotedbl{} and another replies \textquotedbl{}Yes\textquotedbl{}. At the neural level, each listener\textquotesingle{}s auditory cortex tracks the syllabic rhythm of the question over hundreds of milliseconds (Peelle \& Davis, 2012). At the behavioural level, turn-taking organises the response: across languages, the gap between turns is typically a few hundred milliseconds (Stivers et al., 2009; Levinson, 2016). At the autonomic level, most smooth turns begin just after the next speaker inhales, and partners\textquotesingle{} breathing is coordinated in short windows around turn transitions but not across the conversation as a whole (Rochet-Capellan \& Fuchs, 2014). At the relational level, the meaning of \textquotedbl{}yes\textquotedbl{} depends on shared expectations, prior context and the evolving social frame. Interpersonal attunement can be understood as a multi-scale process through which social rhythms are internalised as bodily, affective and neural expectations, that is, patterns of anticipation and action that first take shape between people, while these expectations are externalised again through action, communication and coordinated participation in shared worlds (Vygotsky, 1978; Bolis \& Schilbach, 2020; Bolis et al., 2023; Section~4). Active-inference accounts provide a complementary perspective on that loop by describing how (ambiguous) expectations about an interaction partner are tested and refined through action (Lehmann et al., 2024). At broader developmental and cultural scales, even the most immediate interactional rhythms are shaped by internalised histories of social participation, including shared norms, communicative conventions and culturally patterned modes of attunement. These levels jointly set when, how and at which scale two agents can engage with each other. Only some of them meet the criteria for a rhythm in Box~2. In an interaction, we can thus be together and apart at the same time, on different levels of description: turn timing is tightly coordinated while breathing, over the conversation as a whole, is not.

Recent integrative accounts relate coordination across levels in different ways. Klimesch (2018) and Gittelman (2026) order brain and bodily rhythms by frequency within one individual, Klimesch in one hierarchy with fixed ratios between them. Hamilton et al. (2026) arrange neural, behavioural and physiological coordination by timescale and define synchronisation at the level of signals, the definition we adopt. Varlet and Richardson (2026) treat the dyad as one system indexed by relative phase, which leaves open when its coupling counts as rhythmic. Mayo and Gordon (2020) treat moving in and out of synchrony as adaptive, and Lettieri (2026) notes that modalities may disagree. M\"{u}ller (2026) predicts that coordination is strongest when partners couple at several levels at once, and Wolff and Dumas (2026) read a mismatch between partners\textquotesingle{} intrinsic timescales as breakdown. We propose an alternative perspective: levels that come apart can be informative, and rhythmicity is tested before it is assumed (Box~2). Coupling of equal mean strength can also differ in its architecture, which we suggest measuring with discrete (graph) Ricci curvature (Section~5). Building on recent formalisations of convergence and divergence (Bolis et al., 2026; Merritt \& Bolis, 2026), we treat these modes as complementary moments in an ongoing interactional process: social coordination depends both on converging and on preserving differences that allow exploration, repair and flexible adaptation. Social coordination need not take the form of symmetric synchrony; partners may become attuned through complementary roles, asymmetric influence and temporally shifted contributions, as in many forms of joint action (Keller et al., 2014; Richardson et al., 2015), and divergence at one level can serve the interaction while another level converges.

Convergence and divergence at a level are both judged against the change in condition-matched pseudo-dyads, pairs re-formed from people who never interacted; these claims need only criterion C4 of Box~2 (Section~3; Fig.~2c). Ricci curvature is positive for a link whose two ends share many neighbours and negative for a bridge between clusters (Box~3; Section~5; Fig.~2b); we hypothesise that it tracks how dyads move between convergence and divergence. Curvature can ask how interactional networks reorganise over time as well as whether brains synchronise. Box~2 asks when coupling between partners is rhythmic, and Table~1 gathers the evidence band by band.

\abrsec{2. When is coupling across brains rhythmic?}

\begin{abrbox}{Box 2. When does inter-brain coupling count as rhythmic?}
Criteria for oscillations in one brain (Donoghue et al., 2022) and the signal-level definition of synchronisation (Hamilton et al., 2026) do not cover two brains; C2, C4 and C6 add tests for pairs.

\textbf{Part A. Five signal concepts.}

\begin{itemize}
\item \textbf{Oscillation:} a periodic component of one signal, seen as a spectral peak above the aperiodic background (the smooth fall of power with frequency), with phase predictable over several cycles (Donoghue et al., 2020).
\item \textbf{Envelope:} the slower rise and fall of an oscillation\textquotesingle{}s amplitude (Klimesch, 2018), compared between brains by amplitude-envelope coupling (AEC; Zamm et al., 2018); phase measures such as the phase-locking value (PLV) do not use it.
\item \textbf{Temporal modulation:} change over time in a signal property or in coupling strength; rhythmic only if it passes C1-C2.
\item \textbf{Network dynamics:} change over time in how a coupling network across both brains is arranged; rhythmic only if it passes C7.
\item \textbf{Intrinsic timescale (INT):} the decay time of a signal\textquotesingle{}s autocorrelation, expressed in seconds (Gao et al., 2020; Wolff et al., 2022).
\end{itemize}

\textbf{Part B. Criteria.} Values marked * are our proposed defaults.

\begin{itemize}
\item \textbf{C1 Periodic component.} A peak above the aperiodic fit in each partner. Differing peaks call for n:m phase locking, because same-frequency measures are then biased (Avendano-Diaz et al., 2026).
\item \textbf{C2 Rhythmicity.} Lagged coherence (how well phase predicts phase three cycles later) exceeds the 95th percentile of 1,000 phase-shuffled surrogates* (Fransen et al., 2015), in each partner and in their phase difference. For events such as conversational turns, the variability of intervals falls below a Poisson null.
\item \textbf{C3 Sustained or bursting.} The oscillation is sustained, or bursts co-occur in both partners and pass C2.
\item \textbf{C4 Partner-specific.} Coupling exceeds condition-matched pseudo-dyads and behaviour-matched controls (Burgess, 2013; Hamilton \& Konvalinka, 2026), with each partner\textquotesingle{}s aperiodic exponent (the steepness of that fall) and their similarity as covariates. Lagged coupling is tested against time-shifted pseudo-dyads, naturalistic data against surrogates from the same interaction state.
\item \textbf{C5 Entrainment.} The adjustment of an endogenous rhythm to an exogenous pacer, here the partner: phase adjustment outlasts the input and depends on the frequency mismatch (Duecker et al., 2024). A rhythm that follows input only while it lasts is tracking (Obleser \& Kayser, 2019).
\item \textbf{C6 Nesting across brains (hypothesis).} Both signals pass C1-C2, and a shared slow phase predicts fast coupling between partners beyond same-frequency coupling and each partner\textquotesingle{}s own nesting, against surrogates that keep slow drifts.
\item \textbf{C7 Rhythmic network dynamics.} In windows of at least five cycles of the level\textquotesingle{}s slowest rhythm*, an architecture measure passes C1-C2 against a null of unchanging coupling (Zalesky \& Breakspear, 2015); otherwise, time-varying architecture.
\end{itemize}

\textbf{Default rule.} Coupling is rhythmic if it passes C1-C4; entrainment also needs C5, nesting C6. A process without a spectral peak is described by its INT, with windows of at least five INTs*. Phases of an interaction, such as initial orientation, mutual attunement and consolidation, count as slow regimes. Convergence or divergence at a level needs only C4. Passing C1-C4 does not show that an oscillator generates the rhythm (Doelling \& Assaneo, 2021).
\end{abrbox}

In conversation, the interaction unfolds through several processes at once, over milliseconds, seconds and minutes (Hamilton et al., 2026). Brain activity tracks phrases at 0.6\nobreakdash-1.3~Hz, words at 1.8\nobreakdash-3~Hz and syllables at 2.8\nobreakdash-4.8~Hz (Keitel et al., 2018). The resting heart beats at about 1~Hz and breathing cycles at 0.15\nobreakdash-0.4~Hz; the low-frequency band of heart-rate variability (HRV), with the blood-pressure (Mayer) waves, has periods of 7\nobreakdash-25~s (Julien, 2006). These ranges overlap (Fig.~2c): phrasal tracking shares its range with the heartbeat, and the periods analysed in two f\abrfN NIRS hyperscanning studies, 3.2\nobreakdash-12.8~s and about 10\nobreakdash-24~s (Cui et al., 2012; Hirsch et al., 2017), overlap HRV and Mayer waves. Frequency alone therefore cannot tell at which level partners are coupled.

Shared input can make two brains\textquotesingle{} activity similar without any interaction: during storytelling, speaker-listener coupling partly reflected each brain\textquotesingle{}s tracking of the speech (P\'{e}rez et al., 2017). Coupling that rises during live, reciprocal engagement (Noah et al., 2020) is partner-specific only if it exceeds condition-matched pseudo-dyads (Box~2, C4), a test that Koul et al. (2023) met: coupling emerged only in real dyads and followed their spontaneous behaviour.

In f\abrfN NIRS hyperscanning, heartbeat, breathing and blood-pressure signals must be removed before coupling is read as neural (Nozawa et al., 2016). Within one brain, infra-slow arousal fluctuations travel as waves that shift which networks are relatively in phase (Raut et al., 2021). We propose, as a case of C6 (Box~2), that these cycles create windows of susceptibility, in which partners\textquotesingle{} neural responses converge more readily at some phases than at others, beyond surrogates that keep each partner\textquotesingle{}s slow drifts.

Within one brain, syllable onsets reset delta and theta phase in auditory cortex, and that phase modulates gamma amplitude (Gross et al., 2013). Between brains, cross-frequency coupling has been reported in one guitar quartet (M\"{u}ller \& Lindenberger, 2024), and drifts common to both signals can produce it with no physiological link (Aru et al., 2015). We therefore treat nesting across brains as a hypothesis (Box~2, C6), whose test must beat two models: theta coupling between brains with theta-gamma nesting within each (Moreau et al., 2022), and slow speech rhythms modulating fast neural activity in each brain (Gross et al., 2013). Whether slower coupling between brains governs faster coupling is untested. Breathing may supply such a slow phase: in duets, inter-brain coupling was stronger during inhalation (Yi \& Palmer, 2026b, preprint), although shared speech onsets and articulation artefacts could produce this too.

A long INT need not mean a slow oscillation; Wolff and Dumas (2026) propose that a region\textquotesingle{}s INT limits how long a stretch of interaction it can integrate. Table~1 extends spectral fingerprints, a frequency and a network that together mark a cognitive operation (Siegel et al., 2012), to interaction; as peaks vary between people (Donoghue et al., 2020), its bands are a starting point. Section~3 makes predictions for beta, delta and alpha. Gamma and theta have none yet, because scalp gamma is vulnerable to muscle artefact and inter-brain theta partly reflects shared speech input (P\'{e}rez et al., 2017). In ten pairs of friends solving a puzzle, EEG peaks appeared in under 6\% of theta and 10\% of alpha estimates, theta coupling did not exceed shuffled pseudo-dyads, and alpha coupling did, but varied with the similarity of the partners\textquotesingle{} aperiodic exponents (Valenzuela et al., 2026); with C2 and C3 untested, neither band shows rhythmic coupling (Table~1).

Preferred ranges also depend on the domain: the amplitude modulations of speech peak near 5~Hz and those of music near 2~Hz (Ding et al., 2017). Music makes explicit how coordination emerges from temporal structure at several scales (Ib\'{a}\~{n}ez et al., 2026). Musical interaction depends on the coupling of fast acoustic events (a single note), phrasing (emphasis and pauses), slower affective trajectories (the mood of a song) and shared expectations between performers and listeners. Similarly, social interaction requires the coordination of neural, bodily, behavioural and semantic signals across levels, and that coordination calls for a vocabulary that captures structure as well as strength.

\begin{abrtable}{\scriptsize}{12}
\begin{longtable}{@{}>{\abrcell}p{0.163\abrtabw}>{\abrcell}p{0.121\abrtabw}>{\abrcell}p{0.129\abrtabw}>{\abrcell}p{0.153\abrtabw}>{\abrcell}p{0.121\abrtabw}>{\abrcell}p{0.161\abrtabw}>{\abrcell}p{0.152\abrtabw}@{}}
\abrtablecaption{7}{\textbf{Table~1. Social interaction signals: where and in which tasks partner coupling is reported, and whether it is periodic and rhythmic.}}\\\addlinespace[5pt]
\toprule
\textbf{Signal: range (modality)} & \textbf{Regions} & \textbf{Reported task contexts} & \textbf{Evidence} & \textbf{Periodic within each person} & \textbf{Rhythmic coupling between partners (C1-C4)} & \textbf{Alternative explanation or dissociation} \\
\midrule
\endfirsthead
\toprule
\textbf{Signal: range (modality)} & \textbf{Regions} & \textbf{Reported task contexts} & \textbf{Evidence} & \textbf{Periodic within each person} & \textbf{Rhythmic coupling between partners (C1-C4)} & \textbf{Alternative explanation or dissociation} \\
\midrule
\endhead
\endfoot
\bottomrule
\endlastfoot
\abrgroupsep
\abrgroup{7}{\textbf{A. Neural bands (EEG/MEG)}} \\*
Gamma, \textgreater{}30~Hz & Temporo-parietal; superior temporal sulcus; right posterior (S) & Couples in free interaction; mothers and children viewing their own interactions; duet pianists planning a tempo & I (Kinreich et al., 2017; Levy et al., 2017; Gugnowska et al., 2022, amplitude-based) & Possible & Untested & Could follow from theta coupling between brains with theta-gamma coupling within each (Moreau et al., 2022); no prediction for this band yet \\
\abrrowsep
Beta, 13\nobreakdash-30~Hz & Sensorimotor (S); right posterior middle temporal gyrus & Synchronised tapping; motor coordination; positive and negative couple interactions & C (Novembre et al., 2017, 20~Hz dual stimulation); I (Yun et al., 2012; Djalovski et al., 2021; Schneider et al., 2026) & Possible & Untested & Prediction for this band: Section~3 \\
\abrrowsep
Alpha/mu, 8\nobreakdash-13~Hz (infants about 6\nobreakdash-9~Hz) & Right centro-parietal (S); frontal (S) & Imitation; leader-follower tapping; turn-taking without sight; cooperative puzzle & I (Dumas et al., 2010; P\'{e}rez et al., 2019; Moreau et al., 2024; Valenzuela et al., 2026); D (Konvalinka et al., 2014) & Possible at rest (peaks in 98\% of estimates); rare during cooperation (10\%; Valenzuela et al., 2026) & Fail in one test: few peaks during cooperation (C1); coupling exceeded pseudo-dyads but varied with aperiodic similarity (C4 open) & Dissociates from tap timing (Konvalinka et al., 2014) and from higher bands (Dumas et al., 2010); prediction for this band (role swap): Section~3 \\
\abrrowsep
Theta, 4\nobreakdash-8~Hz (syllable tracking 2.8\nobreakdash-4.8~Hz, overlapping theta) & Precuneus; temporal and lateral parietal (S) & Alternating speech; guitar duets; cooperative puzzle & W (Keitel et al., 2018; Assaneo \& Poeppel, 2018); I (Lindenberger et al., 2009; Yun et al., 2012; Kawasaki et al., 2013, amplitude-based) & Possible: peaks in under 6\% of estimates during cooperation (Valenzuela et al., 2026) & Fail in one test: few peaks during cooperation (C1), not partner-specific (C4) (Valenzuela et al., 2026); otherwise untested & Could follow from each partner\textquotesingle{}s tracking of shared speech (P\'{e}rez et al., 2017); no prediction for this band yet \\
\abrrowsep
Delta, 1\nobreakdash-4~Hz (phrase tracking 0.6\nobreakdash-1.3~Hz, word tracking 1.8\nobreakdash-3~Hz) & Left premotor (tracking); frontal and central (S) & Narratives; guitar duets; small talk between strangers & W (Keitel et al., 2018; Ding et al., 2016); I (S\"{a}nger et al., 2012; P\'{e}rez et al., 2017; Fornari et al., 2026) & Possible & Untested & Prediction for this band: Section~3 \\
\abrgroupsep
\abrgroup{7}{\textbf{B. Bodily, behavioural, haemodynamic and relational signals}} \\*
Heartbeat, about 1~Hz (ECG) & - & Mother-infant episodes of affect and vocal synchrony; fire-walking ritual & I (Feldman et al., 2011; Konvalinka et al., 2011, heart-rate dynamics, range not matched) & Pass & Possible: episodic, lags under 1~s & Overlaps phrasal speech tracking in range \\
\abrrowsep
Respiration, 0.15\nobreakdash-0.4~Hz, 2.5\nobreakdash-6.7~s & Limbic, within-brain (Zelano et al., 2016) & Dialogue turns; choir singing; music duets & D/I (McFarland, 2001; M\"{u}ller \& Lindenberger, 2011; Rochet-Capellan \& Fuchs, 2014); C (Yi \& Palmer, 2026a) & Pass & Possible: local to turn transitions, absent conversation-wide & Could follow from speech onsets heard by both partners \\
\abrrowsep
HRV low-frequency band and Mayer waves, 7\nobreakdash-25~s (Julien, 2006); HRV synchrony analysed in bands spanning 2\nobreakdash-24~s (Wienhold et al., 2026) (ECG) & - & First encounter; co-presence; separation & I (Wienhold et al., 2026) & Possible: Mayer waves may be transient responses & Possible & Fast and slow HRV bands can follow opposite trajectories (Wienhold et al., 2026) \\
\abrrowsep
Turn-taking: turns of seconds, short gaps (behaviour) & - & Conversation in ten languages; felt connection & I (Stivers et al., 2009; Levinson, 2016; Templeton et al., 2022) & Possible: quasi-periodic, turn length varies & Untested & Quasi-periodic only if the variability of inter-turn intervals falls below a Poisson null (Box~2, C2) \\
\abrrowsep
Haemodynamic coupling, about 3\nobreakdash-24~s (f\abrfN NIRS) & Left inferior frontal; right superior frontal; frontal, temporal and parietal; frontopolar & Face-to-face dialogue; cooperation; eye contact; group talk & I (Jiang et al., 2012; Cui et al., 2012; Nozawa et al., 2016; Hirsch et al., 2017) & Fail: band set by task timing & Fail: time-varying coupling & Could follow from systemic physiology (Nozawa et al., 2016); dissociates from autonomic synchrony (Nguyen et al., 2021; Reindl et al., 2022) \\
\abrrowsep
Arousal, below about 0.1~Hz; coherence with respiratory variation strongest at 0.01\nobreakdash-0.05~Hz, 20\nobreakdash-100~s (fMRI) & Brain-wide travelling waves, within-brain & Rest (within-brain) & W (Raut et al., 2021) & Possible: slow regime by default & Untested & Hypothesis, a case of C6 (Box~2) \\
\abrrowsep
Relational phases, minutes (fMRI pattern similarity) & Neural response patterns & Conversation between friends and between strangers & I (Speer et al., 2024) & Fail: slow regime & Fail: slow regime & Not graded: slow regime \\
\end{longtable}
\end{abrtable}

\begin{abrnote}
\textit{Notes.} Ranges are adult values; neural bands use conventional limits, and infant bands lie lower (Leong et al., 2017). Speech-tracking ranges (Keitel et al., 2018) straddle conventional band limits and are listed with the nearest band. Evidence: W, tracking within one brain; D, within-brain effect recorded in dyads; I, coupling between partners; C, causal manipulation. S, sensor-level location. ECG, electrocardiography; HRV, heart-rate variability. Verdicts: pass, possible or fail; the coupling column adds untested where no study reports the criterion. \textquotedbl{}Fail in one test\textquotedbl{} means the single study that tested the criteria found a failure; \textquotedbl{}open\textquotedbl{} means a criterion was tested but not resolved; \textquotedbl{}time-varying\textquotedbl{} means coupling changes over time without passing C1-C2 (Box~2, Part A). Phase measures such as the phase-locking value (PLV) ask whether two signals keep a constant phase relation; amplitude-envelope coupling (AEC, marked amplitude-based) asks whether their power rises and falls together. Sample sizes, tasks, metrics and controls for every row are in Supplementary Table~S2.
\end{abrnote}

\begin{figure}[tbp]
\centering
\includegraphics[width=\linewidth]{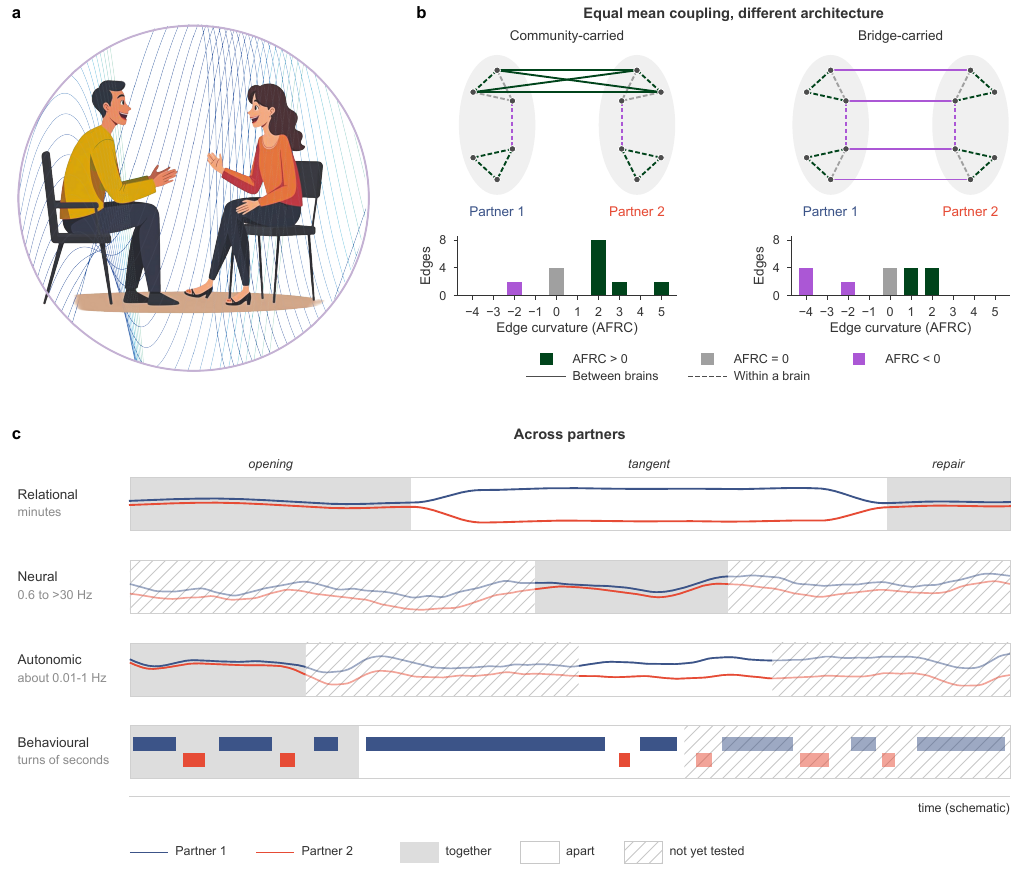}
\caption*{\textbf{Fig.~2. Across partners, coupling of equal mean strength can differ in architecture.} \textbf{a}, Drawing of a conversation between two partners; the wavy lines stand for rhythms at several timescales. \textbf{b}, Two toy graphs with the same mean coupling, within-brain edges and degree distribution. Nodes, recording sites in two brains (grey ovals); edges dashed within a brain, solid between brains. Edge colour, sign of augmented Forman-Ricci curvature (AFRC; Box~3): green, positive; grey, zero; purple, negative. Lower plots, number of edges at each AFRC value. Left, community-carried, proposed for convergence; right, bridge-carried, proposed for divergence; neither has yet been tested in recorded dyads (Section~5). \textbf{c}, One strip per level (neural, autonomic, behavioural) under a relational thread through an opening, a tangent and a repair (following Speer et al., 2024). Grey, partners together at a level; white, apart; hatched, not yet tested against condition-matched pseudo-dyads (Box~2, C4). In the behavioural strip, bars mark each partner\textquotesingle{}s turns; lines and bars are paler where not yet tested. Under each level name, its typical range (Table~1); the ranges overlap. Change points differ between levels. Within each partner, by contrast, coupling between levels has been studied (for example, Zelano et al., 2016; Ib\'{a}\~{n}ez \& Northoff, 2024). Partner 1, blue; Partner 2, red. Schematic; no data.}
\end{figure}

\abrsec{3. Together and apart: level-specific convergence and divergence}

\abrsubsec{3.1 What converges and what diverges}

Interacting systems rarely occupy a fixed state of \textquotedbl{}being synchronised\textquotedbl{} (Schilbach \& Redcay, 2025). Social interaction is marked by a continual modulation of closeness and separation, moments when partners\textquotesingle{} signals fall into step, and moments when they drift apart, a dynamical logic that can also be observed in music. The idea that partners move in and out of synchrony during an interaction is well established, and moving out of synchrony may itself be adaptive (Mayo \& Gordon, 2020; see also Section~1 above). A level-specific view helps to make sense of these shifting patterns by showing how convergence and divergence emerge at different levels and for different functional reasons.

We propose that partners can be both \textquotedbl{}together\textquotedbl{} and \textquotedbl{}apart\textquotedbl{} at the same time, at different levels: in a duet, the players\textquotesingle{} brains may couple more while their timing drifts apart (Section~3.2). The configuration across levels may tell apart interactions that look alike at any one level.

Convergent episodes at a level correspond to phases when partners move into a jointly structured temporal frame there: neural oscillations align to shared cues, behaviours lock into complementary timing, or autonomic rhythms co-regulate (Reddan et al., 2020). Functionally, convergence reduces interpersonal uncertainty: each partner anticipates the other\textquotesingle{}s contributions more easily because a shared temporal structure (Box~1) narrows the space of plausible next actions. Divergent episodes serve a complementary function: they support and prompt exploration, role differentiation, perspective shifting, repair and the generation of new meanings (Dumas \& Fairhurst, 2021; Bolis et al., 2026). The marker of adaptive coordination is therefore flexible transitions between convergence and divergence. Dynamical models anticipate this pattern of assembling and disassembling coordination: coupled units synchronise just long enough to accomplish a subgoal and then separate, which prevents rigidity and makes room for novelty and flexible role-taking (Nowak et al., 2017). Brief episodes of mutual gaze punctuate conversation, marking the rise and fall of shared attention (Wohltjen \& Wheatley, 2021). In conversations recorded with fMRI in 60 dyads, strangers converged over time in their neural response patterns and topics while friends diverged, branching into tangents; strangers enjoyed the conversation more the more it resembled the friends\textquotesingle{} exploratory pattern (Speer et al., 2024). Divergence between friends may reflect trust in the relational substrate and the freedom to explore without continual realignment (Christov-Moore et al., 2023).

\abrsubsec{3.2 Levels can come apart}

These levels are analytically separable but intertwined in real interaction. Coupling between brains is always mediated, through speech, gaze, gesture, touch or a shared environment, and can arise without any causal path running directly from one cortex to the other. Within one brain, fast activity tends to synchronise nearby neurons and slower activity larger, distributed networks (von Stein \& Sarnthein, 2000); whether this nesting of temporal and spatial scales holds between two brains is untested (Box~2, C6). In the four patterns that follow, levels move apart, but none of the studies combines condition-matched pseudo-dyads with behaviour-matched controls, so they motivate the claim without yet meeting C4 (Supplementary Table~S2).

Coupling can appear at one level and be absent at another. In 34 mother-child and 34 stranger-child dyads (f\abrfN NIRS and ECG), neural synchrony was higher with mothers than with strangers, whereas autonomic synchrony did not differ (Reindl et al., 2022). In the same dyads, autonomic and neural synchrony were positively associated during competition and not during cooperation, suggesting that the relationship between the two levels is context-dependent. In 69 mother-infant dyads, greater physical proximity and longer durations of maternal affectionate touch were associated with higher neural synchrony and not with higher synchrony of respiratory sinus arrhythmia (Nguyen et al., 2021). Mixed autistic and non-autistic dyads imitated each other with movement synchrony comparable to that of control dyads, while their inter-brain synchrony in the lower alpha band was lower (Moreau et al., 2024; Section~6).

Brain and behaviour can move in opposite directions. In 88 musicians playing duets, instructed in-phase and anti-phase breathing both raised inter-brain phase locking and felt closeness while lowering the synchrony of the partners\textquotesingle{} timing (Yi \& Palmer, 2026b, preprint).

Bands can also differ in direction. During spontaneous imitation of hand movements, alpha-mu coupling (8\nobreakdash-13~Hz) linked the same centro-parietal region in both brains, while coupling in higher bands was asymmetric, possibly reflecting the roles of model and imitator (Dumas et al., 2010). During synchronised tapping, leaders showed stronger frontal alpha suppression than followers in eight of nine pairs (Konvalinka et al., 2014). In heart-rate variability, the bands moved apart over time. In 50 dyads, the fastest band of heart-rate variability synchrony (2\nobreakdash-4~s) peaked at first encounter and then declined, while slower bands rose as partners sat together and talked (Wienhold et al., 2026).

Two bands in Table~1 lend themselves to a test. Beta coupling (13\nobreakdash-30~Hz) should track movement onsets, since in-phase 20~Hz dual stimulation improved movement synchrony (Novembre et al., 2017); the higher beta synchrony in positive couple interactions (Schneider et al., 2026; Section~3.3) should then shrink once motor timing is matched. Delta coupling (1\nobreakdash-4~Hz) should rise with the rate of turn exchange; in 123 stranger pairs, interaction raised it beyond what motor synchrony explained, while manipulated closeness left it unchanged (Fornari et al., 2026).

\abrsubsec{3.3 Whether coupling helps depends on task and level}

The value of coupling at a level depends on the task and, we propose, on the other levels. In high-conflict marital discussions, greater physiological linkage between spouses went with lower marital satisfaction (Levenson \& Gottman, 1983). Across studies of interpersonal physiology, higher synchrony has gone with negative outcomes, such as escalating conflict, as well as positive ones (Palumbo et al., 2017). In romantic couples, sensorimotor inter-brain synchrony was greater in conflict than in supportive discussion and tracked the arousal of the topic (Long et al., 2022), whereas in other couples beta synchrony was higher in positive than in negative interactions (Schneider et al., 2026). In face-to-face economic games, stronger skin-conductance synchrony went with more successful cooperation in a prisoner\textquotesingle{}s dilemma with symmetric roles (Behrens et al., 2020) and with a smaller share returned by the trustee in a trust game with asymmetric roles (Diana et al., 2026). Convergence may therefore help in symmetric exchanges and carry costs where roles are asymmetric or where partners need to diverge to repair a misunderstanding or explore new content (Speer et al., 2024; Bolis et al., 2026). Coupling at any one level is one observable trace of an ongoing negotiation between convergence and divergence across levels of interaction.

\abrsubsec{3.4 Free conversation: shared turn timing, asymmetric roles}

Return to the exchange \textquotedbl{}Are you coming?\textquotedbl{} \textquotedbl{}Yes.\textquotedbl{} (Section~1). The timing of turn-taking is tightly coordinated: replies arrive within a few hundred milliseconds, and faster replies predict how connected partners feel (Templeton et al., 2022). At the neural level, coupling counts only if it exceeds that of pseudo-dyads that preserve stimulus structure, after removing the brain response that any listener shows at each speech onset (Box~2, C4).

While timing is shared, roles stay asymmetric. In spontaneous conversation recorded intracranially, activity encoding each word\textquotesingle{}s meaning appeared in the speaker\textquotesingle{}s brain before the word and in the listener\textquotesingle{}s brain shortly after (Zada et al., 2024). In classrooms, student-teacher alpha synchrony predicted learning when the students lagged the teacher by about 300~ms (Davidesco et al., 2023). Asymmetric roles call for directed or lagged measures tested against time-shifted pseudo-dyads, such as sequential coupling (Wass et al., 2020; Marriott Haresign et al., 2022), Granger causality, transfer entropy or PCMCI (Silfwerbrand et al., 2024; Shadaydeh et al., 2025). This is the directionality problem in hyperscanning (Markus \& Shamay-Tsoory, 2024): measures that ignore direction, including the network measures of Section~5, are symmetric by construction; they reveal coupling but not how influence flows.

\abrsubsec{3.5 Shared goals and distinct roles}

We compare levels by expressing coupling at each level as a z-score against that level\textquotesingle{}s condition-matched pseudo-dyads; two levels dissociate when one lies reliably above its pseudo-dyads while the other lies below them or within an equivalence bound set in advance. A dissociation between f\abrfN NIRS coherence and ECG synchrony may arise from the measures alone, so the baseline is the same contrast between two measures of one level, such as phase locking and amplitude-envelope coupling in one band. With shared input, task structure and behavioural similarity controlled (Burgess, 2013; Hamilton \& Konvalinka, 2026), dissociations between levels should exceed this baseline; M\"{u}ller\textquotesingle{}s (2026) multilayer amplification account instead predicts stronger, more stable coordination whenever partners couple at more levels.

Where partners share a goal and take different roles, convergence should appear in measures of the goal and divergence in measures of the roles. Distinct roles can help partners coordinate: in dual EEG, partners synchronised sound modulations better with distinct sounds and designated leader and follower roles, with no interaction between the two factors (Varlet et al., 2026). By contrast, leader-follower relationships emerged spontaneously in the joint-tapping study of Konvalinka et al. (2014), where leaders displayed greater frontal alpha suppression and role swapping was never manipulated. Assigning and swapping leadership roles within a session should therefore produce a change point in frontal alpha suppression and reverse the alpha-band phase lead that marked the leading partner in music duets (Yi \& Palmer, 2026b, preprint), with none in the strength of tap-timing coupling.

\abrsec{4. Coupling with others and coupling within}

Physiological rhythms (heart rate, respiration, vagal tone, electrodermal fluctuations) set temporal boundary conditions within which neural and behavioural coupling can emerge (Ib\'{a}\~{n}ez \& Northoff, 2024). All of them show interpersonal coupling under the right conditions, yet neural and autonomic synchrony often come apart (Nguyen et al., 2021; Reindl et al., 2022; Section~3.2). Unlike Klimesch (2018; Section~1), we assume no fixed frequency ratios and no nesting between brain and bodily rhythms. Ib\'{a}\~{n}ez and Northoff (2024) propose that each region\textquotesingle{}s intrinsic timescale (INT; Box~2, Part A) sets the window over which it integrates input: slower association regions integrate bodily signals with contextual predictions, while faster sensory regions support rapid updating in response to external cues. Extended to two people, convergence between partners depends on matching external rhythms such as speech or gaze, and on whether their bodily states change at compatible speeds.

Attuning to a partner may require each person to assign lower precision (confidence) to regularities within their own body so as to attend to regularities between the partners (Bolis et al., 2017; Bolis \& Schilbach, 2020), which would weaken coupling between bodily rhythms within each person. When partners synchronised their breathing, their heart rhythms came into phase, while within each partner breathing and heart rhythm moved further out of phase, most clearly in the partner who adapted (Konvalinka et al., 2026). In a spontaneous movement task, synchrony between partners predicted more positive affect and weaker self-regulation of affect, while synchrony within each person tended to go the other way (Galbusera et al., 2019). In 55 triads working as teams, by contrast, synchrony within each person was positively associated with synchrony between people in heart rate, respiration and electrodermal activity (Erez et al., 2026, preprint). The two relations may trade off in dyads and rise together in larger groups, although the studies also differ in instruction, signals and analysis. In a network whose nodes are each partner\textquotesingle{}s breathing and heart rate, a trade-off would strengthen edges between partners and weaken edges within each, changing the architecture at equal mean coupling (Section~5).

Heart-rate synchrony predicted trust in a public goods game (Mitkidis et al., 2015), and it predicts which groups will exchange information most effectively, outperforming participants\textquotesingle{} own reports of team function (Sharika et al., 2024). Influence between levels may run in both directions, and perturbing one level tests which way it runs. In duet performance, perturbing respiration impaired respiratory and behavioural synchrony between partners, whereas perturbing auditory-motor synchrony disrupted only behavioural synchrony, pointing to an influence from breathing to behaviour (Yi \& Palmer, 2026a). Von Economo neurons, large spindle-shaped neurons in anterior cingulate and frontoinsular cortex (Hodge et al., 2020), may support flexible transitions between convergence and divergence by attuning the body through the anterior insula (Allman et al., 2011; Lehmann et al., 2024). Touch complicates any trade-off between coupling with others and coupling within, since it raises coupling between partners and also changes each partner\textquotesingle{}s own bodily state: hand-holding raised respiratory, heart-rate and inter-brain alpha-mu coupling between romantic partners during pain (Goldstein et al., 2017, 2018), and touch-only interaction raised electrodermal coupling and changed each partner\textquotesingle{}s physiology (Chatel-Goldman et al., 2014); no study we found measured both relations under touch in adults.

The body acts as the slow temporal organiser of social coordination from early in life (Feldman, 2006). When a mother reaches to pick up her three-month-old, the infant may widen its arms or stiffen its legs before her hands make contact (Reddy et al., 2013). If she pauses for 6~s with her hands at its waist, the infant is less braced when the lift comes, and its head lags further behind its trunk (Fantasia et al., 2016). We propose that, across repeated pick-ups, the infant learns the usual intervals between reach, touch and lift. By an internalised bodily expectation (Section~1), we mean this learned readiness to prepare one\textquotesingle{}s own body for what usually happens next, and when. Such expectations are externalised again in action: in Vygotsky\textquotesingle{}s account, a failed reach that a caregiver repeatedly completes becomes a pointing gesture that calls for another\textquotesingle{}s attention (Vygotsky, 1978; Bolis \& Schilbach, 2020). Newborn sleep-wake organisation and cardiac vagal tone (the parasympathetic slowing of the heart) each predicted mother-infant synchrony at three months (Feldman, 2006), and across 42 studies parent-infant physiological and neural synchrony was context-dependent, able to support resilience or to reflect shared dysregulation (Lavezzo et al., 2026). These findings carry a methodological caveat. Shared input and task structure can induce similar neural responses without interpersonal coupling (Hasson et al., 2004, 2010), and slowly changing signals, being strongly autocorrelated, correlate by chance more often than standard tests assume (Laumann et al., 2017). Pseudo-dyad controls remain essential (Box~2, C4), and synchrony measures must respect the intrinsic time constants of the signals under study (Leonardi \& Van De Ville, 2015; Hindriks et al., 2016). With these controls, bodily signals may show coupling before behaviour does, for example when the heart rates of two people sitting quietly converge before their behaviour is visibly coordinated.

\abrsec{5. Coupling architecture}

Standard synchrony metrics ask how strongly two signals are coupled. Such measures can be too coarse for the convergence and divergence that hyperscanning reveals. Network-based methods (Gerloff et al., 2022) shift the focus from isolated correlations to the evolving structure of inter-brain connectivity; they have found inter-brain modules in guitar duets (S\"{a}nger et al., 2012), followed the changing network of a guitar quartet and its listeners (M\"{u}ller \& Lindenberger, 2023) and tracked recurring inter-brain states within single trials (Li et al., 2026a, 2026b). Information-theoretic approaches estimate nonlinear and directional dependencies between partners (Chidichimo et al., 2026).

We ask a different question: what is the changing architecture through which coupling is distributed across a dyad? Two dyads may show the same mean coupling while differing in whether coupling is concentrated in one dense community that spans both brains or distributed through bridge-like links between separate communities (Fig.~2b). Because inter-brain coupling is always mediated (Section~3.2), architecture describes how mediated dependencies are arranged and implies no direct path between cortices. We found no study that has compared inter-brain architecture at matched mean coupling, so the claim rests on the logic of Fig.~2b and on evidence from single brains. Discrete (graph) Ricci curvature is one candidate measure (Box~3). Forman curvature scores whether an edge sits inside a locally redundant cluster (positive curvature) or bridges otherwise segregated subnetworks (negative curvature; Forman, 2003; Weber et al., 2017). Curvature characterises network architecture; it does not by itself establish that information, prediction errors or causal influence flow along these edges, which requires the directed methods of Section~3.4.

Curvature has already been applied within single brains. Forman and Ollivier curvature of resting-state functional connectivity differed with autism (Elumalai et al., 2022) and with age (Yadav et al., 2023), as did Ollivier curvature of structural networks (Farooq et al., 2019). In time-varying correlation networks, Forman curvature found edges that differed in attention deficit hyperactivity disorder where edge weights did not (Chatterjee et al., 2021). For graphs that span two brains, the curvature entropy $H_{R}$ (Box~3) has been defined (Hinrichs et al., 2026b) and proposed as a marker of transitions in interaction (Hinrichs et al., 2026a) and in dual-EEG networks (Hinrichs \& Guzm\'{a}n, 2026).

Curvature overlaps with established network measures, and its value must be shown against them. Removing negatively curved Ollivier edges recovers communities (Sia et al., 2019; Ni et al., 2019), so curvature is close to modularity (Newman, 2006) and to the participation coefficient, the share of a node\textquotesingle{}s links that leave its community (Guimer\`{a} \& Amaral, 2005); Forman curvature correlates negatively with degree (Sreejith et al., 2016), and edge betweenness, the number of shortest paths through a link, also marks bridges (Rubinov \& Sporns, 2010). Over time, curvature has to be compared with edge-centric co-fluctuation (Faskowitz et al., 2020), community flexibility (Bassett et al., 2011) and switching between recurring coupling states (Li et al., 2026a). It must separate architectures matched for mean coupling by more than it separates degree-preserving rewired graphs (Maslov \& Sneppen, 2002) and phase-randomised surrogates, which keep each spectrum and destroy timing between partners (Theiler et al., 1992; Lancaster et al., 2018), and it must add to modularity, participation coefficient and edge betweenness used together.

As a model-level hypothesis, we propose that during convergence at a level, curvature values contract towards positive values and $H_{R}$ decreases, as dense inter-brain communities assemble, much as single brains pass into integrated states in which their communities join (Shine et al., 2016). During divergence, strongly negative values would appear in the tail of the distribution, $H_{R}$ would rise and bridge edges would link otherwise segregated communities in the two brains. The mapping covers two of the four forms of divergence (Box~1), coupling less and becoming less similar; asymmetric and complementary roles lie outside it, because partners in such roles can stay tightly coupled (a constant anti-phase lag gives as high a PLV as in-phase coupling). Blocks in which partners do different parts of a joint task should then show more negatively curved inter-brain edges and higher $H_{R}$ than blocks in which they do the same part, at matched mean PLV. Neither the convergence pattern (Fig.~2b, left) nor the divergence pattern (Fig.~2b, right) has yet been tested in recorded dyads.

Curvature depends on the edge mask and the edge density (Box~3), so conditions are compared at equal density. Volume conduction and source leakage inflate within-brain edges, which need leakage-corrected measures (Nolte et al., 2004; Hipp et al., 2012) and cannot simply be dropped, because the triangles that set curvature close through them (Fig.~2b). Correlation graphs are clustered by construction, and nulls must keep that structure (Zalesky et al., 2012). Coupling architecture is a property of each window, and a curvature time series counts as rhythmic only if it passes criterion C7, rhythmic network dynamics (Box~2).

\begin{abrbox}{Box 3. Discrete (graph) Ricci curvature}
In each time window $t$, take the graph $G_{t}$ whose nodes are recording sites or sources in both brains, whose possible links are fixed in advance by an edge mask linking task-relevant or homologous regions, and whose link weights are coupling estimates such as the phase-locking value (PLV). In augmented Forman and Ollivier curvature, an edge whose end nodes share many neighbours, as inside a community, scores higher (often positive) than an edge that bridges otherwise segregated parts of the graph (Samal et al., 2018; Ollivier, 2009). On a complete graph without weights every edge has the same curvature, so each window is thinned to an edge density fixed in advance, keeping its strongest links, and results are checked at several such densities.

Augmented Forman curvature scores an edge by its end nodes\textquotesingle{} degrees and the triangles it closes (Forman, 2003; Weber et al., 2017; Samal et al., 2018). Ollivier curvature compares the two nodes\textquotesingle{} neighbourhoods by optimal transport (Ollivier, 2009). Augmented Forman-Ricci curvature (AFRC) is primary because it is cheap to compute in every window; Ollivier-Ricci curvature (ORC) is slower and serves as a check. The formulas, including a weighted form without thinning, are in Supplementary Appendix~A.2.

The curvature entropy summarises the whole distribution of edge curvatures in a window,
\[
H_{R}(G_{t})=-\int f_{R}^{(t)}(x)\log f_{R}^{(t)}(x)\,dx,
\]
where $f_{R}^{(t)}$ is the empirical density of curvature values over all edges of $G_{t}$ (Hinrichs et al., 2026b). $H_{R}$ increases when the distribution broadens, as clustered and bridge-like edges coexist, and decreases when most edges have similar curvature (Fig.~2b). It separates windows with similar mean curvature but different spread or tail, and the share of negatively curved edges is reported beside it. Its value on inter-brain graphs is untested (Section~5).
\end{abrbox}

\abrsec{6. Which level diverges: clinical predictions}

A level-specific account treats neurological and psychiatric conditions as disruptions in coordination across neural, bodily, interpersonal and environmental levels, as well as impairments within isolated cognitive or motor domains (Schilbach, 2016; Bolis et al., 2017; Ib\'{a}\~{n}ez et al., 2025, 2026). Schilbach (2016) proposed that psychiatric conditions be studied as disorders of social interaction, and the same logic applies to neurodegenerative conditions that change how people coordinate, such as behavioural variant frontotemporal dementia (bvFTD) and Parkinson\textquotesingle{}s disease. The level at which coupling breaks down should then differ systematically across diagnoses. Each condition yields a prediction about that level, testable with any coupling measure such as PLV; curvature enters as a second step, only where that prediction holds and curvature differs from its surrogates (Section~5).

\textbf{Behavioural variant frontotemporal dementia (bvFTD).} We predict a preferential disruption of partner-specific autonomic coordination during emotionally salient conversation, beyond changes attributable to individual autonomic responsiveness or conversational timing. Impaired cardiac interoception and altered insular-cingulate contributions to emotion processing provide a candidate mechanism (Salamone et al., 2021; Section~4). The closest dyadic evidence comes from 10-min disagreement conversations involving 40 bvFTD, 35 Alzheimer\textquotesingle{}s disease and 11 healthy-control dyads: bvFTD dyads showed lower combined physiological linkage, but neither in-phase nor anti-phase linkage alone differed significantly between groups; the composite included somatic activity alongside five autonomic measures, and healthy dyads did not exceed randomly re-paired dyads (Chen et al., 2025). A direct test should repeat this conversational context with patients and their caregivers and with healthy close-partner dyads matched for age and relationship type, recording the same peripheral measures together with respiration, movement and speech. We predict lower surrogate-standardised autonomic linkage in bvFTD than in healthy dyads, persisting after accounting for each person\textquotesingle{}s resting variability, task reactivity, respiration, movement, speaking periods and caregiver burden. bvFTD dyads already show fewer conversational turns and more gaps (Pressman et al., 2024). Thus, future studies should measure turn-timing coupling as the held-out gain in predicting a speaker\textquotesingle{}s next onset from the partner\textquotesingle{}s preceding speech activity beyond the speaker\textquotesingle{}s own speech history, and standardise this gain against matched pseudo-dyads. The level-specific prediction is a larger autonomic than behavioural reduction on these standardised measures, provided the two measures are comparably reliable. Autonomic coupling above control levels, or equivalent to them within a bound set in advance, would count against the autonomic prediction. A difference that disappears after accounting for individual physiology or observed behaviour would count against an autonomic deficit beyond those changes, and comparable reductions across levels would count against preferential autonomic disruption.

\textbf{Parkinson\textquotesingle{}s disease (PD).} Movement in PD benefits from regular external timing: gait improves with rhythmic cues (Nombela et al., 2013). The most directly supported prediction concerns behavioural action-timing coupling when a participant must continuously infer the appropriate action from a partner\textquotesingle{}s movement. In 15 patients tested ON and OFF dopaminergic medication and 15 healthy controls, the excess absolute grasp-time error in an Interactive condition relative to an advance-Cued condition was larger OFF than ON medication and larger OFF than in controls (Era et al., 2025). Medication effects were not specific to trials containing a partner movement correction, and the reported midfrontal delta-theta increase was measured in the patient\textquotesingle{}s brain alone. We predict that this Interactive-minus-Cued cost, set in advance as the primary endpoint, increases OFF relative to ON medication within the same patient, and that the OFF-medication cost exceeds the cost in healthy controls. Slower reaction times or longer movement durations alone do not satisfy this prediction. A nonsocial online action-selection condition matched for choice uncertainty is required before attributing the excess cost specifically to interpersonal monitoring. A medication benefit equally large in Cued and Interactive trials would point to improved execution, and an identical deficit in the nonsocial condition would count against interpersonal specificity. Extending the task to a human partner who can also adapt would test reciprocal coupling against condition-matched pseudo-dyads or yoked replays. Conversational transfer is a separate test: one study found shorter speech gaps and more overlap when medicated patients guessed objects (Hodgson et al., 2024). Autonomic sparing also requires direct demonstration, because PD can damage the sympathetic nerves to the heart (Goldstein, 2003); autonomic recordings, orthostatic blood pressure and medication should be documented alongside the behavioural test.

\textbf{Autism.} In autism, differences in the temporal organisation of gaze, gesture, autonomic regulation and speech may give rise to distinct modes of interpersonal coordination. In hyperscanning of children and adolescents playing with a parent or a stranger, autistic participants showed lower motor synchrony, with no group difference in brain synchrony (Kruppa et al., 2021). A review of 30 hyperscanning studies across psychological conditions found inter-brain synchrony generally reduced in autism (Azhari et al., 2025), and a review of eight autism studies linked it to symptom severity (Li et al., 2025), without asking whether it depends on the partner. Resting-state neuroimaging has revealed shorter intrinsic timescales in sensory cortices and prolonged timescales in the caudate (Watanabe et al., 2019). The consequences for social interaction may depend on the temporal compatibility of the interacting individuals as much as on either individual alone, in line with work on the two-way breakdown of mutual understanding between autistic and non-autistic people (Milton, 2012) and with the dialectical misattunement hypothesis, which traces mismatches in expectations and interaction styles at multiple scales, within and across neurotypes (Bolis et al., 2017). Consistent with this view, interpersonal similarity in autistic traits predicts friendship quality independently of the absolute level of autistic traits (Bolis et al., 2021), and information transfer and interpersonal rapport can be selectively compromised in interactions between individuals of different neurotypes (Crompton et al., 2020). Autistic and non-autistic individuals may also differ in the extent to which interpersonal synchrony contributes to the subjective experience of rapport (Efthimiou et al., 2026). Movement synchrony, on the other hand, was reduced in dyads with an autistic partner whatever the other partner\textquotesingle{}s diagnosis (Georgescu et al., 2020), suggesting that partner effects may be level-specific. In mixed dyads, imitation and movement synchrony did not differ from control dyads, although the autistic partner more often followed and low-alpha inter-brain synchrony was lower (Moreau et al., 2024). These observations suggest that no single pattern of coupling is optimal for every social interaction. Successful interaction may be realised through different configurations of coupling, complementarity and differentiation across levels. We hypothesise that interpersonal misattunement may arise when differently organised temporal repertoires constrain the dyad\textquotesingle{}s capacity to establish mutually adaptive patterns of convergence and divergence. The repertoire of accessible coupling configurations should depend on the particular combination of interaction partners and the demands of the interactional context. The level at which partners diverge should then separate mixed dyads from matched dyads (both partners autistic, or both non-autistic), while matched autistic and matched non-autistic dyads should not differ at that level. Between brains, the distribution of network curvature (Elumalai et al., 2022; Box~3) in the frequency band where partners diverge should differ between mixed and matched dyads, even when mean PLV is equal.

\textbf{Schizophrenia.} In schizophrenia, disturbances in coupling may appear across neural, bodily, behavioural and interpersonal levels. Beyond impairments in individual social cognition, there is evidence of alterations in the embodied processes through which individuals establish and maintain interpersonal coordination (Schilbach, 2016; Dean et al., 2021; Pan et al., 2023). Reduced interpersonal movement synchrony has been associated with negative symptom severity and impaired social functioning, with distinct associations depending on whether patients adapt to their interaction partners or their partners adapt to them (Kupper et al., 2015). Interpersonal coordination in schizophrenia is sensitive to social context and may be amenable to therapeutic modification, as suggested by studies of prosocial priming and body-oriented psychotherapy (Raffard et al., 2015; Galbusera et al., 2018). In the one study of inter-brain synchrony in schizophrenia we found, patients tapping with a healthy partner during f\abrfN NIRS showed weaker behavioural synchrony yet higher inter-brain synchrony than healthy dyads, which tracked behavioural synchrony and predicted symptom dimensions (Wang et al., 2025); the neural and behavioural levels moved in opposite directions. Repeated misattunement, weaker social connection and fewer rewarding interactions may in turn reinforce negative symptoms. Alterations in intrinsic neural timescales (Northoff et al., 2021) may constitute one neurobiological constraint on these reciprocal processes. Schizophrenia may therefore involve a reduced capacity to move flexibly between convergence and divergence, in which too much coupling can be as disabling as too little. We hypothesise that coordination difficulties in schizophrenia become especially apparent when partners exchange roles. After an instructed role reversal (Section~3.5), patient-control dyads should require more taps than control dyads to establish the new leader-follower relationship, after accounting for each partner\textquotesingle{}s solo tapping variability. Between brains, mean synchrony should stay at or above control levels (Wang et al., 2025), while the share of negatively curved edges should change more slowly after the reversal than in control dyads. Interventions that target interpersonal coordination may then reduce negative symptoms by widening the range of coupling configurations and easing transitions between them.

The level-specific account predicts four profiles; one shared profile would point to a general deficit in synchrony. Existing multi-modal hyperscanning paradigms are well suited to test these predictions (Schilbach \& Redcay, 2025), above all for disorders of social interaction, where an interpersonalised psychiatry approach emphasises that psychopathology may arise within individuals and also within the dynamic patterns of coordination, miscoordination and co-regulation that unfold between them (Bolis et al., 2023).

\abrsec{7. What hyperscanning studies should measure next}

A rhythmic account of social interaction has to consider at once what we measure, how we model it and what these temporal dynamics imply for theories of social cognition. The question is then how convergence and divergence relate across levels: which levels stabilise coupling, which prompt departure and how a change at one level passes to others (Fig.~2c). This view may also explain the phenomenology of interaction: why some moments feel smooth and mutually held while others feel exploratory, effortful or disjointed. These intuitions can be tested, and many of the resulting questions need only C4 (Box~2) and no network measure, as in the role swap of Section~3.5.

Peripheral physiology captures arousal and autonomic coordination; EEG and MEG track rapid neural dynamics; f\abrfN NIRS or fMRI measure slower haemodynamic coupling during conversation or collaboration. No single modality captures every level, and a dissociation requires simultaneous measurement of the levels being compared. For bvFTD and Parkinson\textquotesingle{}s disease, the next step is to record autonomic physiology and behavioural timing in both diagnoses and in matched healthy dyads completing the same conversational and joint-action tasks. A double dissociation requires a diagnosis-by-level crossover together with equivalence evidence for the levels predicted to be spared. In autism, the corresponding test remains whether the level at which partners diverge distinguishes mixed from matched dyads.

Measures of coupling architecture generate predictions that go beyond those available to scalar synchrony, but only where the level prediction holds and curvature passes the tests of Section~5. When a delay is inserted into a video link, the share of negatively curved edges should shift before mean PLV and before modularity, participation coefficient, edge betweenness or state switching (Li et al., 2026a), if bridge edges form first; sham delays and a constant-coupling null (Zalesky \& Breakspear, 2015) are the controls. If coupling is nested across brains (C6), neural curvature entropy ($H_{R}$) should be lower when partners\textquotesingle{} heart rhythms diverge than when they converge, while behavioural coupling stays above pseudo-dyads; the neural level would then converge, in the sense of Section~5, as the autonomic level diverges. No data yet bear on this.

The account also suggests interventions. Manipulating rhythms, through guided breathing, paced movement, rhythmic auditory stimulation, interpersonal touch or closed-loop neurofeedback, provides a means to alter specific levels selectively, and change should appear first at the level targeted. Stabilising autonomic rhythms may ease neural convergence, and perturbing turn-taking cycles may help groups change unproductive patterns of exchange. Real-time dual-brain stimulation approaches, such as hyperscanning transcranial alternating current stimulation (hyper-tACS), allow causal tests of how coupling spreads across levels, as when in-phase 20~Hz stimulation improved movement synchrony (Novembre et al., 2017; Section~3.2), a test that recording alone cannot make (Novembre \& Iannetti, 2021).

\abrsec{8. Conclusions}

Inter-brain synchrony is a useful marker of transient interactive states, but coordination is metastable: meaning is carried by its continual movement between convergence and divergence. Partners can converge at one level while diverging at another, and two dyads may show identical average synchrony while differing in whether coupling is concentrated in one community or distributed through bridge-like connections; discrete (graph) Ricci curvature is one candidate measure of that difference. The criteria of Box~2 say when coupling across brains is rhythmic. In the studies of Table~1, no neural band has yet passed C1-C4 between partners, and the candidates for rhythmic coupling are autonomic.

On this account, the dyad or group emerges as the appropriate unit of analysis for many social-cognitive phenomena (Lewin, 1939; Tinbergen, 1963; Bowlby, 1969; Regal \& Connolly, 1980). Temporal coordination supports shared attention, joint action and shared meaning. Our predictions were developed for dyads, and for larger groups they rest on one triad study (Erez et al., 2026, preprint). Research on rhythmic cognition and on hyperscanning rarely cites across the divide (Fig.~1), and the terms of Box~1 and the tests of Box~2 are offered to connect the two. Measured level by level, convergence and divergence help to explain why synchrony sometimes supports communication, why divergence is often adaptive and how partners move between the two, much as the power of music lies in small departures from synchrony (Keil, 1987). The predictions of Sections~3 to 7 can be tested with multimodal hyperscanning paradigms that exist today.

\abrsec{Declaration of competing interest}

The authors declare that they have no known competing financial interests or personal relationships that could have appeared to influence the work reported in this paper.

\abrsec{CRediT authorship contribution statement}

Nicol\'{a}s Hinrichs: Conceptualization, Formal analysis, Software, Visualization, Writing~- original draft, Writing~- review \& editing. Merle Fairhurst: Conceptualization, Writing~- review \& editing. Benjamin Rieger: Data curation, Formal analysis, Software, Visualization, Writing~- review \& editing. Konrad Lehmann: Writing~- review \& editing. Dimitris Bolis: Writing~- review \& editing. Agust\'{\i}n Ib\'{a}\~{n}ez: Writing~- review \& editing. Leonhard Schilbach: Writing~- review \& editing.

\abrsec{Funding}

N.H. is funded by the Max Planck Institute for Human Cognitive and Brain Sciences and the Okinawa Institute of Science and Technology. M.F. and B.R. are funded by the German Research Foundation (DFG, Deutsche Forschungsgemeinschaft) as part of Germany\textquotesingle{}s Excellence Strategy (EXC 2050/2, Project ID 390696704), Cluster of Excellence \textquotedbl{}Centre for Tactile Internet with Human-in-the-Loop\textquotedbl{} (CeTI) of TUD Dresden University of Technology. K.L. is supported by the European Research Council (ERC-CoG 101088582 Interact). D.B. is funded by the Italian Institute of Technology. A.I. is supported by grants from the Multi-partner consortium to expand dementia research in Latin America [ReDLat2, supported by Fogarty International Center (FIC), National Institutes of Health, National Institutes of Aging (R01 AG057234, R01 AG075775, R01 AG21051, R01 AG083799, CARDS-NIH, R01 AG057234), Alzheimer\textquotesingle{}s Association (SG-20\nobreakdash-725707), Rainwater Charitable Foundation~- The Bluefield project to cure FTD, and Global Brain Health Institute)], ANID/FONDECYT Regular (1250091 and 1210176 and 1220995); ANID/PIA/ANILLOS ACT210096; JPI JPND-Care, DISCeRN 2025~- Health and Social Care Research with a Focus on the Moderate and Late Stages of Neurodegenerative Diseases; FONDEF ID20I10152, and ANID/FONDAP 15150012; Wellcome Trust award for BRAIN-CLIMA: Investigating the Combined Impact of Heat and Air Pollution on Blood-Brain Barrier Integrity and Brain Aging in Latin America, (335293/Z/25/Z), Wellcome Leap CARE Program (Grant Number: CARE-2025\nobreakdash-0883490149) for the project \textquotedbl{}Advancing Female-Specific Predictive Models and Risk Assessment Tools for Alzheimer\textquotesingle{}s Disease in the US and Latin America\textquotedbl{}, and the CliCBrain (Horizon ID: 101236426; DOI 10.3030/101236426, Marie Sk\l{}odowska-Curie Actions~- MSCA). L.S. is supported via grants by the Forschungskommission of the Medical Faculty at the Heinrich-Heine-University D\"{u}sseldorf as well as the German Research Foundation (535106243).

The contents of this publication are solely the responsibility of the authors and do not represent the official views of these institutions. The funders had no role in study design, data collection and analysis, decision to publish or preparation of the manuscript.

\abrsec{Data and code availability}

No new data were collected for this review. The bibliometric analysis uses publicly indexed records from OpenAlex (extracted 15 May and 4 June 2026) and followed a written protocol (version 0.3, amended as version 0.4). The extraction pipeline, the analysis code and the derived data files behind Fig.~1, Supplementary Fig.~S1 and Supplementary Table~S1 (annual counts, vocabulary and label counts, institutional credit) and the precision-audit sample are available at \href{https://github.com/nicolashinrichs/across-brain-rhythms}{\mbox{https://github.com/}\allowbreak\mbox{nicolashinrichs/}\allowbreak\mbox{across-brain-rhythms}}; the raw OpenAlex records are deposited on Zenodo (\href{https://doi.org/10.5281/zenodo.25340805}{\mbox{https://doi.org/}\allowbreak\mbox{10.5281/}\allowbreak\mbox{zenodo.25340805}}). The code that draws Fig.~2, including the curvature values shown in Fig.~2b, is in the same repository. The code uses Python with numpy, scipy and matplotlib.

\abrsec{References}

\begin{abrreferences}
Allman, J.M., Tetreault, N.A., Hakeem, A.Y., Manaye, K.F., Semendeferi, K., Erwin, J.M., Park, S., Goubert, V., Hof, P.R., 2011. The von Economo neurons in the frontoinsular and anterior cingulate cortex. Annals of the New York Academy of Sciences 1225(1), 59\nobreakdash-71. \href{https://doi.org/10.1111/j.1749-6632.2011.06011.x}{\mbox{https://doi.org/}\allowbreak\mbox{10.1111/}\allowbreak\mbox{j.1749\nobreakdash-6632.2011.06011.x}}

Aru, J., Aru, J., Priesemann, V., Wibral, M., Lana, L., Pipa, G., Singer, W., Vicente, R., 2015. Untangling cross-frequency coupling in neuroscience. Current Opinion in Neurobiology 31, 51\nobreakdash-61. \href{https://doi.org/10.1016/j.conb.2014.08.002}{\mbox{https://doi.org/}\allowbreak\mbox{10.1016/}\allowbreak\mbox{j.conb.2014.08.002}}

Assaneo, M.F., Poeppel, D., 2018. The coupling between auditory and motor cortices is rate-restricted: Evidence for an intrinsic speech-motor rhythm. Science Advances 4(2), eaao3842. \href{https://doi.org/10.1126/sciadv.aao3842}{\mbox{https://doi.org/}\allowbreak\mbox{10.1126/}\allowbreak\mbox{sciadv.aao3842}}

Avendano-Diaz, J.C., Sothmann, P., Hari, R., Parkkonen, L., 2026. Inter-brain functional connectivity: Are we measuring the right thing? PLOS One 21(7), e0353371. \href{https://doi.org/10.1371/journal.pone.0353371}{\mbox{https://doi.org/}\allowbreak\mbox{10.1371/}\allowbreak\mbox{journal.pone.0353371}}

Azhari, A., Rai, A., Chua, Y.H.V., 2025. A Systematic Review of Inter-Brain Synchrony and Psychological Conditions: Stress, Anxiety, Depression, Autism and Other Disorders. Brain Sciences 15(10), 1113. \href{https://doi.org/10.3390/brainsci15101113}{\mbox{https://doi.org/}\allowbreak\mbox{10.3390/}\allowbreak\mbox{brainsci15101113}}

Balconi, M., Allegretta, R.A., Angioletti, L., 2023. Autonomic synchrony induced by hyperscanning interoception during interpersonal synchronization tasks. Frontiers in Human Neuroscience 17, 1200750. \href{https://doi.org/10.3389/fnhum.2023.1200750}{\mbox{https://doi.org/}\allowbreak\mbox{10.3389/}\allowbreak\mbox{fnhum.2023.1200750}}

Bassett, D.S., Wymbs, N.F., Porter, M.A., Mucha, P.J., Carlson, J.M., Grafton, S.T., 2011. Dynamic reconfiguration of human brain networks during learning. Proceedings of the National Academy of Sciences 108(18), 7641\nobreakdash-7646. \href{https://doi.org/10.1073/pnas.1018985108}{\mbox{https://doi.org/}\allowbreak\mbox{10.1073/}\allowbreak\mbox{pnas.1018985108}}

Behrens, F., Snijdewint, J.A., Moulder, R.G., Prochazkova, E., Sjak-Shie, E.E., Boker, S.M., Kret, M.E., 2020. Physiological synchrony is associated with cooperative success in real-life interactions. Scientific Reports 10(1), 19609. \href{https://doi.org/10.1038/s41598-020-76539-8}{\mbox{https://doi.org/}\allowbreak\mbox{10.1038/}\allowbreak\mbox{s41598\nobreakdash-020\nobreakdash-76539\nobreakdash-8}}

Bolis, D., Schilbach, L., 2020. \textquotesingle{}I Interact Therefore I Am\textquotesingle{}: The Self as a Historical Product of Dialectical Attunement. Topoi 39(3), 521\nobreakdash-534. \href{https://doi.org/10.1007/s11245-018-9574-0}{\mbox{https://doi.org/}\allowbreak\mbox{10.1007/}\allowbreak\mbox{s11245\nobreakdash-018\nobreakdash-9574\nobreakdash-0}}

Bolis, D., Balsters, J., Wenderoth, N., Becchio, C., Schilbach, L., 2017. Beyond Autism: Introducing the Dialectical Misattunement Hypothesis and a Bayesian Account of Intersubjectivity. Psychopathology 50(6), 355\nobreakdash-372. \href{https://doi.org/10.1159/000484353}{\mbox{https://doi.org/}\allowbreak\mbox{10.1159/}\allowbreak\mbox{000484353}}

Bolis, D., Lahnakoski, J.M., Seidel, D., Tamm, J., Schilbach, L., 2021. Interpersonal similarity of autistic traits predicts friendship quality. Social Cognitive and Affective Neuroscience 16(1\nobreakdash-2), 222\nobreakdash-231. \href{https://doi.org/10.1093/scan/nsaa147}{\mbox{https://doi.org/}\allowbreak\mbox{10.1093/}\allowbreak\mbox{scan/}\allowbreak\mbox{nsaa147}}

Bolis, D., Dumas, G., Schilbach, L., 2023. Interpersonal attunement in social interactions: from collective psychophysiology to inter-personalized psychiatry and beyond. Philosophical Transactions of the Royal Society B: Biological Sciences 378(1870), 20210365. \href{https://doi.org/10.1098/rstb.2021.0365}{\mbox{https://doi.org/}\allowbreak\mbox{10.1098/}\allowbreak\mbox{rstb.2021.0365}}

Bolis, D., Birhane, A., Pollak, T., Schilbach, L., 2026. In Defense of Misattunement: Hyperalignment in Human-AI Interactions. PsyArXiv [preprint]. \href{https://doi.org/10.31234/osf.io/nqjke_v1}{\mbox{https://doi.org/}\allowbreak\mbox{10.31234/}\allowbreak\mbox{osf.io/}\allowbreak\mbox{nqjke\_v1}}

Bowlby, J., 1969. Attachment and Loss, Vol. 1: Attachment. Basic Books, New York.

Burgess, A.P., 2013. On the interpretation of synchronization in EEG hyperscanning studies: a cautionary note. Frontiers in Human Neuroscience 7, 881. \href{https://doi.org/10.3389/fnhum.2013.00881}{\mbox{https://doi.org/}\allowbreak\mbox{10.3389/}\allowbreak\mbox{fnhum.2013.00881}}

Buzs\'{a}ki, G., Draguhn, A., 2004. Neuronal Oscillations in Cortical Networks. Science 304(5679), 1926\nobreakdash-1929. \href{https://doi.org/10.1126/science.1099745}{\mbox{https://doi.org/}\allowbreak\mbox{10.1126/}\allowbreak\mbox{science.1099745}}

Carollo, A., Esposito, G., 2024. Hyperscanning literature after two decades of neuroscientific research: A scientometric review. Neuroscience 551, 345\nobreakdash-354. \href{https://doi.org/10.1016/j.neuroscience.2024.05.045}{\mbox{https://doi.org/}\allowbreak\mbox{10.1016/}\allowbreak\mbox{j.neuroscience.2024.05.045}}

Chatel-Goldman, J., Congedo, M., Jutten, C., Schwartz, J.-L., 2014. Touch increases autonomic coupling between romantic partners. Frontiers in Behavioral Neuroscience 8, 95. \href{https://doi.org/10.3389/fnbeh.2014.00095}{\mbox{https://doi.org/}\allowbreak\mbox{10.3389/}\allowbreak\mbox{fnbeh.2014.00095}}

Chatterjee, T., Albert, R., Thapliyal, S., Azarhooshang, N., DasGupta, B., 2021. Detecting network anomalies using Forman-Ricci curvature and a case study for human brain networks. Scientific Reports 11(1), 8121. \href{https://doi.org/10.1038/s41598-021-87587-z}{\mbox{https://doi.org/}\allowbreak\mbox{10.1038/}\allowbreak\mbox{s41598\nobreakdash-021\nobreakdash-87587-z}}

Chen, K.-H., Verstaen, A., Brown, C., Lwi, S.J., Casey, J.J., Otero, M.C., Connelly, D., Ferrer, E., Rosen, H.J., Sturm, V.E., Miller, B.L., Levenson, R.W., 2025. Interpersonal Physiological Linkage Between People With Behavioral Variant Frontotemporal Dementia and Alzheimer\textquotesingle{}s Disease and Their Informal Caregivers. Psychophysiology 62(8), e70121. \href{https://doi.org/10.1111/psyp.70121}{\mbox{https://doi.org/}\allowbreak\mbox{10.1111/}\allowbreak\mbox{psyp.70121}}

Chidichimo, E., Luppi, A.I., Mediano, P.A.M., Leong, V., Dumas, G., Canales-Johnson, A., Bethlehem, R.A.I., 2026. Towards an informational account of interpersonal coordination. Nature Reviews Neuroscience 27(2), 121\nobreakdash-137. \href{https://doi.org/10.1038/s41583-025-00989-0}{\mbox{https://doi.org/}\allowbreak\mbox{10.1038/}\allowbreak\mbox{s41583\nobreakdash-025\nobreakdash-00989\nobreakdash-0}}

Christov-Moore, L., Bolis, D., Kaplan, J., Schilbach, L., Iacoboni, M., 2023. Trust in Social Interaction: From Dyads to Civilizations. In: Boggio, P.S., Wingenbach, T.S.H., da Silveira Co\^{e}lho, M.L., Comfort, W.E., Murrins Marques, L., Alves, M.V.C. (Eds.), Social and Affective Neuroscience of Everyday Human Interaction: From Theory to Methodology. Springer International Publishing, Cham, pp. 119\nobreakdash-141. \href{https://doi.org/10.1007/978-3-031-08651-9_8}{\mbox{https://doi.org/}\allowbreak\mbox{10.1007/}\allowbreak\mbox{978\nobreakdash-3\nobreakdash-031\nobreakdash-08651\nobreakdash-9\_8}}

Crompton, C.J., Ropar, D., Evans-Williams, C.V.M., Flynn, E.G., Fletcher-Watson, S., 2020. Autistic peer-to-peer information transfer is highly effective. Autism 24(7), 1704\nobreakdash-1712. \href{https://doi.org/10.1177/1362361320919286}{\mbox{https://doi.org/}\allowbreak\mbox{10.1177/}\allowbreak\mbox{1362361320919286}}

Cui, X., Bryant, D.M., Reiss, A.L., 2012. NIRS-based hyperscanning reveals increased interpersonal coherence in superior frontal cortex during cooperation. NeuroImage 59(3), 2430\nobreakdash-2437. \href{https://doi.org/10.1016/j.neuroimage.2011.09.003}{\mbox{https://doi.org/}\allowbreak\mbox{10.1016/}\allowbreak\mbox{j.neuroimage.2011.09.003}}

Czeszumski, A., Eustergerling, S., Lang, A., Menrath, D., Gerstenberger, M., Schuberth, S., Schreiber, F., Rendon, Z.Z., K\"{o}nig, P., 2020. Hyperscanning: A Valid Method to Study Neural Inter-brain Underpinnings of Social Interaction. Frontiers in Human Neuroscience 14, 39. \href{https://doi.org/10.3389/fnhum.2020.00039}{\mbox{https://doi.org/}\allowbreak\mbox{10.3389/}\allowbreak\mbox{fnhum.2020.00039}}

Davidesco, I., Laurent, E., Valk, H., West, T., Milne, C., Poeppel, D., Dikker, S., 2023. The Temporal Dynamics of Brain-to-Brain Synchrony Between Students and Teachers Predict Learning Outcomes. Psychological Science 34(5), 633\nobreakdash-643. \href{https://doi.org/10.1177/09567976231163872}{\mbox{https://doi.org/}\allowbreak\mbox{10.1177/}\allowbreak\mbox{09567976231163872}}

De Felice, S., Chand, T., Croy, I., Engert, V., Goldstein, P., Holroyd, C.B., Kirsch, P., Krach, S., Ma, Y., Scheele, D., Schurz, M., Schweinberger, S.R., Hoehl, S., Vrticka, P., 2025. Relational neuroscience: Insights from hyperscanning research. Neuroscience \& Biobehavioral Reviews 169, 105979. \href{https://doi.org/10.1016/j.neubiorev.2024.105979}{\mbox{https://doi.org/}\allowbreak\mbox{10.1016/}\allowbreak\mbox{j.neubiorev.2024.105979}}

De Jaegher, H., Di Paolo, E., 2007. Participatory sense-making: An enactive approach to social cognition. Phenomenology and the Cognitive Sciences 6(4), 485\nobreakdash-507. \href{https://doi.org/10.1007/s11097-007-9076-9}{\mbox{https://doi.org/}\allowbreak\mbox{10.1007/}\allowbreak\mbox{s11097\nobreakdash-007\nobreakdash-9076\nobreakdash-9}}

De Jaegher, H., Di Paolo, E., Gallagher, S., 2010. Can social interaction constitute social cognition? Trends in Cognitive Sciences 14(10), 441\nobreakdash-447. \href{https://doi.org/10.1016/j.tics.2010.06.009}{\mbox{https://doi.org/}\allowbreak\mbox{10.1016/}\allowbreak\mbox{j.tics.2010.06.009}}

Dean, D.J., Scott, J., Park, S., 2021. Interpersonal Coordination in Schizophrenia: A Scoping Review of the Literature. Schizophrenia Bulletin 47(6), 1544\nobreakdash-1556. \href{https://doi.org/10.1093/schbul/sbab072}{\mbox{https://doi.org/}\allowbreak\mbox{10.1093/}\allowbreak\mbox{schbul/}\allowbreak\mbox{sbab072}}

Diana, F., Folz, J., Sjak-Shie, E., Hortensius, R., Kret, M.E., 2026. Physiological synchrony predicts reduced reciprocity only in face-to-face interactions. Proceedings of the Royal Society B: Biological Sciences 293(2079), 20253224. \href{https://doi.org/10.1098/rspb.2025.3224}{\mbox{https://doi.org/}\allowbreak\mbox{10.1098/}\allowbreak\mbox{rspb.2025.3224}}

Ding, N., Melloni, L., Zhang, H., Tian, X., Poeppel, D., 2016. Cortical tracking of hierarchical linguistic structures in connected speech. Nature Neuroscience 19(1), 158\nobreakdash-164. \href{https://doi.org/10.1038/nn.4186}{\mbox{https://doi.org/}\allowbreak\mbox{10.1038/}\allowbreak\mbox{nn.4186}}

Ding, N., Patel, A.D., Chen, L., Butler, H., Luo, C., Poeppel, D., 2017. Temporal modulations in speech and music. Neuroscience \& Biobehavioral Reviews 81, 181\nobreakdash-187. \href{https://doi.org/10.1016/j.neubiorev.2017.02.011}{\mbox{https://doi.org/}\allowbreak\mbox{10.1016/}\allowbreak\mbox{j.neubiorev.2017.02.011}}

Djalovski, A., Dumas, G., Kinreich, S., Feldman, R., 2021. Human attachments shape interbrain synchrony toward efficient performance of social goals. NeuroImage 226, 117600. \href{https://doi.org/10.1016/j.neuroimage.2020.117600}{\mbox{https://doi.org/}\allowbreak\mbox{10.1016/}\allowbreak\mbox{j.neuroimage.2020.117600}}

Doelling, K.B., Assaneo, M.F., 2021. Neural oscillations are a start toward understanding brain activity rather than the end. PLOS Biology 19(5), e3001234. \href{https://doi.org/10.1371/journal.pbio.3001234}{\mbox{https://doi.org/}\allowbreak\mbox{10.1371/}\allowbreak\mbox{journal.pbio.3001234}}

Donoghue, T., Haller, M., Peterson, E.J., Varma, P., Sebastian, P., Gao, R., Noto, T., Lara, A.H., Wallis, J.D., Knight, R.T., Shestyuk, A., Voytek, B., 2020. Parameterizing neural power spectra into periodic and aperiodic components. Nature Neuroscience 23(12), 1655\nobreakdash-1665. \href{https://doi.org/10.1038/s41593-020-00744-x}{\mbox{https://doi.org/}\allowbreak\mbox{10.1038/}\allowbreak\mbox{s41593\nobreakdash-020\nobreakdash-00744-x}}

Donoghue, T., Schaworonkow, N., Voytek, B., 2022. Methodological considerations for studying neural oscillations. European Journal of Neuroscience 55(11\nobreakdash-12), 3502\nobreakdash-3527. \href{https://doi.org/10.1111/ejn.15361}{\mbox{https://doi.org/}\allowbreak\mbox{10.1111/}\allowbreak\mbox{ejn.15361}}

Duecker, K., Doelling, K.B., Breska, A., Coffey, E.B.J., Sivarao, D.V., Zoefel, B., 2024. Challenges and Approaches in the Study of Neural Entrainment. The Journal of Neuroscience 44(40), e1234242024. \href{https://doi.org/10.1523/jneurosci.1234-24.2024}{\mbox{https://doi.org/}\allowbreak\mbox{10.1523/}\allowbreak\mbox{jneurosci.1234\nobreakdash-24.2024}}

Dumas, G., Fairhurst, M.T., 2021. Reciprocity and alignment: quantifying coupling in dynamic interactions. Royal Society Open Science 8(5), 210138. \href{https://doi.org/10.1098/rsos.210138}{\mbox{https://doi.org/}\allowbreak\mbox{10.1098/}\allowbreak\mbox{rsos.210138}}

Dumas, G., Nadel, J., Soussignan, R., Martinerie, J., Garnero, L., 2010. Inter-Brain Synchronization during Social Interaction. PLoS ONE 5(8), e12166. \href{https://doi.org/10.1371/journal.pone.0012166}{\mbox{https://doi.org/}\allowbreak\mbox{10.1371/}\allowbreak\mbox{journal.pone.0012166}}

Dumas, G., Chavez, M., Nadel, J., Martinerie, J., 2012. Anatomical Connectivity Influences both Intra- and Inter-Brain Synchronizations. PLoS ONE 7(5), e36414. \href{https://doi.org/10.1371/journal.pone.0036414}{\mbox{https://doi.org/}\allowbreak\mbox{10.1371/}\allowbreak\mbox{journal.pone.0036414}}

Efthimiou, T.N., Wilks, C.E.H., Foster, S., Dodd, M., Sasson, N.J., Ropar, D., Lages, M., Fletcher-Watson, S., Crompton, C.J., 2026. Social motor synchrony and interactive rapport in autistic, non-autistic, and mixed-neurotype dyads. Autism 30(12), 3222\nobreakdash-3233. \href{https://doi.org/10.1177/13623613251319585}{\mbox{https://doi.org/}\allowbreak\mbox{10.1177/}\allowbreak\mbox{13623613251319585}}

Elumalai, P., Yadav, Y., Williams, N., Saucan, E., Jost, J., Samal, A., 2022. Graph Ricci curvatures reveal atypical functional connectivity in autism spectrum disorder. Scientific Reports 12(1), 8295. \href{https://doi.org/10.1038/s41598-022-12171-y}{\mbox{https://doi.org/}\allowbreak\mbox{10.1038/}\allowbreak\mbox{s41598\nobreakdash-022\nobreakdash-12171-y}}

Engel, A.K., Maye, A., Kurthen, M., K\"{o}nig, P., 2013. Where\textquotesingle{}s the action? The pragmatic turn in cognitive science. Trends in Cognitive Sciences 17(5), 202\nobreakdash-209. \href{https://doi.org/10.1016/j.tics.2013.03.006}{\mbox{https://doi.org/}\allowbreak\mbox{10.1016/}\allowbreak\mbox{j.tics.2013.03.006}}

Era, V., Pesci, U.G., Moreau, Q., Pezzetta, R., Zabberoni, S., Peppe, A., Costa, A., Taglieri, S., Candidi, M., Aglioti, S.M., 2025. Dopaminergic modulation of behavioral and electrocortical markers of interpersonal performance monitoring in Parkinson\textquotesingle{}s Disease. Communications Biology 8(1), 1195. \href{https://doi.org/10.1038/s42003-025-08638-z}{\mbox{https://doi.org/}\allowbreak\mbox{10.1038/}\allowbreak\mbox{s42003\nobreakdash-025\nobreakdash-08638-z}}

Erez, C., Wallot, S., Gordon, I., 2026. There is an \textquotedbl{}I\textquotedbl{} in team: Intrapersonal physiological synchrony complements interpersonal physiological synchrony in team interaction. bioRxiv [preprint]. \href{https://doi.org/10.64898/2026.09.28.755043}{\mbox{https://doi.org/}\allowbreak\mbox{10.64898/}\allowbreak\mbox{2026.09.28.755043}}

Fantasia, V., Markova, G., Fasulo, A., Costall, A., Reddy, V., 2016. Not Just Being Lifted: Infants are Sensitive to Delay During a Pick-Up Routine. Frontiers in Psychology 6, 2065. \href{https://doi.org/10.3389/fpsyg.2015.02065}{\mbox{https://doi.org/}\allowbreak\mbox{10.3389/}\allowbreak\mbox{fpsyg.2015.02065}}

Farooq, H., Chen, Y., Georgiou, T.T., Tannenbaum, A., Lenglet, C., 2019. Network curvature as a hallmark of brain structural connectivity. Nature Communications 10(1), 4937. \href{https://doi.org/10.1038/s41467-019-12915-x}{\mbox{https://doi.org/}\allowbreak\mbox{10.1038/}\allowbreak\mbox{s41467\nobreakdash-019\nobreakdash-12915-x}}

Faskowitz, J., Esfahlani, F.Z., Jo, Y., Sporns, O., Betzel, R.F., 2020. Edge-centric functional network representations of human cerebral cortex reveal overlapping system-level architecture. Nature Neuroscience 23(12), 1644\nobreakdash-1654. \href{https://doi.org/10.1038/s41593-020-00719-y}{\mbox{https://doi.org/}\allowbreak\mbox{10.1038/}\allowbreak\mbox{s41593\nobreakdash-020\nobreakdash-00719-y}}

Feldman, R., 2006. From biological rhythms to social rhythms: Physiological precursors of mother-infant synchrony. Developmental Psychology 42(1), 175\nobreakdash-188. \href{https://doi.org/10.1037/0012-1649.42.1.175}{\mbox{https://doi.org/}\allowbreak\mbox{10.1037/}\allowbreak\mbox{0012\nobreakdash-1649.42.1.175}}

Feldman, R., Magori-Cohen, R., Galili, G., Singer, M., Louzoun, Y., 2011. Mother and infant coordinate heart rhythms through episodes of interaction synchrony. Infant Behavior and Development 34(4), 569\nobreakdash-577. \href{https://doi.org/10.1016/j.infbeh.2011.06.008}{\mbox{https://doi.org/}\allowbreak\mbox{10.1016/}\allowbreak\mbox{j.infbeh.2011.06.008}}

Forman, R., 2003. Bochner\textquotesingle{}s Method for Cell Complexes and Combinatorial Ricci Curvature. Discrete and Computational Geometry 29(3), 323\nobreakdash-374. \href{https://doi.org/10.1007/s00454-002-0743-x}{\mbox{https://doi.org/}\allowbreak\mbox{10.1007/}\allowbreak\mbox{s00454\nobreakdash-002\nobreakdash-0743-x}}

Fornari, L., Janssen, T.W.P., Davidesco, I., Krabbendam, L., van Atteveldt, N., 2026. Testing the causal relationship between interpersonal closeness and inter-brain synchrony. Scientific Reports 16(1), 6464. \href{https://doi.org/10.1038/s41598-026-36958-5}{\mbox{https://doi.org/}\allowbreak\mbox{10.1038/}\allowbreak\mbox{s41598\nobreakdash-026\nobreakdash-36958\nobreakdash-5}}

Fransen, A.M.M., van Ede, F., Maris, E., 2015. Identifying neuronal oscillations using rhythmicity. NeuroImage 118, 256\nobreakdash-267. \href{https://doi.org/10.1016/j.neuroimage.2015.06.003}{\mbox{https://doi.org/}\allowbreak\mbox{10.1016/}\allowbreak\mbox{j.neuroimage.2015.06.003}}

Fries, P., 2015. Rhythms for Cognition: Communication through Coherence. Neuron 88(1), 220\nobreakdash-235. \href{https://doi.org/10.1016/j.neuron.2015.09.034}{\mbox{https://doi.org/}\allowbreak\mbox{10.1016/}\allowbreak\mbox{j.neuron.2015.09.034}}

Galbusera, L., Finn, M.T., Fuchs, T., 2018. Interactional synchrony and negative symptoms: An outcome study of body-oriented psychotherapy for schizophrenia. Psychotherapy Research 28(3), 457\nobreakdash-469. \href{https://doi.org/10.1080/10503307.2016.1216624}{\mbox{https://doi.org/}\allowbreak\mbox{10.1080/}\allowbreak\mbox{10503307.2016.1216624}}

Galbusera, L., Finn, M.T.M., Tschacher, W., Kyselo, M., 2019. Interpersonal synchrony feels good but impedes self-regulation of affect. Scientific Reports 9(1), 14691. \href{https://doi.org/10.1038/s41598-019-50960-0}{\mbox{https://doi.org/}\allowbreak\mbox{10.1038/}\allowbreak\mbox{s41598\nobreakdash-019\nobreakdash-50960\nobreakdash-0}}

Gao, R., van den Brink, R.L., Pfeffer, T., Voytek, B., 2020. Neuronal timescales are functionally dynamic and shaped by cortical microarchitecture. eLife 9, e61277. \href{https://doi.org/10.7554/elife.61277}{\mbox{https://doi.org/}\allowbreak\mbox{10.7554/}\allowbreak\mbox{elife.61277}}

Georgescu, A.L., Koeroglu, S., Hamilton, A.F.d.C., Vogeley, K., Falter-Wagner, C.M., Tschacher, W., 2020. Reduced nonverbal interpersonal synchrony in autism spectrum disorder independent of partner diagnosis: a motion energy study. Molecular Autism 11(1), 11. \href{https://doi.org/10.1186/s13229-019-0305-1}{\mbox{https://doi.org/}\allowbreak\mbox{10.1186/}\allowbreak\mbox{s13229\nobreakdash-019\nobreakdash-0305\nobreakdash-1}}

Gerloff, C., Konrad, K., Bzdok, D., B\"{u}sing, C., Reindl, V., 2022. Interacting brains revisited: A cross-brain network neuroscience perspective. Human Brain Mapping 43(14), 4458\nobreakdash-4474. \href{https://doi.org/10.1002/hbm.25966}{\mbox{https://doi.org/}\allowbreak\mbox{10.1002/}\allowbreak\mbox{hbm.25966}}

Gittelman, A., 2026. Temporal-oscillatory entrainment: a multi-timescale framework for rhythmic coordination from neural to social frequencies. Frontiers in Human Neuroscience 20, 1806950. \href{https://doi.org/10.3389/fnhum.2026.1806950}{\mbox{https://doi.org/}\allowbreak\mbox{10.3389/}\allowbreak\mbox{fnhum.2026.1806950}}

Goldstein, D.S., 2003. Dysautonomia in Parkinson\textquotesingle{}s disease: neurocardiological abnormalities. The Lancet Neurology 2(11), 669\nobreakdash-676. \href{https://doi.org/10.1016/s1474-4422(03)00555-6}{\mbox{https://doi.org/}\allowbreak\mbox{10.1016/}\allowbreak\mbox{s1474\nobreakdash-4422(03)00555\nobreakdash-6}}

Goldstein, P., Weissman-Fogel, I., Shamay-Tsoory, S.G., 2017. The role of touch in regulating inter-partner physiological coupling during empathy for pain. Scientific Reports 7(1), 3252. \href{https://doi.org/10.1038/s41598-017-03627-7}{\mbox{https://doi.org/}\allowbreak\mbox{10.1038/}\allowbreak\mbox{s41598\nobreakdash-017\nobreakdash-03627\nobreakdash-7}}

Goldstein, P., Weissman-Fogel, I., Dumas, G., Shamay-Tsoory, S.G., 2018. Brain-to-brain coupling during handholding is associated with pain reduction. Proceedings of the National Academy of Sciences 115(11), E2528-E2537. \href{https://doi.org/10.1073/pnas.1703643115}{\mbox{https://doi.org/}\allowbreak\mbox{10.1073/}\allowbreak\mbox{pnas.1703643115}}

Gordon, I., Bartsch, R.P., 2026. Correlates of interpersonal physiological synchrony and sources of empirical heterogeneity. Nature Reviews Psychology 5(3), 201\nobreakdash-215. \href{https://doi.org/10.1038/s44159-026-00535-4}{\mbox{https://doi.org/}\allowbreak\mbox{10.1038/}\allowbreak\mbox{s44159\nobreakdash-026\nobreakdash-00535\nobreakdash-4}}

Gross, J., Hoogenboom, N., Thut, G., Schyns, P., Panzeri, S., Belin, P., Garrod, S., 2013. Speech Rhythms and Multiplexed Oscillatory Sensory Coding in the Human Brain. PLoS Biology 11(12), e1001752. \href{https://doi.org/10.1371/journal.pbio.1001752}{\mbox{https://doi.org/}\allowbreak\mbox{10.1371/}\allowbreak\mbox{journal.pbio.1001752}}

Gugnowska, K., Novembre, G., Kohler, N., Villringer, A., Keller, P.E., Sammler, D., 2022. Endogenous sources of interbrain synchrony in duetting pianists. Cerebral Cortex 32(18), 4110\nobreakdash-4127. \href{https://doi.org/10.1093/cercor/bhab469}{\mbox{https://doi.org/}\allowbreak\mbox{10.1093/}\allowbreak\mbox{cercor/}\allowbreak\mbox{bhab469}}

Guimer\`{a}, R., Amaral, L.A.N., 2005. Functional cartography of complex metabolic networks. Nature 433(7028), 895\nobreakdash-900. \href{https://doi.org/10.1038/nature03288}{\mbox{https://doi.org/}\allowbreak\mbox{10.1038/}\allowbreak\mbox{nature03288}}

Hakim, U., De Felice, S., Pinti, P., Zhang, X., Noah, J.A., Ono, Y., Burgess, P.W., Hamilton, A., Hirsch, J., Tachtsidis, I., 2023. Quantification of inter-brain coupling: A review of current methods used in haemodynamic and electrophysiological hyperscanning studies. NeuroImage 280, 120354. \href{https://doi.org/10.1016/j.neuroimage.2023.120354}{\mbox{https://doi.org/}\allowbreak\mbox{10.1016/}\allowbreak\mbox{j.neuroimage.2023.120354}}

Hamilton, A.F.d.C., Konvalinka, I., 2026. Behavioral similarity likely drives interbrain neural synchrony. Proceedings of the National Academy of Sciences 123(39), e2621493123. \href{https://doi.org/10.1073/pnas.2621493123}{\mbox{https://doi.org/}\allowbreak\mbox{10.1073/}\allowbreak\mbox{pnas.2621493123}}

Hamilton, A.F.d.C., Southgate, V., Miskowiak, K., Bjertrup, A., Schiano Lomoriello, A., De Felice, S., Liu, R., Konvalinka, I., 2026. Rhythms of interaction~- the timescales of social coordination and why they matter. Neuroscience \& Biobehavioral Reviews 189, 106827. \href{https://doi.org/10.1016/j.neubiorev.2026.106827}{\mbox{https://doi.org/}\allowbreak\mbox{10.1016/}\allowbreak\mbox{j.neubiorev.2026.106827}}

Harding, E.E., Sammler, D., Henry, M.J., Large, E.W., Kotz, S.A., 2019. Cortical tracking of rhythm in music and speech. NeuroImage 185, 96\nobreakdash-101. \href{https://doi.org/10.1016/j.neuroimage.2018.10.037}{\mbox{https://doi.org/}\allowbreak\mbox{10.1016/}\allowbreak\mbox{j.neuroimage.2018.10.037}}

Hasson, U., Nir, Y., Levy, I., Fuhrmann, G., Malach, R., 2004. Intersubject Synchronization of Cortical Activity During Natural Vision. Science 303(5664), 1634\nobreakdash-1640. \href{https://doi.org/10.1126/science.1089506}{\mbox{https://doi.org/}\allowbreak\mbox{10.1126/}\allowbreak\mbox{science.1089506}}

Hasson, U., Malach, R., Heeger, D.J., 2010. Reliability of cortical activity during natural stimulation. Trends in Cognitive Sciences 14(1), 40\nobreakdash-48. \href{https://doi.org/10.1016/j.tics.2009.10.011}{\mbox{https://doi.org/}\allowbreak\mbox{10.1016/}\allowbreak\mbox{j.tics.2009.10.011}}

Hasson, U., Ghazanfar, A.A., Galantucci, B., Garrod, S., Keysers, C., 2012. Brain-to-brain coupling: a mechanism for creating and sharing a social world. Trends in Cognitive Sciences 16(2), 114\nobreakdash-121. \href{https://doi.org/10.1016/j.tics.2011.12.007}{\mbox{https://doi.org/}\allowbreak\mbox{10.1016/}\allowbreak\mbox{j.tics.2011.12.007}}

Hindriks, R., Adhikari, M.H., Murayama, Y., Ganzetti, M., Mantini, D., Logothetis, N.K., Deco, G., 2016. Can sliding-window correlations reveal dynamic functional connectivity in resting-state fMRI? NeuroImage 127, 242\nobreakdash-256. \href{https://doi.org/10.1016/j.neuroimage.2015.11.055}{\mbox{https://doi.org/}\allowbreak\mbox{10.1016/}\allowbreak\mbox{j.neuroimage.2015.11.055}}

Hinrichs, N., Guzm\'{a}n, N., 2026. Detecting Phase Transitions in EEG Hyperscanning Networks Using Geometric Markers. OSF Preprints [preprint]. \href{https://doi.org/10.31219/osf.io/abx8u_v1}{\mbox{https://doi.org/}\allowbreak\mbox{10.31219/}\allowbreak\mbox{osf.io/}\allowbreak\mbox{abx8u\_v1}}

Hinrichs, N., Albarracin, M., Bolis, D., Jiang, Y., Christov-Moore, L., Schilbach, L., 2026a. Geometric Hyperscanning of Affect Under Active Inference. In: Albarracin, M., Benrimoh, D., Buckley, C.L., Lanillos, P., Pitliya, R.J., Shimazaki, H., Stoianov, I.P., Verbelen, T., Wisse, M. (Eds.), Active Inference. IWAI 2025. Communications in Computer and Information Science, vol. 2857. Springer Nature Switzerland, Cham, pp. 208\nobreakdash-231. \href{https://doi.org/10.1007/978-3-032-16955-6_12}{\mbox{https://doi.org/}\allowbreak\mbox{10.1007/}\allowbreak\mbox{978\nobreakdash-3\nobreakdash-032\nobreakdash-16955\nobreakdash-6\_12}}

Hinrichs, N., Guzm\'{a}n, N., Weber, M., 2026b. On a geometry of interbrain networks. In: Proceedings of the Geometry, Topology, and Machine Learning Workshop. Proceedings of Machine Learning Research 325, 145\nobreakdash-152. \href{https://proceedings.mlr.press/v325/hinrichs26a.html}{\mbox{https://proceedings.mlr.press/}\allowbreak\mbox{v325/}\allowbreak\mbox{hinrichs26a.html}}

Hipp, J.F., Hawellek, D.J., Corbetta, M., Siegel, M., Engel, A.K., 2012. Large-scale cortical correlation structure of spontaneous oscillatory activity. Nature Neuroscience 15(6), 884\nobreakdash-890. \href{https://doi.org/10.1038/nn.3101}{\mbox{https://doi.org/}\allowbreak\mbox{10.1038/}\allowbreak\mbox{nn.3101}}

Hirsch, J., Zhang, X., Noah, J.A., Ono, Y., 2017. Frontal temporal and parietal systems synchronize within and across brains during live eye-to-eye contact. NeuroImage 157, 314\nobreakdash-330. \href{https://doi.org/10.1016/j.neuroimage.2017.06.018}{\mbox{https://doi.org/}\allowbreak\mbox{10.1016/}\allowbreak\mbox{j.neuroimage.2017.06.018}}

Hodge, R.D., Miller, J.A., Novotny, M., Kalmbach, B.E., Ting, J.T., Bakken, T.E., Aevermann, B.D., Barkan, E.R., Berkowitz-Cerasano, M.L., Cobbs, C., Diez-Fuertes, F., Ding, S.-L., McCorrison, J., Schork, N.J., Shehata, S.I., Smith, K.A., Sunkin, S.M., Tran, D.N., Venepally, P., Yanny, A.M., Steemers, F.J., Phillips, J.W., Bernard, A., Koch, C., Lasken, R.S., Scheuermann, R.H., Lein, E.S., 2020. Transcriptomic evidence that von Economo neurons are regionally specialized extratelencephalic-projecting excitatory neurons. Nature Communications 11(1), 1172. \href{https://doi.org/10.1038/s41467-020-14952-3}{\mbox{https://doi.org/}\allowbreak\mbox{10.1038/}\allowbreak\mbox{s41467\nobreakdash-020\nobreakdash-14952\nobreakdash-3}}

Hodgson, T.L., Hermens, F., Ezard, G., 2024. Gaze-speech coordination during social interaction in Parkinson\textquotesingle{}s disease. International Journal of Language \& Communication Disorders 59(2), 715\nobreakdash-727. \href{https://doi.org/10.1111/1460-6984.12960}{\mbox{https://doi.org/}\allowbreak\mbox{10.1111/}\allowbreak\mbox{1460\nobreakdash-6984.12960}}

Holroyd, C.B., 2022. Interbrain synchrony: on wavy ground. Trends in Neurosciences 45(5), 346\nobreakdash-357. \href{https://doi.org/10.1016/j.tins.2022.02.002}{\mbox{https://doi.org/}\allowbreak\mbox{10.1016/}\allowbreak\mbox{j.tins.2022.02.002}}

Ib\'{a}\~{n}ez, A., 2022. The mind\textquotesingle{}s golden cage and cognition in the wild. Trends in Cognitive Sciences 26(12), 1031\nobreakdash-1034. \href{https://doi.org/10.1016/j.tics.2022.07.008}{\mbox{https://doi.org/}\allowbreak\mbox{10.1016/}\allowbreak\mbox{j.tics.2022.07.008}}

Ib\'{a}\~{n}ez, A., Northoff, G., 2024. Intrinsic timescales and predictive allostatic interoception in brain health and disease. Neuroscience \& Biobehavioral Reviews 157, 105510. \href{https://doi.org/10.1016/j.neubiorev.2023.105510}{\mbox{https://doi.org/}\allowbreak\mbox{10.1016/}\allowbreak\mbox{j.neubiorev.2023.105510}}

Ib\'{a}\~{n}ez, A., Duran-Aniotz, C., Migeot, J., B\'{a}ez, S., Fittipaldi, S., Coronel-Oliveros, C., Eyre, H.A., Udeh-Momoh, C., Zetterberg, H., Alladi, S., Sandi, C., Robertson, I.H., Franzen, S., Farombi, T., Montalvo Ortiz, J.L., Seshadri, S., Court, F., Valdes-Sosa, P., Xu, J., Yu, C., Grinberg, L., Lawlor, B., Sachdev, P.S., Yaffe, K., Hachinski, V., Friston, K., Tagliazucchi, E., Santamar\'{\i}a-Garc\'{\i}a, H., 2025. Computational whole-body-exposome models for global precision brain health. Nature Communications 16(1), 11078. \href{https://doi.org/10.1038/s41467-025-67448-3}{\mbox{https://doi.org/}\allowbreak\mbox{10.1038/}\allowbreak\mbox{s41467\nobreakdash-025\nobreakdash-67448\nobreakdash-3}}

Ib\'{a}\~{n}ez, A., Roth, N., Colverson, A., Bailey, C., Miller, B., Dur\'{o}n-Reyes, D.E., Johnson, N., Castaner, O., Sacco, P.L., Cotter, E., Melloni, L., 2026. Music as a scientific metaphor for mind and brain. Neuroscience \& Biobehavioral Reviews 185, 106643. \href{https://doi.org/10.1016/j.neubiorev.2026.106643}{\mbox{https://doi.org/}\allowbreak\mbox{10.1016/}\allowbreak\mbox{j.neubiorev.2026.106643}}

Jiang, J., Dai, B., Peng, D., Zhu, C., Liu, L., Lu, C., 2012. Neural Synchronization during Face-to-Face Communication. The Journal of Neuroscience 32(45), 16064\nobreakdash-16069. \href{https://doi.org/10.1523/jneurosci.2926-12.2012}{\mbox{https://doi.org/}\allowbreak\mbox{10.1523/}\allowbreak\mbox{jneurosci.2926\nobreakdash-12.2012}}

Julien, C., 2006. The enigma of Mayer waves: Facts and models. Cardiovascular Research 70(1), 12\nobreakdash-21. \href{https://doi.org/10.1016/j.cardiores.2005.11.008}{\mbox{https://doi.org/}\allowbreak\mbox{10.1016/}\allowbreak\mbox{j.cardiores.2005.11.008}}

Kawasaki, M., Yamada, Y., Ushiku, Y., Miyauchi, E., Yamaguchi, Y., 2013. Inter-brain synchronization during coordination of speech rhythm in human-to-human social interaction. Scientific Reports 3(1), 1692. \href{https://doi.org/10.1038/srep01692}{\mbox{https://doi.org/}\allowbreak\mbox{10.1038/}\allowbreak\mbox{srep01692}}

Keil, C., 1987. Participatory discrepancies and the power of music. Cultural Anthropology 2(3), 275\nobreakdash-283. \href{https://doi.org/10.1525/can.1987.2.3.02a00010}{\mbox{https://doi.org/}\allowbreak\mbox{10.1525/}\allowbreak\mbox{can.1987.2.3.02a00010}}

Keitel, A., Gross, J., Kayser, C., 2018. Perceptually relevant speech tracking in auditory and motor cortex reflects distinct linguistic features. PLOS Biology 16(3), e2004473. \href{https://doi.org/10.1371/journal.pbio.2004473}{\mbox{https://doi.org/}\allowbreak\mbox{10.1371/}\allowbreak\mbox{journal.pbio.2004473}}

Keller, P.E., Novembre, G., Hove, M.J., 2014. Rhythm in joint action: psychological and neurophysiological mechanisms for real-time interpersonal coordination. Philosophical Transactions of the Royal Society B: Biological Sciences 369(1658), 20130394. \href{https://doi.org/10.1098/rstb.2013.0394}{\mbox{https://doi.org/}\allowbreak\mbox{10.1098/}\allowbreak\mbox{rstb.2013.0394}}

Kelsen, B.A., Sumich, A., Kasabov, N., Liang, S.H.Y., Wang, G.Y., 2022. What has social neuroscience learned from hyperscanning studies of spoken communication? A systematic review. Neuroscience \& Biobehavioral Reviews 132, 1249\nobreakdash-1262. \href{https://doi.org/10.1016/j.neubiorev.2020.09.008}{\mbox{https://doi.org/}\allowbreak\mbox{10.1016/}\allowbreak\mbox{j.neubiorev.2020.09.008}}

Kingsbury, L., Hong, W., 2020. A Multi-Brain Framework for Social Interaction. Trends in Neurosciences 43(9), 651\nobreakdash-666. \href{https://doi.org/10.1016/j.tins.2020.06.008}{\mbox{https://doi.org/}\allowbreak\mbox{10.1016/}\allowbreak\mbox{j.tins.2020.06.008}}

Kinreich, S., Djalovski, A., Kraus, L., Louzoun, Y., Feldman, R., 2017. Brain-to-Brain Synchrony during Naturalistic Social Interactions. Scientific Reports 7(1), 17060. \href{https://doi.org/10.1038/s41598-017-17339-5}{\mbox{https://doi.org/}\allowbreak\mbox{10.1038/}\allowbreak\mbox{s41598\nobreakdash-017\nobreakdash-17339\nobreakdash-5}}

Klimesch, W., 2018. The frequency architecture of brain and brain body oscillations: an analysis. European Journal of Neuroscience 48(7), 2431\nobreakdash-2453. \href{https://doi.org/10.1111/ejn.14192}{\mbox{https://doi.org/}\allowbreak\mbox{10.1111/}\allowbreak\mbox{ejn.14192}}

Konvalinka, I., Xygalatas, D., Bulbulia, J., Schj\o{}dt, U., Jegind\o{}, E.-M., Wallot, S., Van Orden, G., Roepstorff, A., 2011. Synchronized arousal between performers and related spectators in a fire-walking ritual. Proceedings of the National Academy of Sciences 108(20), 8514\nobreakdash-8519. \href{https://doi.org/10.1073/pnas.1016955108}{\mbox{https://doi.org/}\allowbreak\mbox{10.1073/}\allowbreak\mbox{pnas.1016955108}}

Konvalinka, I., Bauer, M., Stahlhut, C., Hansen, L.K., Roepstorff, A., Frith, C.D., 2014. Frontal alpha oscillations distinguish leaders from followers: Multivariate decoding of mutually interacting brains. NeuroImage 94, 79\nobreakdash-88. \href{https://doi.org/10.1016/j.neuroimage.2014.03.003}{\mbox{https://doi.org/}\allowbreak\mbox{10.1016/}\allowbreak\mbox{j.neuroimage.2014.03.003}}

Konvalinka, I., Sebanz, N., Knoblich, G., 2026. The Social, Decoupled Self: Interpersonal Synchronization of Breathing Alters Intrapersonal Cardiorespiratory Coupling. Annals of the New York Academy of Sciences 1559(1), e70285. \href{https://doi.org/10.1111/nyas.70285}{\mbox{https://doi.org/}\allowbreak\mbox{10.1111/}\allowbreak\mbox{nyas.70285}}

K\"{o}sem, A., Bosker, H.R., Takashima, A., Meyer, A., Jensen, O., Hagoort, P., 2018. Neural Entrainment Determines the Words We Hear. Current Biology 28(18), 2867\nobreakdash-2875.e3. \href{https://doi.org/10.1016/j.cub.2018.07.023}{\mbox{https://doi.org/}\allowbreak\mbox{10.1016/}\allowbreak\mbox{j.cub.2018.07.023}}

Koul, A., Ahmar, D., Iannetti, G.D., Novembre, G., 2023. Spontaneous dyadic behavior predicts the emergence of interpersonal neural synchrony. NeuroImage 277, 120233. \href{https://doi.org/10.1016/j.neuroimage.2023.120233}{\mbox{https://doi.org/}\allowbreak\mbox{10.1016/}\allowbreak\mbox{j.neuroimage.2023.120233}}

Kruppa, J.A., Reindl, V., Gerloff, C., Oberwelland Weiss, E., Prinz, J., Herpertz-Dahlmann, B., Konrad, K., Schulte-R\"{u}ther, M., 2021. Brain and motor synchrony in children and adolescents with ASD~- a f\abrfN NIRS hyperscanning study. Social Cognitive and Affective Neuroscience 16(1\nobreakdash-2), 103\nobreakdash-116. \href{https://doi.org/10.1093/scan/nsaa092}{\mbox{https://doi.org/}\allowbreak\mbox{10.1093/}\allowbreak\mbox{scan/}\allowbreak\mbox{nsaa092}}

Kupper, Z., Ramseyer, F., Hoffmann, H., Tschacher, W., 2015. Nonverbal Synchrony in Social Interactions of Patients with Schizophrenia Indicates Socio-Communicative Deficits. PLOS ONE 10(12), e0145882. \href{https://doi.org/10.1371/journal.pone.0145882}{\mbox{https://doi.org/}\allowbreak\mbox{10.1371/}\allowbreak\mbox{journal.pone.0145882}}

Lancaster, G., Iatsenko, D., Pidde, A., Ticcinelli, V., Stefanovska, A., 2018. Surrogate data for hypothesis testing of physical systems. Physics Reports 748, 1\nobreakdash-60. \href{https://doi.org/10.1016/j.physrep.2018.06.001}{\mbox{https://doi.org/}\allowbreak\mbox{10.1016/}\allowbreak\mbox{j.physrep.2018.06.001}}

Laumann, T.O., Snyder, A.Z., Mitra, A., Gordon, E.M., Gratton, C., Adeyemo, B., Gilmore, A.W., Nelson, S.M., Berg, J.J., Greene, D.J., McCarthy, J.E., Tagliazucchi, E., Laufs, H., Schlaggar, B.L., Dosenbach, N.U.F., Petersen, S.E., 2017. On the Stability of BOLD fMRI Correlations. Cerebral Cortex 27(10), 4719\nobreakdash-4732. \href{https://doi.org/10.1093/cercor/bhw265}{\mbox{https://doi.org/}\allowbreak\mbox{10.1093/}\allowbreak\mbox{cercor/}\allowbreak\mbox{bhw265}}

Lavezzo, L., Bhadra, K., Ceravolo, L., H\"{u}ppi, P., Scilingo, E.P., Grandjean, D., P\'{e}ron, J., Nardelli, M., Filippa, M., 2026. On human synchrony: A systematic review of the origins of physiological and neural synchrony in parent-infant dyads (0\nobreakdash-12 months). Neuroscience \& Biobehavioral Reviews 185, 106622. \href{https://doi.org/10.1016/j.neubiorev.2026.106622}{\mbox{https://doi.org/}\allowbreak\mbox{10.1016/}\allowbreak\mbox{j.neubiorev.2026.106622}}

Lehmann, K., Bolis, D., Friston, K.J., Schilbach, L., Ramstead, M.J.D., Kanske, P., 2024. An Active-Inference Approach to Second-Person Neuroscience. Perspectives on Psychological Science 19(6), 931\nobreakdash-951. \href{https://doi.org/10.1177/17456916231188000}{\mbox{https://doi.org/}\allowbreak\mbox{10.1177/}\allowbreak\mbox{17456916231188000}}

Leonardi, N., Van De Ville, D., 2015. On spurious and real fluctuations of dynamic functional connectivity during rest. NeuroImage 104, 430\nobreakdash-436. \href{https://doi.org/10.1016/j.neuroimage.2014.09.007}{\mbox{https://doi.org/}\allowbreak\mbox{10.1016/}\allowbreak\mbox{j.neuroimage.2014.09.007}}

Leong, V., Byrne, E., Clackson, K., Georgieva, S., Lam, S., Wass, S., 2017. Speaker gaze increases information coupling between infant and adult brains. Proceedings of the National Academy of Sciences 114(50), 13290\nobreakdash-13295. \href{https://doi.org/10.1073/pnas.1702493114}{\mbox{https://doi.org/}\allowbreak\mbox{10.1073/}\allowbreak\mbox{pnas.1702493114}}

Lettieri, G., 2026. Integrating neural, physiological, and interoceptive measures in social interaction. Frontiers in Neuroscience 20, 1771470. \href{https://doi.org/10.3389/fnins.2026.1771470}{\mbox{https://doi.org/}\allowbreak\mbox{10.3389/}\allowbreak\mbox{fnins.2026.1771470}}

Levenson, R.W., Gottman, J.M., 1983. Marital interaction: Physiological linkage and affective exchange. Journal of Personality and Social Psychology 45(3), 587\nobreakdash-597. \href{https://doi.org/10.1037/0022-3514.45.3.587}{\mbox{https://doi.org/}\allowbreak\mbox{10.1037/}\allowbreak\mbox{0022\nobreakdash-3514.45.3.587}}

Levinson, S.C., 2016. Turn-taking in Human Communication~- Origins and Implications for Language Processing. Trends in Cognitive Sciences 20(1), 6\nobreakdash-14. \href{https://doi.org/10.1016/j.tics.2015.10.010}{\mbox{https://doi.org/}\allowbreak\mbox{10.1016/}\allowbreak\mbox{j.tics.2015.10.010}}

Levy, J., Goldstein, A., Feldman, R., 2017. Perception of social synchrony induces mother-child gamma coupling in the social brain. Social Cognitive and Affective Neuroscience 12(7), 1036\nobreakdash-1046. \href{https://doi.org/10.1093/scan/nsx032}{\mbox{https://doi.org/}\allowbreak\mbox{10.1093/}\allowbreak\mbox{scan/}\allowbreak\mbox{nsx032}}

Lewin, K., 1939. Field theory and experiment in social psychology: Concepts and methods. American Journal of Sociology 44(6), 868\nobreakdash-896. \href{https://doi.org/10.1086/218177}{\mbox{https://doi.org/}\allowbreak\mbox{10.1086/}\allowbreak\mbox{218177}}

Li, Y., Guan, S., Yang, D., Li, D., Xu, Q., Zhang, Y., Li, R., 2025. Inter-brain synchrony to delineate the social impairment in autism spectrum disorder: a systematic review on hyperscanning studies. Psychoradiology 5, kkaf025. \href{https://doi.org/10.1093/psyrad/kkaf025}{\mbox{https://doi.org/}\allowbreak\mbox{10.1093/}\allowbreak\mbox{psyrad/}\allowbreak\mbox{kkaf025}}

Li, Y., Si, Y., Pang, X., Li, S., Jiang, L., Yi, C., Yao, D., Li, F., Xu, P., 2026a. EEG hyperscanning reveals dynamic interbrain network patterns during interactive social decision-making. Communications Biology 9(1), 595. \href{https://doi.org/10.1038/s42003-026-09852-z}{\mbox{https://doi.org/}\allowbreak\mbox{10.1038/}\allowbreak\mbox{s42003\nobreakdash-026\nobreakdash-09852-z}}

Li, Y., Li, S., Li, Y., Pang, X., Yi, C., Jiang, L., Yao, D., Wu, W., Li, F., Xu, P., 2026b. Temporal synchrony and spatial similarity of interbrain subnetworks predict dyadic social interaction. Communications Biology 9(1), 589. \href{https://doi.org/10.1038/s42003-026-09854-x}{\mbox{https://doi.org/}\allowbreak\mbox{10.1038/}\allowbreak\mbox{s42003\nobreakdash-026\nobreakdash-09854-x}}

Lindenberger, U., Li, S.-C., Gruber, W., M\"{u}ller, V., 2009. Brains swinging in concert: cortical phase synchronization while playing guitar. BMC Neuroscience 10(1), 22. \href{https://doi.org/10.1186/1471-2202-10-22}{\mbox{https://doi.org/}\allowbreak\mbox{10.1186/}\allowbreak\mbox{1471\nobreakdash-2202\nobreakdash-10\nobreakdash-22}}

Long, Y., Chen, C., Wu, K., Zhou, S., Zhou, F., Zheng, L., Zhao, H., Zhai, Y., Lu, C., 2022. Interpersonal conflict increases interpersonal neural synchronization in romantic couples. Cerebral Cortex 32(15), 3254\nobreakdash-3268. \href{https://doi.org/10.1093/cercor/bhab413}{\mbox{https://doi.org/}\allowbreak\mbox{10.1093/}\allowbreak\mbox{cercor/}\allowbreak\mbox{bhab413}}

Markus, A., Shamay-Tsoory, S.G., 2024. Hyperscanning: from inter-brain coupling to causality. Frontiers in Human Neuroscience 18, 1497034. \href{https://doi.org/10.3389/fnhum.2024.1497034}{\mbox{https://doi.org/}\allowbreak\mbox{10.3389/}\allowbreak\mbox{fnhum.2024.1497034}}

Marriott Haresign, I., Phillips, E.A.M., Whitehorn, M., Goupil, L., Noreika, V., Leong, V., Wass, S.V., 2022. Measuring the temporal dynamics of inter-personal neural entrainment in continuous child-adult EEG hyperscanning data. Developmental Cognitive Neuroscience 54, 101093. \href{https://doi.org/10.1016/j.dcn.2022.101093}{\mbox{https://doi.org/}\allowbreak\mbox{10.1016/}\allowbreak\mbox{j.dcn.2022.101093}}

Maslov, S., Sneppen, K., 2002. Specificity and Stability in Topology of Protein Networks. Science 296(5569), 910\nobreakdash-913. \href{https://doi.org/10.1126/science.1065103}{\mbox{https://doi.org/}\allowbreak\mbox{10.1126/}\allowbreak\mbox{science.1065103}}

Mayo, O., Gordon, I., 2020. In and out of synchrony~- Behavioral and physiological dynamics of dyadic interpersonal coordination. Psychophysiology 57(6), e13574. \href{https://doi.org/10.1111/psyp.13574}{\mbox{https://doi.org/}\allowbreak\mbox{10.1111/}\allowbreak\mbox{psyp.13574}}

McFarland, D.H., 2001. Respiratory Markers of Conversational Interaction. Journal of Speech, Language, and Hearing Research 44(1), 128\nobreakdash-143. \href{https://doi.org/10.1044/1092-4388(2001/012)}{\mbox{https://doi.org/}\allowbreak\mbox{10.1044/}\allowbreak\mbox{1092\nobreakdash-4388(2001/}\allowbreak\mbox{012)}}

Merritt, H., Bolis, D., 2026. From the Social to the Individual: Human Interdependence Calls for Explanatory Reversal in Mind and Brain. PsyArXiv [preprint]. \href{https://doi.org/10.31234/osf.io/eabr5_v1}{\mbox{https://doi.org/}\allowbreak\mbox{10.31234/}\allowbreak\mbox{osf.io/}\allowbreak\mbox{eabr5\_v1}}

Milton, D.E.M., 2012. On the ontological status of autism: the \textquotesingle{}double empathy problem\textquotesingle{}. Disability \& Society 27(6), 883\nobreakdash-887. \href{https://doi.org/10.1080/09687599.2012.710008}{\mbox{https://doi.org/}\allowbreak\mbox{10.1080/}\allowbreak\mbox{09687599.2012.710008}}

Mitkidis, P., McGraw, J.J., Roepstorff, A., Wallot, S., 2015. Building trust: Heart rate synchrony and arousal during joint action increased by public goods game. Physiology \& Behavior 149, 101\nobreakdash-106. \href{https://doi.org/10.1016/j.physbeh.2015.05.033}{\mbox{https://doi.org/}\allowbreak\mbox{10.1016/}\allowbreak\mbox{j.physbeh.2015.05.033}}

Montague, P.R., Berns, G.S., Cohen, J.D., McClure, S.M., Pagnoni, G., Dhamala, M., Wiest, M.C., Karpov, I., King, R.D., Apple, N., Fisher, R.E., 2002. Hyperscanning: Simultaneous fMRI during Linked Social Interactions. NeuroImage 16(4), 1159\nobreakdash-1164. \href{https://doi.org/10.1006/nimg.2002.1150}{\mbox{https://doi.org/}\allowbreak\mbox{10.1006/}\allowbreak\mbox{nimg.2002.1150}}

Moreau, Q., Adel, L., Douglas, C., Ranjbaran, G., Dumas, G., 2022. A neurodynamic model of inter-brain coupling in the gamma band. Journal of Neurophysiology 128(5), 1085\nobreakdash-1090. \href{https://doi.org/10.1152/jn.00224.2022}{\mbox{https://doi.org/}\allowbreak\mbox{10.1152/}\allowbreak\mbox{jn.00224.2022}}

Moreau, Q., Brun, F., Ayrolles, A., Nadel, J., Dumas, G., 2024. Distinct social behavior and inter-brain connectivity in Dyads with autistic individuals. Social Neuroscience 19(2), 124\nobreakdash-136. \href{https://doi.org/10.1080/17470919.2024.2379917}{\mbox{https://doi.org/}\allowbreak\mbox{10.1080/}\allowbreak\mbox{17470919.2024.2379917}}

M\"{u}ller, V., 2026. Self-organization and circular causation as synergetic foundations of social interaction: a multilayer network perspective. Frontiers in Network Physiology 6, 1776969. \href{https://doi.org/10.3389/fnetp.2026.1776969}{\mbox{https://doi.org/}\allowbreak\mbox{10.3389/}\allowbreak\mbox{fnetp.2026.1776969}}

M\"{u}ller, V., Lindenberger, U., 2011. Cardiac and Respiratory Patterns Synchronize between Persons during Choir Singing. PLoS ONE 6(9), e24893. \href{https://doi.org/10.1371/journal.pone.0024893}{\mbox{https://doi.org/}\allowbreak\mbox{10.1371/}\allowbreak\mbox{journal.pone.0024893}}

M\"{u}ller, V., Lindenberger, U., 2023. Intra- and interbrain synchrony and hyperbrain network dynamics of a guitarist quartet and its audience during a concert. Annals of the New York Academy of Sciences 1523(1), 74\nobreakdash-90. \href{https://doi.org/10.1111/nyas.14987}{\mbox{https://doi.org/}\allowbreak\mbox{10.1111/}\allowbreak\mbox{nyas.14987}}

M\"{u}ller, V., Lindenberger, U., 2024. Hyper-brain hyper-frequency network topology dynamics when playing guitar in quartet. Frontiers in Human Neuroscience 18, 1416667. \href{https://doi.org/10.3389/fnhum.2024.1416667}{\mbox{https://doi.org/}\allowbreak\mbox{10.3389/}\allowbreak\mbox{fnhum.2024.1416667}}

Newman, M.E.J., 2006. Modularity and community structure in networks. Proceedings of the National Academy of Sciences 103(23), 8577\nobreakdash-8582. \href{https://doi.org/10.1073/pnas.0601602103}{\mbox{https://doi.org/}\allowbreak\mbox{10.1073/}\allowbreak\mbox{pnas.0601602103}}

Nguyen, T., Abney, D.H., Salamander, D., Bertenthal, B.I., Hoehl, S., 2021. Proximity and touch are associated with neural but not physiological synchrony in naturalistic mother-infant interactions. NeuroImage 244, 118599. \href{https://doi.org/10.1016/j.neuroimage.2021.118599}{\mbox{https://doi.org/}\allowbreak\mbox{10.1016/}\allowbreak\mbox{j.neuroimage.2021.118599}}

Ni, C.-C., Lin, Y.-Y., Luo, F., Gao, J., 2019. Community Detection on Networks with Ricci Flow. Scientific Reports 9(1), 9984. \href{https://doi.org/10.1038/s41598-019-46380-9}{\mbox{https://doi.org/}\allowbreak\mbox{10.1038/}\allowbreak\mbox{s41598\nobreakdash-019\nobreakdash-46380\nobreakdash-9}}

Noah, J.A., Zhang, X., Dravida, S., Ono, Y., Naples, A., McPartland, J.C., Hirsch, J., 2020. Real-Time Eye-to-Eye Contact Is Associated With Cross-Brain Neural Coupling in Angular Gyrus. Frontiers in Human Neuroscience 14, 19. \href{https://doi.org/10.3389/fnhum.2020.00019}{\mbox{https://doi.org/}\allowbreak\mbox{10.3389/}\allowbreak\mbox{fnhum.2020.00019}}

Nolte, G., Bai, O., Wheaton, L., Mari, Z., Vorbach, S., Hallett, M., 2004. Identifying true brain interaction from EEG data using the imaginary part of coherency. Clinical Neurophysiology 115(10), 2292\nobreakdash-2307. \href{https://doi.org/10.1016/j.clinph.2004.04.029}{\mbox{https://doi.org/}\allowbreak\mbox{10.1016/}\allowbreak\mbox{j.clinph.2004.04.029}}

Nombela, C., Hughes, L.E., Owen, A.M., Grahn, J.A., 2013. Into the groove: Can rhythm influence Parkinson\textquotesingle{}s disease? Neuroscience \& Biobehavioral Reviews 37(10), 2564\nobreakdash-2570. \href{https://doi.org/10.1016/j.neubiorev.2013.08.003}{\mbox{https://doi.org/}\allowbreak\mbox{10.1016/}\allowbreak\mbox{j.neubiorev.2013.08.003}}

Northoff, G., Sandsten, K.E., Nordgaard, J., Kjaer, T.W., Parnas, J., 2021. The Self and Its Prolonged Intrinsic Neural Timescale in Schizophrenia. Schizophrenia Bulletin 47(1), 170\nobreakdash-179. \href{https://doi.org/10.1093/schbul/sbaa083}{\mbox{https://doi.org/}\allowbreak\mbox{10.1093/}\allowbreak\mbox{schbul/}\allowbreak\mbox{sbaa083}}

Novembre, G., Iannetti, G.D., 2021. Hyperscanning Alone Cannot Prove Causality. Multibrain Stimulation Can. Trends in Cognitive Sciences 25(2), 96\nobreakdash-99. \href{https://doi.org/10.1016/j.tics.2020.11.003}{\mbox{https://doi.org/}\allowbreak\mbox{10.1016/}\allowbreak\mbox{j.tics.2020.11.003}}

Novembre, G., Knoblich, G., Dunne, L., Keller, P.E., 2017. Interpersonal synchrony enhanced through 20~Hz phase-coupled dual brain stimulation. Social Cognitive and Affective Neuroscience 12(4), 662\nobreakdash-670. \href{https://doi.org/10.1093/scan/nsw172}{\mbox{https://doi.org/}\allowbreak\mbox{10.1093/}\allowbreak\mbox{scan/}\allowbreak\mbox{nsw172}}

Novembre, G., Koul, A., Bigand, F., 2026. Interpersonal neural synchrony: one label, many phenomena. Trends in Neurosciences 49(11), 908\nobreakdash-910. \href{https://doi.org/10.1016/j.tins.2026.09.006}{\mbox{https://doi.org/}\allowbreak\mbox{10.1016/}\allowbreak\mbox{j.tins.2026.09.006}}

Nowak, A., Vallacher, R.R., Zochowski, M., Rychwalska, A., 2017. Functional Synchronization: The Emergence of Coordinated Activity in Human Systems. Frontiers in Psychology 8, 945. \href{https://doi.org/10.3389/fpsyg.2017.00945}{\mbox{https://doi.org/}\allowbreak\mbox{10.3389/}\allowbreak\mbox{fpsyg.2017.00945}}

Nozawa, T., Sasaki, Y., Sakaki, K., Yokoyama, R., Kawashima, R., 2016. Interpersonal frontopolar neural synchronization in group communication: An exploration toward f\abrfN NIRS hyperscanning of natural interactions. NeuroImage 133, 484\nobreakdash-497. \href{https://doi.org/10.1016/j.neuroimage.2016.03.059}{\mbox{https://doi.org/}\allowbreak\mbox{10.1016/}\allowbreak\mbox{j.neuroimage.2016.03.059}}

Obleser, J., Kayser, C., 2019. Neural Entrainment and Attentional Selection in the Listening Brain. Trends in Cognitive Sciences 23(11), 913\nobreakdash-926. \href{https://doi.org/10.1016/j.tics.2019.08.004}{\mbox{https://doi.org/}\allowbreak\mbox{10.1016/}\allowbreak\mbox{j.tics.2019.08.004}}

Ollivier, Y., 2009. Ricci curvature of Markov chains on metric spaces. Journal of Functional Analysis 256(3), 810\nobreakdash-864. \href{https://doi.org/10.1016/j.jfa.2008.11.001}{\mbox{https://doi.org/}\allowbreak\mbox{10.1016/}\allowbreak\mbox{j.jfa.2008.11.001}}

Palumbo, R.V., Marraccini, M.E., Weyandt, L.L., Wilder-Smith, O., McGee, H.A., Liu, S., Goodwin, M.S., 2017. Interpersonal Autonomic Physiology: A Systematic Review of the Literature. Personality and Social Psychology Review 21(2), 99\nobreakdash-141. \href{https://doi.org/10.1177/1088868316628405}{\mbox{https://doi.org/}\allowbreak\mbox{10.1177/}\allowbreak\mbox{1088868316628405}}

Pan, Y., Wen, Y., Jin, J., Chen, J., 2023. The interpersonal computational psychiatry of social coordination in schizophrenia. The Lancet Psychiatry 10(10), 801\nobreakdash-808. \href{https://doi.org/10.1016/s2215-0366(23)00146-3}{\mbox{https://doi.org/}\allowbreak\mbox{10.1016/}\allowbreak\mbox{s2215\nobreakdash-0366(23)00146\nobreakdash-3}}

Peelle, J.E., Davis, M.H., 2012. Neural Oscillations Carry Speech Rhythm through to Comprehension. Frontiers in Psychology 3, 320. \href{https://doi.org/10.3389/fpsyg.2012.00320}{\mbox{https://doi.org/}\allowbreak\mbox{10.3389/}\allowbreak\mbox{fpsyg.2012.00320}}

P\'{e}rez, A., Carreiras, M., Du\~{n}abeitia, J.A., 2017. Brain-to-brain entrainment: EEG interbrain synchronization while speaking and listening. Scientific Reports 7(1), 4190. \href{https://doi.org/10.1038/s41598-017-04464-4}{\mbox{https://doi.org/}\allowbreak\mbox{10.1038/}\allowbreak\mbox{s41598\nobreakdash-017\nobreakdash-04464\nobreakdash-4}}

P\'{e}rez, A., Dumas, G., Karadag, M., Du\~{n}abeitia, J.A., 2019. Differential brain-to-brain entrainment while speaking and listening in native and foreign languages. Cortex 111, 303\nobreakdash-315. \href{https://doi.org/10.1016/j.cortex.2018.11.026}{\mbox{https://doi.org/}\allowbreak\mbox{10.1016/}\allowbreak\mbox{j.cortex.2018.11.026}}

Pressman, P.S., Montembeault, M., Matthewson, G., Lemieux, E., Brusilovsky, J., Miller, B.L., Gorno-Tempini, M.L., Rankin, K., Levenson, R.W., 2024. Conversational turn-taking in frontotemporal dementia and related disorders. Journal of Neurology, Neurosurgery \& Psychiatry 95(2), 197\nobreakdash-198. \href{https://doi.org/10.1136/jnnp-2023-331389}{\mbox{https://doi.org/}\allowbreak\mbox{10.1136/}\allowbreak\mbox{jnnp-2023\nobreakdash-331389}}

Raffard, S., Salesse, R.N., Marin, L., Del-Monte, J., Schmidt, R.C., Varlet, M., Bardy, B.G., Boulenger, J.-P., Capdevielle, D., 2015. Social priming enhances interpersonal synchronization and feeling of connectedness towards schizophrenia patients. Scientific Reports 5(1), 8156. \href{https://doi.org/10.1038/srep08156}{\mbox{https://doi.org/}\allowbreak\mbox{10.1038/}\allowbreak\mbox{srep08156}}

Raut, R.V., Snyder, A.Z., Mitra, A., Yellin, D., Fujii, N., Malach, R., Raichle, M.E., 2021. Global waves synchronize the brain\textquotesingle{}s functional systems with fluctuating arousal. Science Advances 7(30), eabf2709. \href{https://doi.org/10.1126/sciadv.abf2709}{\mbox{https://doi.org/}\allowbreak\mbox{10.1126/}\allowbreak\mbox{sciadv.abf2709}}

Redcay, E., Schilbach, L., 2019. Using second-person neuroscience to elucidate the mechanisms of social interaction. Nature Reviews Neuroscience 20(8), 495\nobreakdash-505. \href{https://doi.org/10.1038/s41583-019-0179-4}{\mbox{https://doi.org/}\allowbreak\mbox{10.1038/}\allowbreak\mbox{s41583\nobreakdash-019\nobreakdash-0179\nobreakdash-4}}

Reddan, M.C., Young, H., Falkner, J., L\'{o}pez-Sol\`{a}, M., Wager, T.D., 2020. Touch and social support influence interpersonal synchrony and pain. Social Cognitive and Affective Neuroscience 15(10), 1064\nobreakdash-1075. \href{https://doi.org/10.1093/scan/nsaa048}{\mbox{https://doi.org/}\allowbreak\mbox{10.1093/}\allowbreak\mbox{scan/}\allowbreak\mbox{nsaa048}}

Reddy, V., Markova, G., Wallot, S., 2013. Anticipatory Adjustments to Being Picked Up in Infancy. PLoS ONE 8(6), e65289. \href{https://doi.org/10.1371/journal.pone.0065289}{\mbox{https://doi.org/}\allowbreak\mbox{10.1371/}\allowbreak\mbox{journal.pone.0065289}}

Regal, P.J., Connolly, M.S., 1980. Social influences on biological rhythms. Behaviour 72(3\nobreakdash-4), 171\nobreakdash-199. \href{https://doi.org/10.1163/156853980X00104}{\mbox{https://doi.org/}\allowbreak\mbox{10.1163/}\allowbreak\mbox{156853980X00104}}

Reindl, V., Wass, S., Leong, V., Scharke, W., Wistuba, S., Wirth, C.L., Konrad, K., Gerloff, C., 2022. Multimodal hyperscanning reveals that synchrony of body and mind are distinct in mother-child dyads. NeuroImage 251, 118982. \href{https://doi.org/10.1016/j.neuroimage.2022.118982}{\mbox{https://doi.org/}\allowbreak\mbox{10.1016/}\allowbreak\mbox{j.neuroimage.2022.118982}}

Richardson, M.J., Harrison, S.J., Kallen, R.W., Walton, A., Eiler, B.A., Saltzman, E., Schmidt, R.C., 2015. Self-organized complementary joint action: Behavioral dynamics of an interpersonal collision-avoidance task. Journal of Experimental Psychology: Human Perception and Performance 41(3), 665\nobreakdash-679. \href{https://doi.org/10.1037/xhp0000041}{\mbox{https://doi.org/}\allowbreak\mbox{10.1037/}\allowbreak\mbox{xhp0000041}}

Rochet-Capellan, A., Fuchs, S., 2014. Take a breath and take the turn: how breathing meets turns in spontaneous dialogue. Philosophical Transactions of the Royal Society B: Biological Sciences 369(1658), 20130399. \href{https://doi.org/10.1098/rstb.2013.0399}{\mbox{https://doi.org/}\allowbreak\mbox{10.1098/}\allowbreak\mbox{rstb.2013.0399}}

Rubinov, M., Sporns, O., 2010. Complex network measures of brain connectivity: Uses and interpretations. NeuroImage 52(3), 1059\nobreakdash-1069. \href{https://doi.org/10.1016/j.neuroimage.2009.10.003}{\mbox{https://doi.org/}\allowbreak\mbox{10.1016/}\allowbreak\mbox{j.neuroimage.2009.10.003}}

Salamone, P.C., Legaz, A., Sede\~{n}o, L., Moguilner, S., Fraile-Vazquez, M., Campo, C.G., Fittipaldi, S., Yoris, A., Miranda, M., Birba, A., Galiani, A., Abrevaya, S., Neely, A., Caro, M.M., Alifano, F., Villagra, R., Anunziata, F., Okada de Oliveira, M., Pautassi, R.M., Slachevsky, A., Serrano, C., Garc\'{\i}a, A.M., Ib\'{a}\~{n}ez, A., 2021. Interoception Primes Emotional Processing: Multimodal Evidence from Neurodegeneration. The Journal of Neuroscience 41(19), 4276\nobreakdash-4292. \href{https://doi.org/10.1523/jneurosci.2578-20.2021}{\mbox{https://doi.org/}\allowbreak\mbox{10.1523/}\allowbreak\mbox{jneurosci.2578\nobreakdash-20.2021}}

Samal, A., Sreejith, R.P., Gu, J., Liu, S., Saucan, E., Jost, J., 2018. Comparative analysis of two discretizations of Ricci curvature for complex networks. Scientific Reports 8(1), 8650. \href{https://doi.org/10.1038/s41598-018-27001-3}{\mbox{https://doi.org/}\allowbreak\mbox{10.1038/}\allowbreak\mbox{s41598\nobreakdash-018\nobreakdash-27001\nobreakdash-3}}

S\"{a}nger, J., M\"{u}ller, V., Lindenberger, U., 2012. Intra- and interbrain synchronization and network properties when playing guitar in duets. Frontiers in Human Neuroscience 6, 312. \href{https://doi.org/10.3389/fnhum.2012.00312}{\mbox{https://doi.org/}\allowbreak\mbox{10.3389/}\allowbreak\mbox{fnhum.2012.00312}}

Schilbach, L., 2016. Towards a second-person neuropsychiatry. Philosophical Transactions of the Royal Society B: Biological Sciences 371(1686), 20150081. \href{https://doi.org/10.1098/rstb.2015.0081}{\mbox{https://doi.org/}\allowbreak\mbox{10.1098/}\allowbreak\mbox{rstb.2015.0081}}

Schilbach, L., Redcay, E., 2025. Synchrony Across Brains. Annual Review of Psychology 76(1), 883\nobreakdash-911. \href{https://doi.org/10.1146/annurev-psych-080123-101149}{\mbox{https://doi.org/}\allowbreak\mbox{10.1146/}\allowbreak\mbox{annurev-psych-080123\nobreakdash-101149}}

Schilbach, L., Timmermans, B., Reddy, V., Costall, A., Bente, G., Schlicht, T., Vogeley, K., 2013. Toward a second-person neuroscience. Behavioral and Brain Sciences 36(4), 393\nobreakdash-414. \href{https://doi.org/10.1017/s0140525x12000660}{\mbox{https://doi.org/}\allowbreak\mbox{10.1017/}\allowbreak\mbox{s0140525x12000660}}

Schneider, I., Moreau, Q., Neudecker, D., Herpertz, S.C., Dumas, G., 2026. Positive interactions and active mentalizing facilitate inter-brain synchronization in couples. Social Cognitive and Affective Neuroscience 21(1), nsag083. \href{https://doi.org/10.1093/scan/nsag083}{\mbox{https://doi.org/}\allowbreak\mbox{10.1093/}\allowbreak\mbox{scan/}\allowbreak\mbox{nsag083}}

Shadaydeh, M., Noering, V., Franz, M., Chand, T., Croy, I., Denzler, J., 2025. Directionality of Interpersonal Neural Influence in Functional Near-Infrared Spectroscopy Hyperscanning: Feasibility of Information-Theoretic Causality Analysis in Motor Tasks. European Journal of Neuroscience 62(6), e70252. \href{https://doi.org/10.1111/ejn.70252}{\mbox{https://doi.org/}\allowbreak\mbox{10.1111/}\allowbreak\mbox{ejn.70252}}

Sharika, K.M., Thaikkandi, S., Nivedita, Platt, M.L., 2024. Interpersonal heart rate synchrony predicts effective information processing in a naturalistic group decision-making task. Proceedings of the National Academy of Sciences 121(21), e2313801121. \href{https://doi.org/10.1073/pnas.2313801121}{\mbox{https://doi.org/}\allowbreak\mbox{10.1073/}\allowbreak\mbox{pnas.2313801121}}

Shine, J.M., Bissett, P.G., Bell, P.T., Koyejo, O., Balsters, J.H., Gorgolewski, K.J., Moodie, C.A., Poldrack, R.A., 2016. The Dynamics of Functional Brain Networks: Integrated Network States during Cognitive Task Performance. Neuron 92(2), 544\nobreakdash-554. \href{https://doi.org/10.1016/j.neuron.2016.09.018}{\mbox{https://doi.org/}\allowbreak\mbox{10.1016/}\allowbreak\mbox{j.neuron.2016.09.018}}

Sia, J., Jonckheere, E., Bogdan, P., 2019. Ollivier-Ricci Curvature-Based Method to Community Detection in Complex Networks. Scientific Reports 9(1), 9800. \href{https://doi.org/10.1038/s41598-019-46079-x}{\mbox{https://doi.org/}\allowbreak\mbox{10.1038/}\allowbreak\mbox{s41598\nobreakdash-019\nobreakdash-46079-x}}

Siegel, M., Donner, T.H., Engel, A.K., 2012. Spectral fingerprints of large-scale neuronal interactions. Nature Reviews Neuroscience 13(2), 121\nobreakdash-134. \href{https://doi.org/10.1038/nrn3137}{\mbox{https://doi.org/}\allowbreak\mbox{10.1038/}\allowbreak\mbox{nrn3137}}

Silfwerbrand, L., Koike, Y., Nystr\"{o}m, P., Gingnell, M., 2024. Directed causal effect with PCMCI in hyperscanning EEG time series. Frontiers in Neuroscience 18, 1305918. \href{https://doi.org/10.3389/fnins.2024.1305918}{\mbox{https://doi.org/}\allowbreak\mbox{10.3389/}\allowbreak\mbox{fnins.2024.1305918}}

Singer, W., 1993. Synchronization of Cortical Activity and its Putative Role in Information Processing and Learning. Annual Review of Physiology 55(1), 349\nobreakdash-374. \href{https://doi.org/10.1146/annurev.ph.55.030193.002025}{\mbox{https://doi.org/}\allowbreak\mbox{10.1146/}\allowbreak\mbox{annurev.ph.55.030193.002025}}

Speer, S.P.H., Mwilambwe-Tshilobo, L., Tsoi, L., Burns, S.M., Falk, E.B., Tamir, D.I., 2024. Hyperscanning shows friends explore and strangers converge in conversation. Nature Communications 15(1), 7781. \href{https://doi.org/10.1038/s41467-024-51990-7}{\mbox{https://doi.org/}\allowbreak\mbox{10.1038/}\allowbreak\mbox{s41467\nobreakdash-024\nobreakdash-51990\nobreakdash-7}}

Sreejith, R.P., Mohanraj, K., Jost, J., Saucan, E., Samal, A., 2016. Forman curvature for complex networks. Journal of Statistical Mechanics: Theory and Experiment 2016(6), 063206. \href{https://doi.org/10.1088/1742-5468/2016/06/063206}{\mbox{https://doi.org/}\allowbreak\mbox{10.1088/}\allowbreak\mbox{1742\nobreakdash-5468/}\allowbreak\mbox{2016/}\allowbreak\mbox{06/}\allowbreak\mbox{063206}}

Stivers, T., Enfield, N.J., Brown, P., Englert, C., Hayashi, M., Heinemann, T., Hoymann, G., Rossano, F., de Ruiter, J.P., Yoon, K.-E., Levinson, S.C., 2009. Universals and cultural variation in turn-taking in conversation. Proceedings of the National Academy of Sciences 106(26), 10587\nobreakdash-10592. \href{https://doi.org/10.1073/pnas.0903616106}{\mbox{https://doi.org/}\allowbreak\mbox{10.1073/}\allowbreak\mbox{pnas.0903616106}}

Templeton, E.M., Chang, L.J., Reynolds, E.A., Cone LeBeaumont, M.D., Wheatley, T., 2022. Fast response times signal social connection in conversation. Proceedings of the National Academy of Sciences 119(4), e2116915119. \href{https://doi.org/10.1073/pnas.2116915119}{\mbox{https://doi.org/}\allowbreak\mbox{10.1073/}\allowbreak\mbox{pnas.2116915119}}

Theiler, J., Eubank, S., Longtin, A., Galdrikian, B., Farmer, J.D., 1992. Testing for nonlinearity in time series: the method of surrogate data. Physica D: Nonlinear Phenomena 58(1\nobreakdash-4), 77\nobreakdash-94. \href{https://doi.org/10.1016/0167-2789(92)90102-s}{\mbox{https://doi.org/}\allowbreak\mbox{10.1016/}\allowbreak\mbox{0167\nobreakdash-2789(92)90102-s}}

Tinbergen, N., 1963. On aims and methods of ethology. Zeitschrift f\"{u}r Tierpsychologie 20(4), 410\nobreakdash-433. \href{https://doi.org/10.1111/j.1439-0310.1963.tb01161.x}{\mbox{https://doi.org/}\allowbreak\mbox{10.1111/}\allowbreak\mbox{j.1439\nobreakdash-0310.1963.tb01161.x}}

Valenzuela, L., Cavallaro, R., Mangeng, A., P\'{e}rez-Arenas, X., Carollo, A., Esposito, G., Medel, V., Soto, V., 2026. Aperiodic activity shapes inter-brain synchrony during cooperative puzzle solving: dissociable task-enhanced and partner-specific spectral signatures. NeuroImage 338, 122116. \href{https://doi.org/10.1016/j.neuroimage.2026.122116}{\mbox{https://doi.org/}\allowbreak\mbox{10.1016/}\allowbreak\mbox{j.neuroimage.2026.122116}}

Varlet, M., Richardson, M.J., 2026. An embedded and embodied neuroscience of interpersonal synchrony. Oxford Open Neuroscience 5, kvag017. \href{https://doi.org/10.1093/oons/kvag017}{\mbox{https://doi.org/}\allowbreak\mbox{10.1093/}\allowbreak\mbox{oons/}\allowbreak\mbox{kvag017}}

Varlet, M., Lenc, T., Nozaradan, S., Poeppel, D., Keller, P.E., 2026. Lateralised neural mechanisms facilitate auditory self-other distinction and coordination in human dyads. PLOS Biology 24(8), e3003935. \href{https://doi.org/10.1371/journal.pbio.3003935}{\mbox{https://doi.org/}\allowbreak\mbox{10.1371/}\allowbreak\mbox{journal.pbio.3003935}}

Veissi\`{e}re, S.P.L., Constant, A., Ramstead, M.J.D., Friston, K.J., Kirmayer, L.J., 2020. Thinking through other minds: A variational approach to cognition and culture. Behavioral and Brain Sciences 43, e90. \href{https://doi.org/10.1017/s0140525x19001213}{\mbox{https://doi.org/}\allowbreak\mbox{10.1017/}\allowbreak\mbox{s0140525x19001213}}

von Stein, A., Sarnthein, J., 2000. Different frequencies for different scales of cortical integration: from local gamma to long range alpha/theta synchronization. International Journal of Psychophysiology 38(3), 301\nobreakdash-313. \href{https://doi.org/10.1016/s0167-8760(00)00172-0}{\mbox{https://doi.org/}\allowbreak\mbox{10.1016/}\allowbreak\mbox{s0167\nobreakdash-8760(00)00172\nobreakdash-0}}

Vygotsky, L.S., 1978. Mind in Society: The Development of Higher Psychological Processes. Harvard University Press, Cambridge, MA.

Wang, X.-J., 2010. Neurophysiological and Computational Principles of Cortical Rhythms in Cognition. Physiological Reviews 90(3), 1195\nobreakdash-1268. \href{https://doi.org/10.1152/physrev.00035.2008}{\mbox{https://doi.org/}\allowbreak\mbox{10.1152/}\allowbreak\mbox{physrev.00035.2008}}

Wang, Y.-J., Wen, Y., Zheng, L., Chen, J., Lin, Z., Pan, Y., 2025. A computational and multi-brain signature for aberrant social coordination in schizophrenia. Progress in Neuro-Psychopharmacology and Biological Psychiatry 136, 111225. \href{https://doi.org/10.1016/j.pnpbp.2024.111225}{\mbox{https://doi.org/}\allowbreak\mbox{10.1016/}\allowbreak\mbox{j.pnpbp.2024.111225}}

Wass, S.V., Whitehorn, M., Marriott Haresign, I., Phillips, E., Leong, V., 2020. Interpersonal Neural Entrainment during Early Social Interaction. Trends in Cognitive Sciences 24(4), 329\nobreakdash-342. \href{https://doi.org/10.1016/j.tics.2020.01.006}{\mbox{https://doi.org/}\allowbreak\mbox{10.1016/}\allowbreak\mbox{j.tics.2020.01.006}}

Watanabe, T., Rees, G., Masuda, N., 2019. Atypical intrinsic neural timescale in autism. eLife 8, e42256. \href{https://doi.org/10.7554/elife.42256}{\mbox{https://doi.org/}\allowbreak\mbox{10.7554/}\allowbreak\mbox{elife.42256}}

Weber, M., Saucan, E., Jost, J., 2017. Characterizing complex networks with Forman-Ricci curvature and associated geometric flows. Journal of Complex Networks 5(4), 527\nobreakdash-550. \href{https://doi.org/10.1093/comnet/cnw030}{\mbox{https://doi.org/}\allowbreak\mbox{10.1093/}\allowbreak\mbox{comnet/}\allowbreak\mbox{cnw030}}

Wienhold, S., Volkmer, N., Denk, B.F., Gaertner, R.J., Klink, E.S.C., Meier, M., Gaissmaier, W., Pruessner, J.C., 2026. Different Rhythms, Different Roles: Frequency-Specific Heart Rate Variability Synchrony During Social Interaction. Psychophysiology 63(12), e70479. \href{https://doi.org/10.1111/psyp.70479}{\mbox{https://doi.org/}\allowbreak\mbox{10.1111/}\allowbreak\mbox{psyp.70479}}

Wohltjen, S., Wheatley, T., 2021. Eye contact marks the rise and fall of shared attention in conversation. Proceedings of the National Academy of Sciences 118(37), e2106645118. \href{https://doi.org/10.1073/pnas.2106645118}{\mbox{https://doi.org/}\allowbreak\mbox{10.1073/}\allowbreak\mbox{pnas.2106645118}}

Wolff, A., Dumas, G., 2026. Coupled neural timescales in social interaction. Trends in Cognitive Sciences. \href{https://doi.org/10.1016/j.tics.2026.02.010}{\mbox{https://doi.org/}\allowbreak\mbox{10.1016/}\allowbreak\mbox{j.tics.2026.02.010}}

Wolff, A., Berberian, N., Golesorkhi, M., Gomez-Pilar, J., Zilio, F., Northoff, G., 2022. Intrinsic neural timescales: temporal integration and segregation. Trends in Cognitive Sciences 26(2), 159\nobreakdash-173. \href{https://doi.org/10.1016/j.tics.2021.11.007}{\mbox{https://doi.org/}\allowbreak\mbox{10.1016/}\allowbreak\mbox{j.tics.2021.11.007}}

Yadav, Y., Elumalai, P., Williams, N., Jost, J., Samal, A., 2023. Discrete Ricci curvatures capture age-related changes in human brain functional connectivity networks. Frontiers in Aging Neuroscience 15, 1120846. \href{https://doi.org/10.3389/fnagi.2023.1120846}{\mbox{https://doi.org/}\allowbreak\mbox{10.3389/}\allowbreak\mbox{fnagi.2023.1120846}}

Yi, W., Palmer, C., 2026a. Respiratory Synchrony and Individual Differences Causally Influence Dyadic Interpersonal Coordination. Psychophysiology 63(2), e70254. \href{https://doi.org/10.1111/psyp.70254}{\mbox{https://doi.org/}\allowbreak\mbox{10.1111/}\allowbreak\mbox{psyp.70254}}

Yi, W., Palmer, C., 2026b. Respiration and individual differences shape behavioral and inter-brain synchronization. bioRxiv [preprint]. \href{https://doi.org/10.64898/2026.09.28.755199}{\mbox{https://doi.org/}\allowbreak\mbox{10.64898/}\allowbreak\mbox{2026.09.28.755199}}

Yun, K., Watanabe, K., Shimojo, S., 2012. Interpersonal body and neural synchronization as a marker of implicit social interaction. Scientific Reports 2(1), 959. \href{https://doi.org/10.1038/srep00959}{\mbox{https://doi.org/}\allowbreak\mbox{10.1038/}\allowbreak\mbox{srep00959}}

Zada, Z., Goldstein, A., Michelmann, S., Simony, E., Price, A., Hasenfratz, L., Barham, E., Zadbood, A., Doyle, W., Friedman, D., Dugan, P., Melloni, L., Devore, S., Flinker, A., Devinsky, O., Nastase, S.A., Hasson, U., 2024. A shared model-based linguistic space for transmitting our thoughts from brain to brain in natural conversations. Neuron 112(18), 3211\nobreakdash-3222.e5. \href{https://doi.org/10.1016/j.neuron.2024.06.025}{\mbox{https://doi.org/}\allowbreak\mbox{10.1016/}\allowbreak\mbox{j.neuron.2024.06.025}}

Zalesky, A., Breakspear, M., 2015. Towards a statistical test for functional connectivity dynamics. NeuroImage 114, 466\nobreakdash-470. \href{https://doi.org/10.1016/j.neuroimage.2015.03.047}{\mbox{https://doi.org/}\allowbreak\mbox{10.1016/}\allowbreak\mbox{j.neuroimage.2015.03.047}}

Zalesky, A., Fornito, A., Bullmore, E., 2012. On the use of correlation as a measure of network connectivity. NeuroImage 60(4), 2096\nobreakdash-2106. \href{https://doi.org/10.1016/j.neuroimage.2012.02.001}{\mbox{https://doi.org/}\allowbreak\mbox{10.1016/}\allowbreak\mbox{j.neuroimage.2012.02.001}}

Zamm, A., Debener, S., Bauer, A.-K.R., Bleichner, M.G., Demos, A.P., Palmer, C., 2018. Amplitude envelope correlations measure synchronous cortical oscillations in performing musicians. Annals of the New York Academy of Sciences 1423(1), 251\nobreakdash-263. \href{https://doi.org/10.1111/nyas.13738}{\mbox{https://doi.org/}\allowbreak\mbox{10.1111/}\allowbreak\mbox{nyas.13738}}

Zelano, C., Jiang, H., Zhou, G., Arora, N., Schuele, S., Rosenow, J., Gottfried, J.A., 2016. Nasal Respiration Entrains Human Limbic Oscillations and Modulates Cognitive Function. The Journal of Neuroscience 36(49), 12448\nobreakdash-12467. \href{https://doi.org/10.1523/jneurosci.2586-16.2016}{\mbox{https://doi.org/}\allowbreak\mbox{10.1523/}\allowbreak\mbox{jneurosci.2586\nobreakdash-16.2016}}
\end{abrreferences}

\clearpage
\abrsupptitle{Supplementary Material}

Supplementary Material for \textquotedbl{}Across-Brain Rhythms\textquotedbl{} (Hinrichs et al.). Appendix~A.1 describes how the bibliometric map of Fig.~1 was built and what it shows, and Appendix~A.2 gives the formulas for discrete (graph) Ricci curvature behind Box~3. Supplementary Tables~S1 and S2 and the legend of Supplementary Fig.~S1 follow. Supplementary Table~S2 gives design details for the studies of interacting people cited in the main text and for the sources of Table~1. It lists studies in which partners could respond to each other and at least two people were recorded together; behaviour-only, viewing and non-neural studies appear where the main text uses them, and within-brain, review and theoretical sources of Table~1 are not listed. We checked designs in the abstract or full text, so the table is not a systematic review; preprints are marked as such.

\abrsec{Appendix A. Bibliometric map and curvature formulas}

\abrsubsec{A.1 Bibliometric map}

\textbf{Corpus construction.} Citation flow between rhythmic cognition (Cluster A) and hyperscanning, the study of coupling between interacting brains (Cluster B), was analysed under a written protocol (version 0.3), amended as version 0.4 on 15 June 2026; the version 0.4 corpus is the one reported. Records were drawn from OpenAlex, restricted to 2010\nobreakdash-2025, type article or review, and English, and were extracted on 15 May (Cluster A) and 4 June 2026 (Cluster B). The Cluster A query combined four specific phrases (rhythmic cognition; neural entrainment; phase-amplitude coupling; communication through coherence) with two broad terms (brain rhythms; cortical oscillations) requiring co-occurrence with a cognition-domain term. The Cluster B query used twelve hyperscanning terms in 26 spelling variants, among them brain-to-brain coupling, hyper-brain, dual-EEG, neural synchronisation, neural coupling and inter-brain synchrony. Corpora were merged on normalised DOI, with first author, year and title as fallback. Papers satisfying both inclusion rules formed the boundary set.

\textbf{Post-extraction filtering.} OpenAlex\textquotesingle{}s title-and-abstract search also matches its derived concept index. To recover literal title-and-abstract scope, a text filter retained a record only when one of its cluster\textquotesingle{}s terms appeared in the title or abstract. Records without an OpenAlex abstract were excluded (1,469 of 6,337 deduplicated records, 23.2\%); these cannot be confirmed by literal match and are absent from the corpus, a stated limitation. Every Cluster B paper, and every Cluster A paper matching through phase-amplitude coupling alone, also had to name a neural-recording modality (EEG, MEG, f\abrfN NIRS, fMRI, ECoG or iEEG). These steps yielded a corpus of 2,199 papers: 1,208 in Cluster A, 963 in Cluster B and 28 in the boundary set (2,069 articles and 130 reviews). The pipeline matched modality terms as substrings, so 41 Cluster B papers (4.3\%) name no modality as a whole word; the citation results hold without them (Supplementary Table~S1). All other counts use whole-word matching.

\textbf{Analyses.} All analyses ran offline on the archived records, with term lists fixed before any count. Growth was estimated by a least-squares fit of log yearly counts, 2010\nobreakdash-2024; doubling time is ln 2 divided by the slope. In-corpus citations were counted from OpenAlex reference lists, raw and per 1,000 eligible pairs, an eligible pair being a citing paper in one cluster and a cited paper in the other published in the same year or earlier; within a cluster, a paper is not paired with itself. Citations to later-published papers and self-citations are left out of every rate. Sensitivity checks repeated the citation counts without the 41 papers above, without the 305 Cluster B papers matched only by \textquotedbl{}neural synchronisation\textquotedbl{} or \textquotedbl{}neural coupling\textquotedbl{}, and with the excluded records that qualify on title alone. Vocabulary was counted in titles and abstracts for social, modality and cognitive terms, for tests that bear on rhythmicity (aperiodic or 1/f correction; surrogates or pseudo-pairs; lagged coherence; bursts) and, in Cluster B, for the labels given to the coupling itself. Each cluster\textquotesingle{}s own query terms were left out, since they are absent from the other cluster by construction; abstract counts are lower bounds on use in full texts. Institutional credit was assigned by fractional counting, each paper giving 1/N to each of its N institutions in OpenAlex (Gauffriau et al., 2008), whose disambiguation is imperfect.

\textbf{Precision and a stricter query.} Of 100 Cluster B papers drawn at random (seed 20261126) and rated by one author (N.H.) from title and abstract, 72 studied two or more people\textquotesingle{}s brain activity in relation to each other (72\%, Wilson 95\% CI 63\nobreakdash-80\%), against 4 of the 27 papers matched only by \textquotedbl{}neural synchronisation\textquotedbl{} or \textquotedbl{}neural coupling\textquotedbl{} (15\%, 6\nobreakdash-32\%) and 68 of the remaining 73 (93\%, 85\nobreakdash-97\%). Without these two generic terms the corpus holds 1,226 Cluster A, 658 Cluster B and 10 boundary papers. Both fields still grow (13.3\% and 26.9\% a year, 2010\nobreakdash-2024), cross-cluster citation rates stay at a tenth or less of within-cluster rates (0.17 and 0.13 against 2.4 and 17.6 per 1,000 eligible pairs, articles), social terms stay almost confined to Cluster B and the two top-ten lists of outside works still share no entry. The conclusions of Section~1 and the Fig.~1 legend therefore hold, and the per-pair citation ratio rises from 1.07 to 1.25. Two descriptive results change: Cluster B no longer outnumbers Cluster A in any year, and the most balanced of the nine institutions with credit of at least 10 become University College London (A 9.87, B 8.54) and Yale University (A 3.33, B 8.03), while the Max Planck Institute for Human Cognitive and Brain Sciences falls below that threshold.

\textbf{Growth.} Annual sizes were comparable through most of the window, with Cluster B exceeding Cluster A in 2010 and in every year from 2023 under the main query (Supplementary Table~S1), though in no year under the stricter query. From 2024 to 2025 the corpus grew by 54.9\% while the deduplicated records grew by 24.2\%, with abstract coverage unchanged; more 2025 records passed the text filter (50.9\% against 40.8\%), possibly an indexing effect, so growth is fitted to 2010\nobreakdash-2024.

\textbf{Citation flow.} Within-cluster citation exceeded cross-cluster citation in every matrix, by a factor of 10 to 40 per eligible pair for citing articles (10.4 in Cluster A, 39.1 in Cluster B), while the two directions between clusters were about equally frequent per opportunity. The B-to-A direction was hand-verified on a representative Cluster B paper against its published reference list.

\textbf{Vocabulary and coupling labels.} Per 10,000 words of title and abstract, social interaction occurs 18.12 times in Cluster B and 1.19 times in Cluster A, and f\abrfN NIRS 37.59 and 0.42 times, whereas memory occurs 4.88 and 32.37 times, partly because Cluster A papers entering through a broad term must name a cognitive term (Fig.~1c). Of the Cluster B papers, 235 (24.4\%) use no coupling label, having entered through \textquotedbl{}hyperscanning\textquotedbl{} or \textquotedbl{}dual-EEG\textquotedbl{}, and the number of labels in use rose from 5 in 2010 to 17 in 2024 (Fig.~1d). Spelling variants of a coupling label are pooled.

\textbf{Foundational citation.} Cluster A\textquotesingle{}s most-cited outside works are analysis toolboxes and statistics, cross-frequency-coupling methods and accounts of oscillations in cognition; Cluster B\textquotesingle{}s are f\abrfN NIRS hyperscanning and wavelet coherence, early hyperscanning work and the founding second-person and two-brain accounts. The two top-ten lists share no entries, so the foundational ancestries are largely disjoint at their most-cited works (Supplementary Table~S1).

\textbf{Institutions.} The fifteen largest Cluster A contributors sit in the United States (four), the United Kingdom, France, the Netherlands and Canada (two each) and Japan, China and Germany (one each); the fifteen largest Cluster B contributors sit in China (six), Italy and the United States (three each) and the United Kingdom, Israel and Singapore (one each). Supplementary Fig.~S1 shows the institutions that contribute to both clusters. Boundary papers add no credit to that figure. Its numbered points are the 14 institutions with total credit of at least 10, given here with their Cluster A and Cluster B credit: 1, East China Normal University (1.25, 30.16); 2, Universit\`{a} Cattolica del Sacro Cuore (3.14, 22.51); 3, University College London (9.87, 10.34); 4, Beijing Normal University (3.10, 12.33); 5, University of Cambridge (11.10, 3.02); 6, Yale University (3.33, 10.64); 7, Centre National de la Recherche Scientifique (9.40, 3.29); 8, University of Milan (2.83, 9.20); 9, University of North Carolina at Chapel Hill (9.90, 1.11); 10, University of Toronto (7.92, 3.00); 11, Zhejiang University (2.84, 8.07); 12, Max Planck Institute for Human Cognitive and Brain Sciences (4.95, 5.50); 13, Chinese Institute for Brain Research (1.27, 9.21); and 14, Stanford University (3.29, 6.82).

\abrsubsec{A.2 Discrete (graph) Ricci curvature}

\textbf{Inter-brain graphs.} Let $G_{t}$~=~(V, E, $W_{t}$) denote a dyad\textquotesingle{}s inter-brain graph in window t, where V holds both partners\textquotesingle{} neural sources or sensors, E is a fixed edge mask linking task-relevant or homologous regions, and $W_{t}$ assigns each edge a coupling estimate such as the phase-locking value (PLV). Edges between partners carry inter-brain coupling, edges within a partner within-brain coupling, and bodily signals can be added as nodes. Windows span at least five cycles of the slowest rhythm in the level (Box~2, C7). Curvature is positive for an edge embedded in a cluster-like neighbourhood and negative for a bridge linking otherwise segregated subnetworks (Forman, 2003; Weber et al., 2017). We recommend binary graphs thinned to an edge density fixed in advance, on which degree-preserving rewiring is well defined.

\textbf{Forman curvature.} For an unweighted, undirected graph, the Forman curvature (Forman, 2003) of an edge e between nodes u and v is
\[
F(e)=4-\deg (u)-\deg (v),
\]
which correlates negatively with degree and centrality across many networks (Sreejith et al., 2016). The augmented form adds the number t(e) of triangles that contain e (Samal et al., 2018),
\[
AF(e)=4-\deg (u)-\deg (v)+3t(e),
\]
so that edges inside dense communities score positive or less negative and bridges between otherwise separate parts score strongly negative. In the complete graph on four nodes, for example, every edge has F(e)~=~-2 and AF(e)~=~4. With node weights $w_{u}$ and edge weights $w_{e}$, the weighted form, which needs no thinning, is
\[
F(e)=w_{e}\left( \frac{w_{u}}{w_{e}}+\frac{w_{v}}{w_{e}}-\sum_{e_{u}\sim e} \frac{w_{u}}{\sqrt{w_{e}w_{e_{u}}}}-\sum_{e_{v}\sim e} \frac{w_{v}}{\sqrt{w_{e}w_{e_{v}}}}\right) ,
\]
where e\textsubscript{u} \textasciitilde{} e and e\textsubscript{v} \textasciitilde{} e run over the other edges at u and at v (Sreejith et al., 2016; Weber et al., 2017). The published curvature entropy (Hinrichs et al., 2026b, Eq. 1) uses this weighted form, which has no triangle term. Our primary measure is unweighted augmented Forman curvature (AFRC), because its triangle term separates community edges from bridges and degree-preserving rewiring is defined on binary graphs. In the schematic of Fig.~2b, each partner\textquotesingle{}s sites form two groups of three joined by one edge, and both graphs have the same degree distribution, four nodes each with two, three and four links, so their mean curvature differs only through the triangles that the between-brain edges close. Curvature values in the bridge-carried graph (Fig.~2b, right) are spread more evenly across the values that occur, so its curvature entropy is higher, although mean coupling is the same in both graphs.

\textbf{Ollivier curvature.} Ollivier curvature (Ollivier, 2009) compares the neighbourhoods of an edge\textquotesingle{}s end nodes by optimal transport. The measure $m_{u}$ puts mass $\alpha$ on u and (1~- $\alpha$)/deg(u) on each neighbour, $\alpha$ in [0, 1] being the laziness parameter. For an edge between u and v,
\[
\kappa (u,v)=1-\frac{W_{1}(m_{u},m_{v})}{d(u,v)},
\]
where d is the shortest-path distance and $W_{1}$ the transport distance, the least cost of moving $m_{u}$ onto $m_{v}$, computed exactly by a small linear programme. Overlapping neighbourhoods give positive $\kappa$; in the complete graph on four nodes with $\alpha$~=~0, every edge has $\kappa =2/3$. We propose $\alpha$~=~0.5, fixed before analysis. Forman and Ollivier curvature correlate highly in many networks, more so for the augmented form (Samal et al., 2018), yet they are not equivalent in general (Chatterjee et al., 2021), so Ollivier curvature (ORC), which depends less directly on degree, is reported as a check on every AFRC result.

\textbf{Curvature entropy and the share of negative edges.} The curvature entropy of $G_{t}$ (Hinrichs et al., 2026b) is
\[
H_{R}(G_{t})=-\int f_{R}^{(t)}(x)\log f_{R}^{(t)}(x)\,dx,
\]
where $f_{R}^{(t)}$ is the empirical density of curvature values over the edges of $G_{t}$ and log is the natural logarithm. $H_{R}$ is high when clustered and bridging edges coexist. It is estimated from a histogram whose bin edges are fixed in advance and shared across conditions and surrogate draws; with $p_{k}$ the share of edges in bin k,
\[
H_{R}=-\sum_{k} p_{k}\log p_{k}.
\]

For bin width $\Delta$ this differs from the histogram estimate of the integral by the constant log $\Delta$. AFRC is binned at unit width on the integers and ORC in 20 equal bins on [-1, 1], with outlying values in the end bins. The mean curvature and the share of negatively curved edges are reported beside $H_{R}$, because more bridging edges raise $H_{R}$ only while community edges remain the majority.

\abrsec{Supplementary Table S1}

\begin{abrtable}{\footnotesize}{2}
\begin{longtable}{@{}>{\abrcell}p{0.522\abrtabw}>{\abrcell}p{0.478\abrtabw}@{}}
\abrtablecaption{2}{\textbf{Supplementary Table~S1. Bibliometric figures for the two-cluster corpus.} Cluster A, rhythmic cognition; Cluster B, hyperscanning; boundary set, papers satisfying both inclusion rules. B to A : A to B, citations in each direction inside the corpus; an eligible pair is a citing paper and a cited paper published in the same year or earlier. CI, confidence interval. Institutional credit is fractional. Methods are in Appendix~A.1.}\\\addlinespace[5pt]
\toprule
\textbf{Quantity} & \textbf{Value} \\
\midrule
\endfirsthead
\toprule
\textbf{Quantity} & \textbf{Value} \\
\midrule
\endhead
\endfoot
\bottomrule
\endlastfoot
\abrgroupsep
\abrgroup{2}{\textbf{Corpus}} \\*
Total papers; Cluster A only / Cluster B only / boundary set & 2,199; 1,208 / 963 / 28 \\
\abrrowsep
Articles / reviews & 2,069 / 130 \\
\abrrowsep
Records excluded for lacking an abstract & 1,469 of 6,337 deduplicated records (23.2\%) \\
\abrrowsep
Excluded records that qualify on title alone & 184 of 1,469 (92 A only, 92 B only, 0 boundary) \\
\abrgroupsep
\abrgroup{2}{\textbf{Growth}} \\*
Papers in 2010 and 2025, Cluster A / Cluster B & 14, 174 / 17, 197 \\
\abrrowsepkeep
Annual growth, log-linear fit 2010\nobreakdash-2024, Cluster A & 13.2\% (95\% CI 9.7\nobreakdash-16.8); doubling time 5.6 years \\
\abrrowsep
Annual growth, log-linear fit 2010\nobreakdash-2024, Cluster B & 18.1\% (95\% CI 15.6\nobreakdash-20.7); doubling time 4.2 years \\
\abrrowsep
Annual growth, log-linear fit 2010\nobreakdash-2024, whole corpus & 15.1\% (95\% CI 13.3\nobreakdash-16.9); doubling time 4.9 years \\
\abrrowsep
Annual growth, fit 2010\nobreakdash-2025, A / B / whole corpus & 13.4\% / 18.8\% / 15.6\% \\
\abrrowsep
Mean papers per year, 2010\nobreakdash-2012 vs 2022\nobreakdash-2024, A / B & 27.3 vs 116.7 / 14.3 vs 109.7 \\
\abrrowsep
Corpus size 2024 to 2025 & 244 to 378 (+54.9\%) \\
\abrrowsep
Boundary papers from 2019 on & 23 of 28 (82\%) \\
\abrgroupsep
\abrgroup{2}{\textbf{Citation flow (in corpus)}} \\*
B to A : A to B, citing articles / all citing papers / citing reviews & 168 : 116~=~1.45 : 1 / 176 : 133~=~1.32 : 1 / 8 : 17~=~0.47 : 1 (small n) \\
\abrrowsep
Within A / within B, citing articles, all citations (without self-citations and citations to later-published papers, as in the rates) & 1,770 / 4,673 (1,741 / 4,649) \\
\abrrowsep
Rate per 1,000 eligible pairs, B to A / A to B, citing articles & 0.246 / 0.229 (ratio 1.07) \\
\abrrowsep
Rate per 1,000 eligible pairs, B to A / A to B, all citing papers & 0.243 / 0.245 (ratio 0.99) \\
\abrrowsep
Rate per 1,000 eligible pairs, within A / within B, citing articles & 2.38 / 9.62 \\
\abrrowsep
Sensitivity: title-qualifying excluded records added & 238 : 128~=~1.86 : 1 raw; rate ratio 1.35 \\
\abrrowsep
Sensitivity: without the 41 Cluster B papers naming no recording modality as a word & 161 : 113~=~1.42 : 1 raw; rate ratio 1.05 \\
\abrrowsep
Sensitivity: without the 305 Cluster B papers matched only by \textquotedbl{}neural synchronisation\textquotedbl{} or \textquotedbl{}neural coupling\textquotedbl{}, boundary set unchanged & 85 : 41~=~2.07 : 1 raw; rate ratio 1.31 \\
\abrrowsep
Sensitivity: query without these two terms (1,894 papers: 1,226 A only, 658 B only, 10 boundary) & 85 : 43~=~1.98 : 1 raw; rate ratio 1.25; conclusions hold, but Cluster B outnumbers Cluster A in no year and the most balanced institutions change (Appendix~A.1) \\
\abrgroupsep
\abrgroup{2}{\textbf{Foundational citation (outside the corpus)}} \\*
Distinct cited works; entries shared by the two top-ten lists & 63,247; 0 \\
\abrrowsep
Lachaux et al., 1999 (phase synchrony) & cited by 62 A and 75 B papers \\
\abrrowsep
Ten works most cited by Cluster B (citing papers) & Cui et al., 2012 (236); Montague et al., 2002 (188); Jiang et al., 2012 (144); Grinsted et al., 2004 (140); Babiloni \& Astolfi, 2014 (136); Hasson et al., 2012 (133); Reindl et al., 2018 (124); Redcay \& Schilbach, 2019 (110); Lindenberger et al., 2009 (108); Schilbach et al., 2013 (104) \\
\abrrowsep
Ten works most cited by Cluster A (citing papers) & Delorme \& Makeig, 2004 (196); Canolty et al., 2006 (187); Canolty \& Knight, 2010 (185); Tort et al., 2010 (161); Oostenveld et al., 2011 (144); Fries, 2005 (128); Buzs\'{a}ki \& Draguhn, 2004 (128); Lakatos et al., 2008 (104); Maris \& Oostenveld, 2007 (98); Schroeder \& Lakatos, 2009 (98) \\
\abrgroupsep
\abrgroup{2}{\textbf{Vocabulary}} \\*
Coupling labels in use in Cluster B & 18, of which 8 are not query terms \\
\abrrowsepkeep
Cluster B papers using two or more coupling labels & 193 of 963 (20.0\%) \\
\abrrowsep
Papers naming an aperiodic or 1/f test, A / B & 14 (1.2\%) / 2 (0.2\%) \\
\abrrowsep
Papers naming surrogates, shuffling or pseudo-pairs, A / B & 13 (1.1\%) / 14 (1.5\%) \\
\abrgroupsep
\abrgroup{2}{\textbf{Institutions}} \\*
Distinct institutions; only A / only B / both / only boundary papers & 2,098; 899 (43\%) / 660 (31\%) / 521 (25\%) / 18 \\
\abrrowsep
Papers without institution records (excluded) & 198 (133 A, 65 B; 9.0\%) \\
\abrrowsep
Largest overall and largest Cluster B contributor & East China Normal University (A 1.25, B 30.16) \\
\abrrowsep
Largest Cluster A contributor & University of Cambridge (A 11.10, B 3.02) \\
\abrrowsep
Most balanced of the 14 institutions with credit of at least 10 & University College London (A 9.87, B 10.34); Max Planck Institute for Human Cognitive and Brain Sciences (A 4.95, B 5.50); under the stricter query, University College London and Yale University (Appendix~A.1) \\
\end{longtable}
\end{abrtable}

\abrsec{Supplementary Table S2}

\begin{abrtable}{\scriptsize}{10}
\begin{longtable}{@{}>{\abrcell}p{0.124\abrtabw}>{\abrcell}p{0.198\abrtabw}>{\abrcell}p{0.184\abrtabw}>{\abrcell}p{0.141\abrtabw}>{\abrcell}p{0.233\abrtabw}>{\abrcell}p{0.120\abrtabw}@{}}
\abrtablecaption{6}{\textbf{Supplementary Table~S2. Studies of coupling between interacting people cited in the main text.} Patterns (Section~3.2): (a) coupling at one level only; (b) brain and behaviour in opposite directions; (c) symmetric at one level, asymmetric at another; (d) confined to one range of periods or one moment. Divergence (Box~1): (ii) less similarity; (iii) asymmetric roles. T, trajectory within one interaction; C, contrast; EEG, electroencephalography; MEG, magnetoencephalography; f\abrfN NIRS, functional near-infrared spectroscopy; fMRI, functional magnetic resonance imaging; ECoG, electrocorticography; ECG, electrocardiography; HRV, heart rate variability; tACS, transcranial alternating current stimulation; n.r., not reported.}\\\addlinespace[5pt]
\toprule
\textbf{Study} & \textbf{Setting and task} & \textbf{Modality; N; notes} & \textbf{Measure} & \textbf{Finding; pattern} & \textbf{Controls} \\
\midrule
\endfirsthead
\toprule
\textbf{Study} & \textbf{Setting and task} & \textbf{Modality; N; notes} & \textbf{Measure} & \textbf{Finding; pattern} & \textbf{Controls} \\
\midrule
\endhead
\endfoot
\bottomrule
\endlastfoot
\abrgroupsep
\abrgroup{6}{\textbf{Conversation, dialogue and teaching}} \\*
Speer et al., 2024 & Friends and strangers, semi-structured conversation & fMRI; 60 dyads & Neural pattern similarity over minutes & Friends diverge (ii), strangers converge; T,~C & n.r. \\
\abrrowsep
Zada et al., 2024 & Face-to-face conversation & ECoG; 5 patient pairs & Language-model embeddings, word by word & Content emerges in the speaker before articulation, in the listener after;~T & Syntactic and articulatory models \\
\abrrowsep
Templeton et al., 2022 & Friends and strangers rate connection & Behaviour; 66 strangers, 22 friends & Response times under 250~ms & Faster responses predict felt connection; T,~C & n.r. \\
\abrrowsep
Rochet-Capellan \& Fuchs, 2014 & Conversations between women & Respiratory kinematics; 11 women & Breathing around turns & Coordinated only in short windows around turns (d);~T & n.r. \\
\abrrowsep
McFarland, 2001 & Dialogue & Respiratory kinematics; 10 dyads & Breathing around turn changes & Listeners shift to speech-like breathing before turns;~T & n.r. \\
\abrrowsep
Kinreich et al., 2017 & Couples and strangers, free interaction & Dual EEG; 104 adults; gamma prone to muscle artefact & Gamma, temporo-parietal & Couples only, tied to gaze and positive affect;~C & Strangers \\
\abrrowsep
P\'{e}rez et al., 2017 & Narratives, speaker and listener & Dual EEG; 15 dyads & Delta to beta; envelope tracking & Partly explained by speech tracking; alpha tracking in speakers only (iii);~C & Surrogates; speech tracking \\
\abrrowsep
P\'{e}rez et al., 2019 & Turn-taking without sight, native or foreign language & Dual EEG; n.r. & Alpha phase synchronisation & Alpha coupling rose in both languages;~C & n.r. \\
\abrrowsep
Kawasaki et al., 2013 & Alternating speech with a human or a machine & Dual EEG; 20 pairs & Amplitude, 6\nobreakdash-12~Hz & Speech rhythm and coupling higher with a human;~C & Machine partner \\
\abrrowsep
Jiang et al., 2012 & Face-to-face or back-to-back dialogue, monologue & f\abrfN NIRS; 10 pairs & Left inferior frontal & Coupling in face-to-face dialogue only;~C & Back-to-back; monologue \\
\abrrowsep
Hirsch et al., 2017 & Live eye contact or a picture & f\abrfN NIRS; 19 pairs & Wavelet coherence, about 10\nobreakdash-24~s & Higher for live eye contact;~C & Picture \\
\abrrowsep
Nozawa et al., 2016 & Communication in groups of four & f\abrfN NIRS; 12 groups & Frontopolar & Communication raised synchronisation;~C & Skin blood flow removed \\
\abrrowsep
Davidesco et al., 2023 & Classroom lessons & EEG; 9 groups of 4 students and a teacher & Alpha, lag about 300~ms & Lagged student-teacher coupling predicted learning (iii);~C & n.r. \\
\abrgroupsep
\abrgroup{6}{\textbf{Music}} \\*
Lindenberger et al., 2009 & Guitar duets, tempo setting and onset & Dual EEG; 8 pairs & Phase synchronisation, 3\nobreakdash-7~Hz & Within- and between-brain synchronisation rose at onset;~T & n.r. \\
\abrrowsep
S\"{a}nger et al., 2012 & Guitar duets & Dual EEG; 12 duets & Delta, theta; graph measures & Modulated by leader or follower role (iii);~C & n.r. \\
\abrrowsep
M\"{u}ller \& Lindenberger, 2023 & Guitar quartet concert & EEG; 8 people & Hyperbrain graph topology & Between-brain strength lower in music than in applause;~C & n.r. \\
\abrrowsep
M\"{u}ller \& Lindenberger, 2011 & Choir singing & Respiration, HRV; 11 singers, conductor & Phase synchronisation & Higher in unison; conductor leads singers (iii);~C & Rest \\
\abrrowsep
Gugnowska et al., 2022 & Piano duos, pause before a tempo change & Dual EEG; 14 duos & Right posterior gamma amplitude & Higher with similar planned tempi; predicted matching;~C & Surrogate pairs \\
\abrrowsep
Yi \& Palmer, 2026a & Duets with cued respiratory or auditory-motor perturbation & Respiration, cardiac, tone onsets; 31 dyads; causal & Breathing, heart rate, timing & Respiratory perturbation impaired breathing and timing synchrony;~C & Perturbation conditions \\
\abrrowsep
Yi \& Palmer, 2026b & Duets, natural or instructed in-phase or anti-phase breathing & Dual EEG, respiration; 88 people; preprint & Alpha phase locking; tone timing & Instructed breathing raised locking and closeness, lowered timing synchrony (b);~C & Natural breathing; pseudo-dyads \\
\abrgroupsep
\abrgroup{6}{\textbf{Couples and closeness}} \\*
Long et al., 2022 & Couples and friends, conflict or support & f\abrfN NIRS, skin conductance; n.r. & Sensorimotor; skin-conductance synchrony & Couples only: more coupling in conflict;~C & Friends \\
\abrrowsep
Schneider et al., 2026 & Couples, positive and negative interactions & Dual EEG; 42 dyads & Beta, alpha; circular correlation & Beta higher in positive interactions;~C & Counting task \\
\abrrowsep
Djalovski et al., 2021 & Couples, friends and strangers & Dual EEG; 79 pairs & Beta, gamma, sensorimotor & Couples highest in neural and behavioural synchrony;~C & Strangers \\
\abrrowsep
Fornari et al., 2026 & Strangers: no interaction, small talk or closeness-building & Mobile EEG; 123 pairs & Delta, 1\nobreakdash-4~Hz; motor synchrony & Interaction raised delta beyond motor synchrony; closeness had no effect;~C & Randomised conditions \\
\abrgroupsep
\abrgroup{6}{\textbf{Joint action and decision}} \\*
Dumas et al., 2010 & Spontaneous imitation of hand movements & Dual EEG; 9 dyads & Alpha-mu; higher bands & Alpha-mu symmetric, higher bands asymmetric (c; iii);~C & Behaviour-shuffled surrogates \\
\abrrowsep
Konvalinka et al., 2014 & Tapping with a partner or a computer & Dual EEG; 9 pairs; within-brain power & Frontal alpha suppression & Stronger in the leader in 8 of 9 pairs (iii);~C & Computer metronome \\
\abrrowsep
Novembre et al., 2017 & Tapping during dual tACS over motor cortex & Dual tACS; 30 pairs; causal & 20~Hz in-phase, anti-phase, sham & In-phase 20~Hz improved movement synchrony;~C & Pseudo-pairs; sham \\
\abrrowsep
Yun et al., 2012 & Fingertip movement before and after interaction & EEG; 20 men in pairs & Theta, beta & Movement and inter-brain synchrony rose;~T & Phase-randomised surrogates \\
\abrrowsep
Valenzuela et al., 2026 & Friends: cooperative Jenga, co-watching, rest & Dual mobile EEG; 10 dyads & Theta, alpha; aperiodic parameters & Theta rose but not above surrogates; alpha exceeded surrogates;~C & Dyad-shuffled surrogates \\
\abrrowsep
Koul et al., 2023 & Mutual gaze without speech & EEG; n.r. & Synchrony; Granger causality & Synchrony only with sight; behaviour preceded it;~T & No sight \\
\abrrowsep
Li et al., 2026a & Social decision-making & Source EEG; 72 dyads & Recurring inter-brain states & States unfold within trials and differ by condition;~T & n.r. \\
\abrrowsep
Li et al., 2026b & Dyadic social interaction & Source EEG; 74 dyads & Eight inter-brain subnetworks & Synchrony with spatial similarity predicted behaviour;~C & n.r. \\
\abrrowsep
Cui et al., 2012 & Cooperation or competition in a game & f\abrfN NIRS; 11 pairs & Wavelet coherence, 3.2\nobreakdash-12.8~s & Rose in cooperation and tracked performance;~C & Competition \\
\abrgroupsep
\abrgroup{6}{\textbf{Development}} \\*
Reindl et al., 2022 & Mother-child and stranger-child tasks & f\abrfN NIRS, ECG; 34 dyads of each kind & Haemodynamic; cardiac & Only neural synchrony higher with mothers (a);~C & Stranger-child dyads; shuffled pairs \\
\abrrowsep
Nguyen et al., 2021 & Mothers and infants aged 4\nobreakdash-6 months, close or apart & f\abrfN NIRS, respiratory sinus arrhythmia; 69 dyads & Haemodynamic; autonomic & Proximity and touch moved neural synchrony only (a);~C & Distal condition; random pairs \\
\abrrowsep
Feldman et al., 2011 & Mothers and 3-month-olds, face-to-face play & Cardiac; n.r. & Heart rhythm, lags under 1~s & Concordance higher in affect and vocal synchrony;~T & Bootstrapping \\
\abrrowsep
Leong et al., 2017 & Infant and adult, direct or indirect gaze & Dual EEG; 17 and 19 infants & Infant theta, alpha; directed coherence & Direct gaze raised coupling in both directions;~C & Indirect gaze \\
\abrrowsep
Levy et al., 2017 & Mothers and 9-year-olds viewing their own interactions & MEG; 25 pairs & Gamma, superior temporal sulcus & Coupled only in episodes of behavioural synchrony;~C & Unfamiliar dyads \\
\abrgroupsep
\abrgroup{6}{\textbf{Bodily coupling within and between people}} \\*
Wienhold et al., 2026 & First encounter to separation & ECG; 50 dyads & HRV synchrony, 2\nobreakdash-24~s bands & Fast bands peaked at encounter, slower bands rose later (d);~T & Separation phase \\
\abrrowsep
Konvalinka et al., 2026 & Mutual or one-way breathing synchronisation & Respiration, ECG; 12 pairs (26 recorded) & Breathing and heart phase & Partners\textquotesingle{} hearts came into phase as each heart drifted from its own breathing;~C & Rest; one-way \\
\abrrowsep
Erez et al., 2026 & Team interaction in triads & Heart rate, respiration, electrodermal; 55 triads; preprint & Recurrence quantification & Within- and between-person synchrony rose together;~C & n.r. \\
\abrrowsep
Galbusera et al., 2019 & Body-Conversation Task & Motion imaging; 66 adults; behaviour only & Movement synchrony & Between-person synchrony raised positive affect, weakened its self-regulation;~C & Within-person synchrony \\
\abrrowsep
Konvalinka et al., 2011 & Fire-walking ritual & Heart rate; 38 participants & Cross-recurrence & Shared arousal of walkers and related spectators (a);~C & Unrelated spectators \\
\abrrowsep
Stivers et al., 2009 & Conversation in ten languages & Video corpora; 101 conversations; behaviour only & Gaps between turns & Short gaps in every language;~C & n.r. \\
\abrgroupsep
\abrgroup{6}{\textbf{Clinical}} \\*
Moreau et al., 2024 & Imitation in mixed (autistic and non-autistic) and control dyads & Dual EEG, kinematics; 9 and 9 dyads; details from Moreau et al., 2023, preprint & Low and high alpha, beta & Movement synchrony comparable; low-alpha coupling lower in mixed dyads (a);~C & Control dyads \\
\end{longtable}
\end{abrtable}

\abrsec{Supplementary Fig. S1}

\begin{abrfigurehere}
\centering
\includegraphics[width=0.54\linewidth]{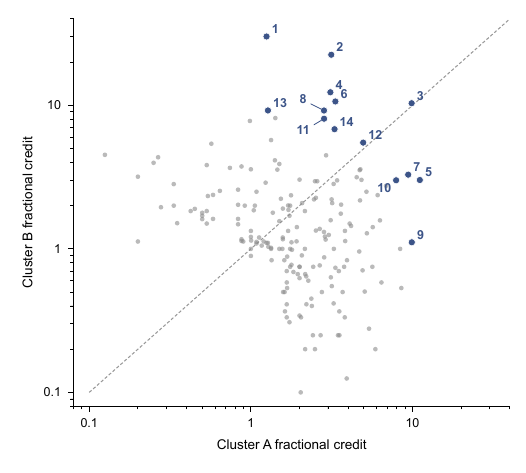}
\captionof*{figure}{\textbf{Supplementary Fig.~S1. Institutions contributing to both literatures.} Each point is an institution with fractional credit in both Cluster A (rhythmic cognition) and Cluster B (hyperscanning) and total credit of at least 2 (n~=~188 of 521 cross-field institutions). Blue numbered points are the 14 institutions with total credit of at least 10, named in Appendix~A.1; grey points are the others. Logarithmic axes; the dashed line marks equal credit.}
\end{abrfigurehere}

\abrsec{Supplementary references}

\begin{abrreferences}
Babiloni, F., Astolfi, L., 2014. Social neuroscience and hyperscanning techniques: Past, present and future. Neuroscience \& Biobehavioral Reviews 44, 76\nobreakdash-93. \href{https://doi.org/10.1016/j.neubiorev.2012.07.006}{\mbox{https://doi.org/}\allowbreak\mbox{10.1016/}\allowbreak\mbox{j.neubiorev.2012.07.006}}

Buzs\'{a}ki, G., Draguhn, A., 2004. Neuronal Oscillations in Cortical Networks. Science 304(5679), 1926\nobreakdash-1929. \href{https://doi.org/10.1126/science.1099745}{\mbox{https://doi.org/}\allowbreak\mbox{10.1126/}\allowbreak\mbox{science.1099745}}

Canolty, R.T., Knight, R.T., 2010. The functional role of cross-frequency coupling. Trends in Cognitive Sciences 14(11), 506\nobreakdash-515. \href{https://doi.org/10.1016/j.tics.2010.09.001}{\mbox{https://doi.org/}\allowbreak\mbox{10.1016/}\allowbreak\mbox{j.tics.2010.09.001}}

Canolty, R.T., Edwards, E., Dalal, S.S., Soltani, M., Nagarajan, S.S., Kirsch, H.E., Berger, M.S., Barbaro, N.M., Knight, R.T., 2006. High Gamma Power Is Phase-Locked to Theta Oscillations in Human Neocortex. Science 313(5793), 1626\nobreakdash-1628. \href{https://doi.org/10.1126/science.1128115}{\mbox{https://doi.org/}\allowbreak\mbox{10.1126/}\allowbreak\mbox{science.1128115}}

Chatterjee, T., Albert, R., Thapliyal, S., Azarhooshang, N., DasGupta, B., 2021. Detecting network anomalies using Forman-Ricci curvature and a case study for human brain networks. Scientific Reports 11(1), 8121. \href{https://doi.org/10.1038/s41598-021-87587-z}{\mbox{https://doi.org/}\allowbreak\mbox{10.1038/}\allowbreak\mbox{s41598\nobreakdash-021\nobreakdash-87587-z}}

Cui, X., Bryant, D.M., Reiss, A.L., 2012. NIRS-based hyperscanning reveals increased interpersonal coherence in superior frontal cortex during cooperation. NeuroImage 59(3), 2430\nobreakdash-2437. \href{https://doi.org/10.1016/j.neuroimage.2011.09.003}{\mbox{https://doi.org/}\allowbreak\mbox{10.1016/}\allowbreak\mbox{j.neuroimage.2011.09.003}}

Davidesco, I., Laurent, E., Valk, H., West, T., Milne, C., Poeppel, D., Dikker, S., 2023. The Temporal Dynamics of Brain-to-Brain Synchrony Between Students and Teachers Predict Learning Outcomes. Psychological Science 34(5), 633\nobreakdash-643. \href{https://doi.org/10.1177/09567976231163872}{\mbox{https://doi.org/}\allowbreak\mbox{10.1177/}\allowbreak\mbox{09567976231163872}}

Delorme, A., Makeig, S., 2004. EEGLAB: an open source toolbox for analysis of single-trial EEG dynamics including independent component analysis. Journal of Neuroscience Methods 134(1), 9\nobreakdash-21. \href{https://doi.org/10.1016/j.jneumeth.2003.10.009}{\mbox{https://doi.org/}\allowbreak\mbox{10.1016/}\allowbreak\mbox{j.jneumeth.2003.10.009}}

Djalovski, A., Dumas, G., Kinreich, S., Feldman, R., 2021. Human attachments shape interbrain synchrony toward efficient performance of social goals. NeuroImage 226, 117600. \href{https://doi.org/10.1016/j.neuroimage.2020.117600}{\mbox{https://doi.org/}\allowbreak\mbox{10.1016/}\allowbreak\mbox{j.neuroimage.2020.117600}}

Dumas, G., Nadel, J., Soussignan, R., Martinerie, J., Garnero, L., 2010. Inter-Brain Synchronization during Social Interaction. PLoS ONE 5(8), e12166. \href{https://doi.org/10.1371/journal.pone.0012166}{\mbox{https://doi.org/}\allowbreak\mbox{10.1371/}\allowbreak\mbox{journal.pone.0012166}}

Erez, C., Wallot, S., Gordon, I., 2026. There is an \textquotedbl{}I\textquotedbl{} in team: Intrapersonal physiological synchrony complements interpersonal physiological synchrony in team interaction. bioRxiv [preprint]. \href{https://doi.org/10.64898/2026.09.28.755043}{\mbox{https://doi.org/}\allowbreak\mbox{10.64898/}\allowbreak\mbox{2026.09.28.755043}}

Feldman, R., Magori-Cohen, R., Galili, G., Singer, M., Louzoun, Y., 2011. Mother and infant coordinate heart rhythms through episodes of interaction synchrony. Infant Behavior and Development 34(4), 569\nobreakdash-577. \href{https://doi.org/10.1016/j.infbeh.2011.06.008}{\mbox{https://doi.org/}\allowbreak\mbox{10.1016/}\allowbreak\mbox{j.infbeh.2011.06.008}}

Forman, R., 2003. Bochner\textquotesingle{}s Method for Cell Complexes and Combinatorial Ricci Curvature. Discrete and Computational Geometry 29(3), 323\nobreakdash-374. \href{https://doi.org/10.1007/s00454-002-0743-x}{\mbox{https://doi.org/}\allowbreak\mbox{10.1007/}\allowbreak\mbox{s00454\nobreakdash-002\nobreakdash-0743-x}}

Fornari, L., Janssen, T.W.P., Davidesco, I., Krabbendam, L., van Atteveldt, N., 2026. Testing the causal relationship between interpersonal closeness and inter-brain synchrony. Scientific Reports 16(1), 6464. \href{https://doi.org/10.1038/s41598-026-36958-5}{\mbox{https://doi.org/}\allowbreak\mbox{10.1038/}\allowbreak\mbox{s41598\nobreakdash-026\nobreakdash-36958\nobreakdash-5}}

Fries, P., 2005. A mechanism for cognitive dynamics: neuronal communication through neuronal coherence. Trends in Cognitive Sciences 9(10), 474\nobreakdash-480. \href{https://doi.org/10.1016/j.tics.2005.08.011}{\mbox{https://doi.org/}\allowbreak\mbox{10.1016/}\allowbreak\mbox{j.tics.2005.08.011}}

Galbusera, L., Finn, M.T.M., Tschacher, W., Kyselo, M., 2019. Interpersonal synchrony feels good but impedes self-regulation of affect. Scientific Reports 9(1), 14691. \href{https://doi.org/10.1038/s41598-019-50960-0}{\mbox{https://doi.org/}\allowbreak\mbox{10.1038/}\allowbreak\mbox{s41598\nobreakdash-019\nobreakdash-50960\nobreakdash-0}}

Gauffriau, M., Larsen, P.O., Maye, I., Roulin-Perriard, A., von Ins, M., 2008. Comparisons of results of publication counting using different methods. Scientometrics 77(1), 147\nobreakdash-176. \href{https://doi.org/10.1007/s11192-007-1934-2}{\mbox{https://doi.org/}\allowbreak\mbox{10.1007/}\allowbreak\mbox{s11192\nobreakdash-007\nobreakdash-1934\nobreakdash-2}}

Grinsted, A., Moore, J.C., Jevrejeva, S., 2004. Application of the cross wavelet transform and wavelet coherence to geophysical time series. Nonlinear Processes in Geophysics 11(5/6), 561\nobreakdash-566. \href{https://doi.org/10.5194/npg-11-561-2004}{\mbox{https://doi.org/}\allowbreak\mbox{10.5194/}\allowbreak\mbox{npg-11\nobreakdash-561\nobreakdash-2004}}

Gugnowska, K., Novembre, G., Kohler, N., Villringer, A., Keller, P.E., Sammler, D., 2022. Endogenous sources of interbrain synchrony in duetting pianists. Cerebral Cortex 32(18), 4110\nobreakdash-4127. \href{https://doi.org/10.1093/cercor/bhab469}{\mbox{https://doi.org/}\allowbreak\mbox{10.1093/}\allowbreak\mbox{cercor/}\allowbreak\mbox{bhab469}}

Hasson, U., Ghazanfar, A.A., Galantucci, B., Garrod, S., Keysers, C., 2012. Brain-to-brain coupling: a mechanism for creating and sharing a social world. Trends in Cognitive Sciences 16(2), 114\nobreakdash-121. \href{https://doi.org/10.1016/j.tics.2011.12.007}{\mbox{https://doi.org/}\allowbreak\mbox{10.1016/}\allowbreak\mbox{j.tics.2011.12.007}}

Hinrichs, N., Guzm\'{a}n, N., Weber, M., 2026b. On a geometry of interbrain networks. In: Proceedings of the Geometry, Topology, and Machine Learning Workshop. Proceedings of Machine Learning Research 325, 145\nobreakdash-152. \href{https://proceedings.mlr.press/v325/hinrichs26a.html}{\mbox{https://proceedings.mlr.press/}\allowbreak\mbox{v325/}\allowbreak\mbox{hinrichs26a.html}}

Hirsch, J., Zhang, X., Noah, J.A., Ono, Y., 2017. Frontal temporal and parietal systems synchronize within and across brains during live eye-to-eye contact. NeuroImage 157, 314\nobreakdash-330. \href{https://doi.org/10.1016/j.neuroimage.2017.06.018}{\mbox{https://doi.org/}\allowbreak\mbox{10.1016/}\allowbreak\mbox{j.neuroimage.2017.06.018}}

Jiang, J., Dai, B., Peng, D., Zhu, C., Liu, L., Lu, C., 2012. Neural Synchronization during Face-to-Face Communication. The Journal of Neuroscience 32(45), 16064\nobreakdash-16069. \href{https://doi.org/10.1523/jneurosci.2926-12.2012}{\mbox{https://doi.org/}\allowbreak\mbox{10.1523/}\allowbreak\mbox{jneurosci.2926\nobreakdash-12.2012}}

Kawasaki, M., Yamada, Y., Ushiku, Y., Miyauchi, E., Yamaguchi, Y., 2013. Inter-brain synchronization during coordination of speech rhythm in human-to-human social interaction. Scientific Reports 3(1), 1692. \href{https://doi.org/10.1038/srep01692}{\mbox{https://doi.org/}\allowbreak\mbox{10.1038/}\allowbreak\mbox{srep01692}}

Kinreich, S., Djalovski, A., Kraus, L., Louzoun, Y., Feldman, R., 2017. Brain-to-Brain Synchrony during Naturalistic Social Interactions. Scientific Reports 7(1), 17060. \href{https://doi.org/10.1038/s41598-017-17339-5}{\mbox{https://doi.org/}\allowbreak\mbox{10.1038/}\allowbreak\mbox{s41598\nobreakdash-017\nobreakdash-17339\nobreakdash-5}}

Konvalinka, I., Xygalatas, D., Bulbulia, J., Schj\o{}dt, U., Jegind\o{}, E.-M., Wallot, S., Van Orden, G., Roepstorff, A., 2011. Synchronized arousal between performers and related spectators in a fire-walking ritual. Proceedings of the National Academy of Sciences 108(20), 8514\nobreakdash-8519. \href{https://doi.org/10.1073/pnas.1016955108}{\mbox{https://doi.org/}\allowbreak\mbox{10.1073/}\allowbreak\mbox{pnas.1016955108}}

Konvalinka, I., Bauer, M., Stahlhut, C., Hansen, L.K., Roepstorff, A., Frith, C.D., 2014. Frontal alpha oscillations distinguish leaders from followers: Multivariate decoding of mutually interacting brains. NeuroImage 94, 79\nobreakdash-88. \href{https://doi.org/10.1016/j.neuroimage.2014.03.003}{\mbox{https://doi.org/}\allowbreak\mbox{10.1016/}\allowbreak\mbox{j.neuroimage.2014.03.003}}

Konvalinka, I., Sebanz, N., Knoblich, G., 2026. The Social, Decoupled Self: Interpersonal Synchronization of Breathing Alters Intrapersonal Cardiorespiratory Coupling. Annals of the New York Academy of Sciences 1559(1), e70285. \href{https://doi.org/10.1111/nyas.70285}{\mbox{https://doi.org/}\allowbreak\mbox{10.1111/}\allowbreak\mbox{nyas.70285}}

Koul, A., Ahmar, D., Iannetti, G.D., Novembre, G., 2023. Spontaneous dyadic behavior predicts the emergence of interpersonal neural synchrony. NeuroImage 277, 120233. \href{https://doi.org/10.1016/j.neuroimage.2023.120233}{\mbox{https://doi.org/}\allowbreak\mbox{10.1016/}\allowbreak\mbox{j.neuroimage.2023.120233}}

Lachaux, J.-P., Rodriguez, E., Martinerie, J., Varela, F.J., 1999. Measuring phase synchrony in brain signals. Human Brain Mapping 8(4), 194\nobreakdash-208. \href{https://doi.org/10.1002/(sici)1097-0193(1999)8:4<194::aid-hbm4>3.0.co;2-c}{\mbox{https://doi.org/}\allowbreak\mbox{10.1002/}\allowbreak\mbox{(sici)1097\nobreakdash-0193(1999)8:4\textless{}194::aid-hbm4\textgreater{}3.0.co;2-c}}

Lakatos, P., Karmos, G., Mehta, A.D., Ulbert, I., Schroeder, C.E., 2008. Entrainment of Neuronal Oscillations as a Mechanism of Attentional Selection. Science 320(5872), 110\nobreakdash-113. \href{https://doi.org/10.1126/science.1154735}{\mbox{https://doi.org/}\allowbreak\mbox{10.1126/}\allowbreak\mbox{science.1154735}}

Leong, V., Byrne, E., Clackson, K., Georgieva, S., Lam, S., Wass, S., 2017. Speaker gaze increases information coupling between infant and adult brains. Proceedings of the National Academy of Sciences 114(50), 13290\nobreakdash-13295. \href{https://doi.org/10.1073/pnas.1702493114}{\mbox{https://doi.org/}\allowbreak\mbox{10.1073/}\allowbreak\mbox{pnas.1702493114}}

Levy, J., Goldstein, A., Feldman, R., 2017. Perception of social synchrony induces mother-child gamma coupling in the social brain. Social Cognitive and Affective Neuroscience 12(7), 1036\nobreakdash-1046. \href{https://doi.org/10.1093/scan/nsx032}{\mbox{https://doi.org/}\allowbreak\mbox{10.1093/}\allowbreak\mbox{scan/}\allowbreak\mbox{nsx032}}

Li, Y., Si, Y., Pang, X., Li, S., Jiang, L., Yi, C., Yao, D., Li, F., Xu, P., 2026a. EEG hyperscanning reveals dynamic interbrain network patterns during interactive social decision-making. Communications Biology 9(1), 595. \href{https://doi.org/10.1038/s42003-026-09852-z}{\mbox{https://doi.org/}\allowbreak\mbox{10.1038/}\allowbreak\mbox{s42003\nobreakdash-026\nobreakdash-09852-z}}

Li, Y., Li, S., Li, Y., Pang, X., Yi, C., Jiang, L., Yao, D., Wu, W., Li, F., Xu, P., 2026b. Temporal synchrony and spatial similarity of interbrain subnetworks predict dyadic social interaction. Communications Biology 9(1), 589. \href{https://doi.org/10.1038/s42003-026-09854-x}{\mbox{https://doi.org/}\allowbreak\mbox{10.1038/}\allowbreak\mbox{s42003\nobreakdash-026\nobreakdash-09854-x}}

Lindenberger, U., Li, S.-C., Gruber, W., M\"{u}ller, V., 2009. Brains swinging in concert: cortical phase synchronization while playing guitar. BMC Neuroscience 10(1), 22. \href{https://doi.org/10.1186/1471-2202-10-22}{\mbox{https://doi.org/}\allowbreak\mbox{10.1186/}\allowbreak\mbox{1471\nobreakdash-2202\nobreakdash-10\nobreakdash-22}}

Long, Y., Chen, C., Wu, K., Zhou, S., Zhou, F., Zheng, L., Zhao, H., Zhai, Y., Lu, C., 2022. Interpersonal conflict increases interpersonal neural synchronization in romantic couples. Cerebral Cortex 32(15), 3254\nobreakdash-3268. \href{https://doi.org/10.1093/cercor/bhab413}{\mbox{https://doi.org/}\allowbreak\mbox{10.1093/}\allowbreak\mbox{cercor/}\allowbreak\mbox{bhab413}}

Maris, E., Oostenveld, R., 2007. Nonparametric statistical testing of EEG- and MEG-data. Journal of Neuroscience Methods 164(1), 177\nobreakdash-190. \href{https://doi.org/10.1016/j.jneumeth.2007.03.024}{\mbox{https://doi.org/}\allowbreak\mbox{10.1016/}\allowbreak\mbox{j.jneumeth.2007.03.024}}

McFarland, D.H., 2001. Respiratory Markers of Conversational Interaction. Journal of Speech, Language, and Hearing Research 44(1), 128\nobreakdash-143. \href{https://doi.org/10.1044/1092-4388(2001/012)}{\mbox{https://doi.org/}\allowbreak\mbox{10.1044/}\allowbreak\mbox{1092\nobreakdash-4388(2001/}\allowbreak\mbox{012)}}

Montague, P.R., Berns, G.S., Cohen, J.D., McClure, S.M., Pagnoni, G., Dhamala, M., Wiest, M.C., Karpov, I., King, R.D., Apple, N., Fisher, R.E., 2002. Hyperscanning: Simultaneous fMRI during Linked Social Interactions. NeuroImage 16(4), 1159\nobreakdash-1164. \href{https://doi.org/10.1006/nimg.2002.1150}{\mbox{https://doi.org/}\allowbreak\mbox{10.1006/}\allowbreak\mbox{nimg.2002.1150}}

Moreau, Q., Brun, F., Ayrolles, A., Nadel, J., Dumas, G., 2023. Distinct social behavior and inter-brain connectivity in dyads with autistic individuals. bioRxiv [preprint]. \href{https://doi.org/10.1101/2023.05.01.538921}{\mbox{https://doi.org/}\allowbreak\mbox{10.1101/}\allowbreak\mbox{2023.05.01.538921}}

Moreau, Q., Brun, F., Ayrolles, A., Nadel, J., Dumas, G., 2024. Distinct social behavior and inter-brain connectivity in Dyads with autistic individuals. Social Neuroscience 19(2), 124\nobreakdash-136. \href{https://doi.org/10.1080/17470919.2024.2379917}{\mbox{https://doi.org/}\allowbreak\mbox{10.1080/}\allowbreak\mbox{17470919.2024.2379917}}

M\"{u}ller, V., Lindenberger, U., 2011. Cardiac and Respiratory Patterns Synchronize between Persons during Choir Singing. PLoS ONE 6(9), e24893. \href{https://doi.org/10.1371/journal.pone.0024893}{\mbox{https://doi.org/}\allowbreak\mbox{10.1371/}\allowbreak\mbox{journal.pone.0024893}}

M\"{u}ller, V., Lindenberger, U., 2023. Intra- and interbrain synchrony and hyperbrain network dynamics of a guitarist quartet and its audience during a concert. Annals of the New York Academy of Sciences 1523(1), 74\nobreakdash-90. \href{https://doi.org/10.1111/nyas.14987}{\mbox{https://doi.org/}\allowbreak\mbox{10.1111/}\allowbreak\mbox{nyas.14987}}

Nguyen, T., Abney, D.H., Salamander, D., Bertenthal, B.I., Hoehl, S., 2021. Proximity and touch are associated with neural but not physiological synchrony in naturalistic mother-infant interactions. NeuroImage 244, 118599. \href{https://doi.org/10.1016/j.neuroimage.2021.118599}{\mbox{https://doi.org/}\allowbreak\mbox{10.1016/}\allowbreak\mbox{j.neuroimage.2021.118599}}

Novembre, G., Knoblich, G., Dunne, L., Keller, P.E., 2017. Interpersonal synchrony enhanced through 20~Hz phase-coupled dual brain stimulation. Social Cognitive and Affective Neuroscience 12(4), 662\nobreakdash-670. \href{https://doi.org/10.1093/scan/nsw172}{\mbox{https://doi.org/}\allowbreak\mbox{10.1093/}\allowbreak\mbox{scan/}\allowbreak\mbox{nsw172}}

Nozawa, T., Sasaki, Y., Sakaki, K., Yokoyama, R., Kawashima, R., 2016. Interpersonal frontopolar neural synchronization in group communication: An exploration toward f\abrfN NIRS hyperscanning of natural interactions. NeuroImage 133, 484\nobreakdash-497. \href{https://doi.org/10.1016/j.neuroimage.2016.03.059}{\mbox{https://doi.org/}\allowbreak\mbox{10.1016/}\allowbreak\mbox{j.neuroimage.2016.03.059}}

Ollivier, Y., 2009. Ricci curvature of Markov chains on metric spaces. Journal of Functional Analysis 256(3), 810\nobreakdash-864. \href{https://doi.org/10.1016/j.jfa.2008.11.001}{\mbox{https://doi.org/}\allowbreak\mbox{10.1016/}\allowbreak\mbox{j.jfa.2008.11.001}}

Oostenveld, R., Fries, P., Maris, E., Schoffelen, J.-M., 2011. FieldTrip: Open Source Software for Advanced Analysis of MEG, EEG, and Invasive Electrophysiological Data. Computational Intelligence and Neuroscience 2011, 1\nobreakdash-9. \href{https://doi.org/10.1155/2011/156869}{\mbox{https://doi.org/}\allowbreak\mbox{10.1155/}\allowbreak\mbox{2011/}\allowbreak\mbox{156869}}

P\'{e}rez, A., Carreiras, M., Du\~{n}abeitia, J.A., 2017. Brain-to-brain entrainment: EEG interbrain synchronization while speaking and listening. Scientific Reports 7(1), 4190. \href{https://doi.org/10.1038/s41598-017-04464-4}{\mbox{https://doi.org/}\allowbreak\mbox{10.1038/}\allowbreak\mbox{s41598\nobreakdash-017\nobreakdash-04464\nobreakdash-4}}

P\'{e}rez, A., Dumas, G., Karadag, M., Du\~{n}abeitia, J.A., 2019. Differential brain-to-brain entrainment while speaking and listening in native and foreign languages. Cortex 111, 303\nobreakdash-315. \href{https://doi.org/10.1016/j.cortex.2018.11.026}{\mbox{https://doi.org/}\allowbreak\mbox{10.1016/}\allowbreak\mbox{j.cortex.2018.11.026}}

Redcay, E., Schilbach, L., 2019. Using second-person neuroscience to elucidate the mechanisms of social interaction. Nature Reviews Neuroscience 20(8), 495\nobreakdash-505. \href{https://doi.org/10.1038/s41583-019-0179-4}{\mbox{https://doi.org/}\allowbreak\mbox{10.1038/}\allowbreak\mbox{s41583\nobreakdash-019\nobreakdash-0179\nobreakdash-4}}

Reindl, V., Gerloff, C., Scharke, W., Konrad, K., 2018. Brain-to-brain synchrony in parent-child dyads and the relationship with emotion regulation revealed by f\abrfN NIRS-based hyperscanning. NeuroImage 178, 493\nobreakdash-502. \href{https://doi.org/10.1016/j.neuroimage.2018.05.060}{\mbox{https://doi.org/}\allowbreak\mbox{10.1016/}\allowbreak\mbox{j.neuroimage.2018.05.060}}

Reindl, V., Wass, S., Leong, V., Scharke, W., Wistuba, S., Wirth, C.L., Konrad, K., Gerloff, C., 2022. Multimodal hyperscanning reveals that synchrony of body and mind are distinct in mother-child dyads. NeuroImage 251, 118982. \href{https://doi.org/10.1016/j.neuroimage.2022.118982}{\mbox{https://doi.org/}\allowbreak\mbox{10.1016/}\allowbreak\mbox{j.neuroimage.2022.118982}}

Rochet-Capellan, A., Fuchs, S., 2014. Take a breath and take the turn: how breathing meets turns in spontaneous dialogue. Philosophical Transactions of the Royal Society B: Biological Sciences 369(1658), 20130399. \href{https://doi.org/10.1098/rstb.2013.0399}{\mbox{https://doi.org/}\allowbreak\mbox{10.1098/}\allowbreak\mbox{rstb.2013.0399}}

Samal, A., Sreejith, R.P., Gu, J., Liu, S., Saucan, E., Jost, J., 2018. Comparative analysis of two discretizations of Ricci curvature for complex networks. Scientific Reports 8(1), 8650. \href{https://doi.org/10.1038/s41598-018-27001-3}{\mbox{https://doi.org/}\allowbreak\mbox{10.1038/}\allowbreak\mbox{s41598\nobreakdash-018\nobreakdash-27001\nobreakdash-3}}

S\"{a}nger, J., M\"{u}ller, V., Lindenberger, U., 2012. Intra- and interbrain synchronization and network properties when playing guitar in duets. Frontiers in Human Neuroscience 6, 312. \href{https://doi.org/10.3389/fnhum.2012.00312}{\mbox{https://doi.org/}\allowbreak\mbox{10.3389/}\allowbreak\mbox{fnhum.2012.00312}}

Schilbach, L., Timmermans, B., Reddy, V., Costall, A., Bente, G., Schlicht, T., Vogeley, K., 2013. Toward a second-person neuroscience. Behavioral and Brain Sciences 36(4), 393\nobreakdash-414. \href{https://doi.org/10.1017/s0140525x12000660}{\mbox{https://doi.org/}\allowbreak\mbox{10.1017/}\allowbreak\mbox{s0140525x12000660}}

Schneider, I., Moreau, Q., Neudecker, D., Herpertz, S.C., Dumas, G., 2026. Positive interactions and active mentalizing facilitate inter-brain synchronization in couples. Social Cognitive and Affective Neuroscience 21(1), nsag083. \href{https://doi.org/10.1093/scan/nsag083}{\mbox{https://doi.org/}\allowbreak\mbox{10.1093/}\allowbreak\mbox{scan/}\allowbreak\mbox{nsag083}}

Schroeder, C.E., Lakatos, P., 2009. Low-frequency neuronal oscillations as instruments of sensory selection. Trends in Neurosciences 32(1), 9\nobreakdash-18. \href{https://doi.org/10.1016/j.tins.2008.09.012}{\mbox{https://doi.org/}\allowbreak\mbox{10.1016/}\allowbreak\mbox{j.tins.2008.09.012}}

Speer, S.P.H., Mwilambwe-Tshilobo, L., Tsoi, L., Burns, S.M., Falk, E.B., Tamir, D.I., 2024. Hyperscanning shows friends explore and strangers converge in conversation. Nature Communications 15(1), 7781. \href{https://doi.org/10.1038/s41467-024-51990-7}{\mbox{https://doi.org/}\allowbreak\mbox{10.1038/}\allowbreak\mbox{s41467\nobreakdash-024\nobreakdash-51990\nobreakdash-7}}

Sreejith, R.P., Mohanraj, K., Jost, J., Saucan, E., Samal, A., 2016. Forman curvature for complex networks. Journal of Statistical Mechanics: Theory and Experiment 2016(6), 063206. \href{https://doi.org/10.1088/1742-5468/2016/06/063206}{\mbox{https://doi.org/}\allowbreak\mbox{10.1088/}\allowbreak\mbox{1742\nobreakdash-5468/}\allowbreak\mbox{2016/}\allowbreak\mbox{06/}\allowbreak\mbox{063206}}

Stivers, T., Enfield, N.J., Brown, P., Englert, C., Hayashi, M., Heinemann, T., Hoymann, G., Rossano, F., de Ruiter, J.P., Yoon, K.-E., Levinson, S.C., 2009. Universals and cultural variation in turn-taking in conversation. Proceedings of the National Academy of Sciences 106(26), 10587\nobreakdash-10592. \href{https://doi.org/10.1073/pnas.0903616106}{\mbox{https://doi.org/}\allowbreak\mbox{10.1073/}\allowbreak\mbox{pnas.0903616106}}

Templeton, E.M., Chang, L.J., Reynolds, E.A., Cone LeBeaumont, M.D., Wheatley, T., 2022. Fast response times signal social connection in conversation. Proceedings of the National Academy of Sciences 119(4), e2116915119. \href{https://doi.org/10.1073/pnas.2116915119}{\mbox{https://doi.org/}\allowbreak\mbox{10.1073/}\allowbreak\mbox{pnas.2116915119}}

Tort, A.B.L., Komorowski, R., Eichenbaum, H., Kopell, N., 2010. Measuring Phase-Amplitude Coupling Between Neuronal Oscillations of Different Frequencies. Journal of Neurophysiology 104(2), 1195\nobreakdash-1210. \href{https://doi.org/10.1152/jn.00106.2010}{\mbox{https://doi.org/}\allowbreak\mbox{10.1152/}\allowbreak\mbox{jn.00106.2010}}

Valenzuela, L., Cavallaro, R., Mangeng, A., P\'{e}rez-Arenas, X., Carollo, A., Esposito, G., Medel, V., Soto, V., 2026. Aperiodic activity shapes inter-brain synchrony during cooperative puzzle solving: dissociable task-enhanced and partner-specific spectral signatures. NeuroImage 338, 122116. \href{https://doi.org/10.1016/j.neuroimage.2026.122116}{\mbox{https://doi.org/}\allowbreak\mbox{10.1016/}\allowbreak\mbox{j.neuroimage.2026.122116}}

Weber, M., Saucan, E., Jost, J., 2017. Characterizing complex networks with Forman-Ricci curvature and associated geometric flows. Journal of Complex Networks 5(4), 527\nobreakdash-550. \href{https://doi.org/10.1093/comnet/cnw030}{\mbox{https://doi.org/}\allowbreak\mbox{10.1093/}\allowbreak\mbox{comnet/}\allowbreak\mbox{cnw030}}

Wienhold, S., Volkmer, N., Denk, B.F., Gaertner, R.J., Klink, E.S.C., Meier, M., Gaissmaier, W., Pruessner, J.C., 2026. Different Rhythms, Different Roles: Frequency-Specific Heart Rate Variability Synchrony During Social Interaction. Psychophysiology 63(12), e70479. \href{https://doi.org/10.1111/psyp.70479}{\mbox{https://doi.org/}\allowbreak\mbox{10.1111/}\allowbreak\mbox{psyp.70479}}

Yi, W., Palmer, C., 2026a. Respiratory Synchrony and Individual Differences Causally Influence Dyadic Interpersonal Coordination. Psychophysiology 63(2), e70254. \href{https://doi.org/10.1111/psyp.70254}{\mbox{https://doi.org/}\allowbreak\mbox{10.1111/}\allowbreak\mbox{psyp.70254}}

Yi, W., Palmer, C., 2026b. Respiration and individual differences shape behavioral and inter-brain synchronization. bioRxiv [preprint]. \href{https://doi.org/10.64898/2026.09.28.755199}{\mbox{https://doi.org/}\allowbreak\mbox{10.64898/}\allowbreak\mbox{2026.09.28.755199}}

Yun, K., Watanabe, K., Shimojo, S., 2012. Interpersonal body and neural synchronization as a marker of implicit social interaction. Scientific Reports 2(1), 959. \href{https://doi.org/10.1038/srep00959}{\mbox{https://doi.org/}\allowbreak\mbox{10.1038/}\allowbreak\mbox{srep00959}}

Zada, Z., Goldstein, A., Michelmann, S., Simony, E., Price, A., Hasenfratz, L., Barham, E., Zadbood, A., Doyle, W., Friedman, D., Dugan, P., Melloni, L., Devore, S., Flinker, A., Devinsky, O., Nastase, S.A., Hasson, U., 2024. A shared model-based linguistic space for transmitting our thoughts from brain to brain in natural conversations. Neuron 112(18), 3211\nobreakdash-3222.e5. \href{https://doi.org/10.1016/j.neuron.2024.06.025}{\mbox{https://doi.org/}\allowbreak\mbox{10.1016/}\allowbreak\mbox{j.neuron.2024.06.025}}
\end{abrreferences}

\end{document}